\documentclass[preprint, 3p]{elsarticle}
\journal{MSSP}
\usepackage{graphicx}           
\graphicspath{ {Figures/} }
\usepackage{amssymb,amsmath}
\usepackage{xspace}
\usepackage{color}
\usepackage{longtable}
\usepackage{enumitem}
\usepackage{hyperref}
\usepackage{caption}
\usepackage{subcaption}
\usepackage{comment}
\usepackage{verbatim}

\newcommand{\nc}{\newcommand}
\nc{\rnc}{\renewcommand}
\nc{\bs}{\boldsymbol}
\nc{\mrm}{\mathrm}
\rnc{\matrix}[2]{\left[\!\!\begin{array}{#1}
	#2\end{array}\!\!\right]}
\rnc{\vector}[1]{\matrix{c}{#1}}
\nc{\mm}[1]{\boldsymbol{#1}}
\nc{\mms}[1]{\boldsymbol{#1}}
\nc{\real}[1]{\Re\left\{ #1 \right\}}
\nc{\imag}[1]{\Im\left\{ #1 \right\}}
\nc{\dd}{\mathrm{d}}
\nc{\ii}{\mathrm{i}}
\nc{\ee}{\mathrm{e}}
\nc{\inv}{^{-1}} 
\nc{\herm}{^{\mathrm H}}
\nc{\tra}{^{\mathrm T}}
\nc{\conj}[1]{ \overline{#1} }
\nc{\normal}{\mathrm n}
\nc{\tangential}{\mathrm t}
\nc{\kn}{{k_{\normal}}}
\nc{\kt}{{k_{\tangential}}}
\nc{\red}[1]{\textcolor{red}{#1}}
\nc{\green}[1]{\textcolor{green}{#1}}
\nc{\ie}{i.\,e.\xspace}
\nc{\eg}{e.\,g.\xspace}
\nc{\vs}{vs.\xspace}
\nc{\cf}{cf.\,\xspace}
\nc{\myquote}[1]{`#1'}
\nc{\etal}{et al.\xspace}
\nc{\etc}{etc.\xspace}
\nc{\fabstand}{\,}
\nc{\fp}{\fabstand.}
\nc{\fk}{\fabstand,}
\nc{\tab}[5][tbh]{\begin{table}[#1]\centering\caption{#4\label{tab:#5}}\begin{tabular}{#2}\hline #3 \\ \hline\end{tabular}\end{table}}
\nc{\ns}{N_\text{s}}
\nc{\fig}[4][tbh]{
\begin{figure}[#1]
\centering
\includegraphics[width=#4\textwidth]{Figures/#2}
\caption{#3\label{fig:#2}}
\end{figure}}
\nc{\e}[2]{\begin{equation} #1 \label {eq:#2} \end{equation}}
\nc{\est}[1]{\begin{equation*} #1 \end{equation*}}
\nc{\ea}[1]{
\begin{eqnarray}
#1 \end{eqnarray}}
\nc{\east}[1]{
\begin{eqnarray*}
#1 \end{eqnarray*}}
\nc{\fref}[1]{{Fig.~\ref{fig:#1}}}
\nc{\frefo}[1]{{\ref{fig:#1}}}
\nc{\frefs}[1]{{Figs.~\ref{fig:#1}}}
\nc{\tref}[1]{{Tab.~\ref{tab:#1}}}
\nc{\trefo}[1]{{\ref{tab:#1}}}
\nc{\trefs}[1]{{Tab.~\ref{tab:#1}}}
\nc{\erefFull}[1]{{Equation~(\ref{eq:#1})}}
\nc{\eref}[1]{{Eq.~(\ref{eq:#1})}}
\nc{\erefo}[1]{(\ref{eq:#1})}
\nc{\erefsFull}[1]{{Equations~(\ref{eq:#1})}}
\nc{\erefs}[1]{{Eqs.~(\ref{eq:#1})}}
\nc{\sref}[1]{{Section~\ref{sec:#1}}}
\nc{\srefo}[1]{\ref{sec:#1}}
\nc{\srefs}[1]{{Sections~\ref{sec:#1}}}
\nc{\ssref}[1]{{Section~\ref{sec:#1}}}
\nc{\ssrefo}[1]{\ref{sec:#1}}
\nc{\ssrefs}[1]{{Sections~\ref{sec:#1}}}
\nc{\aref}[1]{{{\ref{asec:#1}}}}
\nc{\arefo}[1]{{\ref{asec:#1}}}
\nc{\arefs}[1]{{{\ref{asec:#1}}}}
\nc{\MOD}[1]{\textcolor{blue}{#1}}
\nc{\kbb}{\mm k_{\mrm{bb}}}
\nc{\kbbinv}{\mm k_{\mrm{bb}}^{-1}}
\nc{\kbi}{\mm k_{\mrm{bi}}}
\nc{\kib}{\mm k_{\mrm{bi}}^{\mrm{T}}}
\nc{\kii}{\mm k_{\mrm{ii}}}
\nc{\kiitil}{\tilde{\mm k}_{\mrm{ii}}}
\nc{\dii}{\mm d_{\mrm{ii}}}
\nc{\mii}{\mm m_{\mrm{ii}}}
\nc{\mbb}{\mm m_{\mrm{bb}}}
\nc{\db}{\mm d_{\mrm{b}}}
\nc{\vb}{\mm v_{\mrm{b}}}
\nc{\ai}{\mm a_{\mrm{i}}}
\nc{\vi}{\mm v_{\mrm{i}}}
\nc{\di}{\mm d_{\mrm{i}}}
\nc{\dvi}{\dot{\mm v}_{\mrm{i}}}
\nc{\ddi}{\dot{\mm d}_{\mrm{i}}}
\nc{\fexFE}{\mm f_{\mrm{FE,ex}}}
\nc{\fexb}{\mm f_{\mrm{ex,b}}}
\nc{\fexi}{\mm f_{\mrm{ex,i}}}
\nc{\wb}{\mm W_{\mrm{b}}}
\nc{\wbtra}{\mm W_{\mrm{b}}^{\mrm T}}
\nc{\g}{\mm g}
\nc{\fnl}{\mm h}
\nc{\fnlcons}{\mm h}
\nc{\gam}{\mm \gamma}
\nc{\lam}{\mm \lambda}
\nc{\gamk}{\gam}
\nc{\lamk}{\lam}
\nc{\gimp}{{\g}_{\mrm{imp}}}
\nc{\gamimp}{{\gam}_{\mrm{imp}}}
\nc{\dgimp}{\dot{\g}_{\mrm{imp}}}
\nc{\C}{\mm C}
\nc{\nC}{n_{\mrm{C}}}
\nc{\nA}{n_{\mathcal A}}
\nc{\dt}{\Delta t}
\nc{\dg}{\Delta \g}
\nc{\proj}{\operatorname{proj}}
\nc{\projC}[1]{{\proj}_{\mathcal C}\left(#1\right)}
\nc{\qmod}{q_{\mrm{mod}}}
\nc{\Dmod}{\zeta}
\nc{\ommod}{\omega}
\nc{\ommodp}{\omega_p}
\nc{\Dmodp}{\zeta_p}
\nc{\xip}{\xi_p}
\nc{\amod}{\overline{a}}
\nc{\qIM}{\mathcal D}
\nc{\vIM}{\mathcal V}
\nc{\zIM}{\mathcal Z}
\nc{\qIMp}{\mathcal D_p}
\nc{\vIMp}{\mathcal V_p}
\nc{\epsreg}{{\varepsilon}_{\mrm{reg}}}
\nc{\eps}{\varepsilon}
\nc{\epsAL}{{\mm\varepsilon}_{\mrm{AL}}}
\nc{\epsALtil}{\tilde{\mm\varepsilon}_{\mrm{AL}}}
\nc{\NLstep}{{\sf{NLstep}}\xspace}
\nc{\NLvib}{{\sf{NLvib}}\xspace}
\nc{\NLtest}{{\sf{NLtest}}\xspace}
\nc{\MATLAB}{{\sf{MATLAB}}\xspace}
\nc{\true}{{\sf{true}}}
\nc{\fsmooth}{\mm f_{2+}}
\nc{\fnonsmooth}{\mm f_{\mrm{non-smooth}}}
\nc{\fsmall}{}
\nc{\M}{\mm M}
\nc{\K}{\mm K}
\nc{\q}{\mm d}
\nc{\dq}{\mm v}
\nc{\ddq}{\mm a}
\rnc{\c}{\mm c}
\nc{\cpl}{\mm r}
\nc{\z}{\mm z}
\nc{\dz}{\dot{\mm z}}
\nc{\nz}{n_z}
\nc{\ndof}{n_{\mrm{d}}}
\nc{\muN}{\mu N}
\nc{\vv}{\mm\varphi}
\nc{\Dstar}{\mm C}
\nc{\Gstar}{\mm G}
\nc{\Nstar}{\mm N}
\nc{\fexhatonestar}{\hat{\mm f}_{\mrm{ex},1}}
\nc{\flow}{\mm F}
\nc{\flows}{F}
\nc{\omlinm}{\omega_{\mrm{lin},m}}
\nc{\omlinl}{\omega_{\mrm{lin},\ell}}
\nc{\philinm}{\mm\varphi_{\mrm{lin},m}}
\nc{\omlinp}{\omega_{\mrm{lin},p}}
\nc{\philinp}{\mm\varphi_{\mrm{lin},p}}
\nc{\philinl}{\mm\varphi_{\mrm{lin},\ell}}
\nc{\Dlinp}{\zeta_{\mrm{lin},p}}
\nc{\Dlinm}{\zeta_{\mrm{lin},m}}
\nc{\ommodm}{\omega_m}
\nc{\Dmodm}{\zeta_m}
\nc{\order}{o}
\makeindex             

\begin{document}

\begin{frontmatter}

\title{
Extended Period Motion Concept and Single Nonlinear Mode Theory:
\\
An overview
}

\author{Malte Krack$^1$, Tobias Weidemann$^2$, Johann Gross$^3$}
\address{$^1$ Corresponding author. Email: krack@ids.uni-hannover.de. Postal Address: Leibniz University Hannover, Institute of Dynamics and Vibration Research, An der Universität 1, 30823 Garbsen, GERMANY\\
$^2$ University of Stuttgart, GERMANY\\
$^3$ NoVibTech GmbH, GERMANY}

\begin{abstract}
On the occasion of its 10th anniversary, we provide an overview on the Extended Periodic Motion Concept (EPMC).
The EPMC defines amplitude-dependent modal frequency, damping ratio and periodic modal oscillation of a given mechanical system, inherently taking into account secondary harmonic and modal contributions.
To make the motions periodic in the presence of dissipation, the EPMC introduces a negative damping term.
In this work, we theoretically analyze to what extent this artificial term distorts the invariant manifold.
The EPMC has been applied to systems with frictional contact in the past.
However, the governing equations were not properly stated, creating confusion.
In this work, we rectify this by generalizing the definition, in particular, for non-smooth behavior and rate-independent hysteresis.
This allows, among others, a discussion of uniqueness and continuity.
Also, we derive the governing equations of Single Nonlinear Mode Theory (SNMT) by truncating to a single mode defined in accordance with the EPMC.
Further, we illustrate opportunities and limitations of using EPMC and SNMT for engineering tasks, and provide a number of numerical examples.
We show that the EPMC deals well with non-smooth behavior and hysteresis, in complete contrast to spectral submanifolds.
The SNMT allows one to express the near-resonant forced response in closed form, including isolated branches, and easily determine asymptotic stability and basins of attraction.
Those simplifications enable uncertainty propagation and design optimization tasks that would otherwise be computationally prohibitive.
Moreover, the EPMC facilitates uncovering limit cycles of self-excited systems.
EPMC and SNMT are useful for the design of vibration mitigation devices, including Nonlinear Energy Sinks and friction dampers.
Further, the SNMT enables the extraction of modal parameters from vibration tests, which is useful for system identification, model updating, and model validation.
Finally, the SNMT opens up new opportunities for analytical, experimental and hybrid sub-structuring.
The main restriction are resonant modal interactions; herein, we propose a means to detect and characterize these, and distinguish them from mild interactions (mode warping).
\end{abstract}


\end{frontmatter}

\section{Introduction\label{sec:intro}}
Normal modes of vibration are quintessential in structural dynamics (\fref{ModalTrinity}).
The modal frequency (also called natural frequency) determines the time scale of the vibration and where to expect resonance phenomena.
A negative damping ratio tells the engineer to expect self-excitation.
A positive damping ratio, on the other hand, determines how quickly free vibrations decay per cycle (presuming sub-critical damping so that there are vibrations), and how large the vibrations become in the resonant case.
The deflection shape represents the spatial distribution of the vibration at well-separated resonances.
All this is well-known to be true in the linear case.
This is also true in the nonlinear case, with some restrictions to be specified later.
The main difference is that the modal parameters (also called modal properties) depend on amplitude in the nonlinear case.
Therefore, one obtains additional characteristic information on the \emph{vibration signature} (\fref{ModalTrinity}):
Is the behavior hardening, softening or a combination?
How far do resonance frequencies shift (with amplitude)?
Does damping increase or decrease with amplitude?
Do mode localization and / or modal interactions (to be defined later) occur?
\fig[h!]{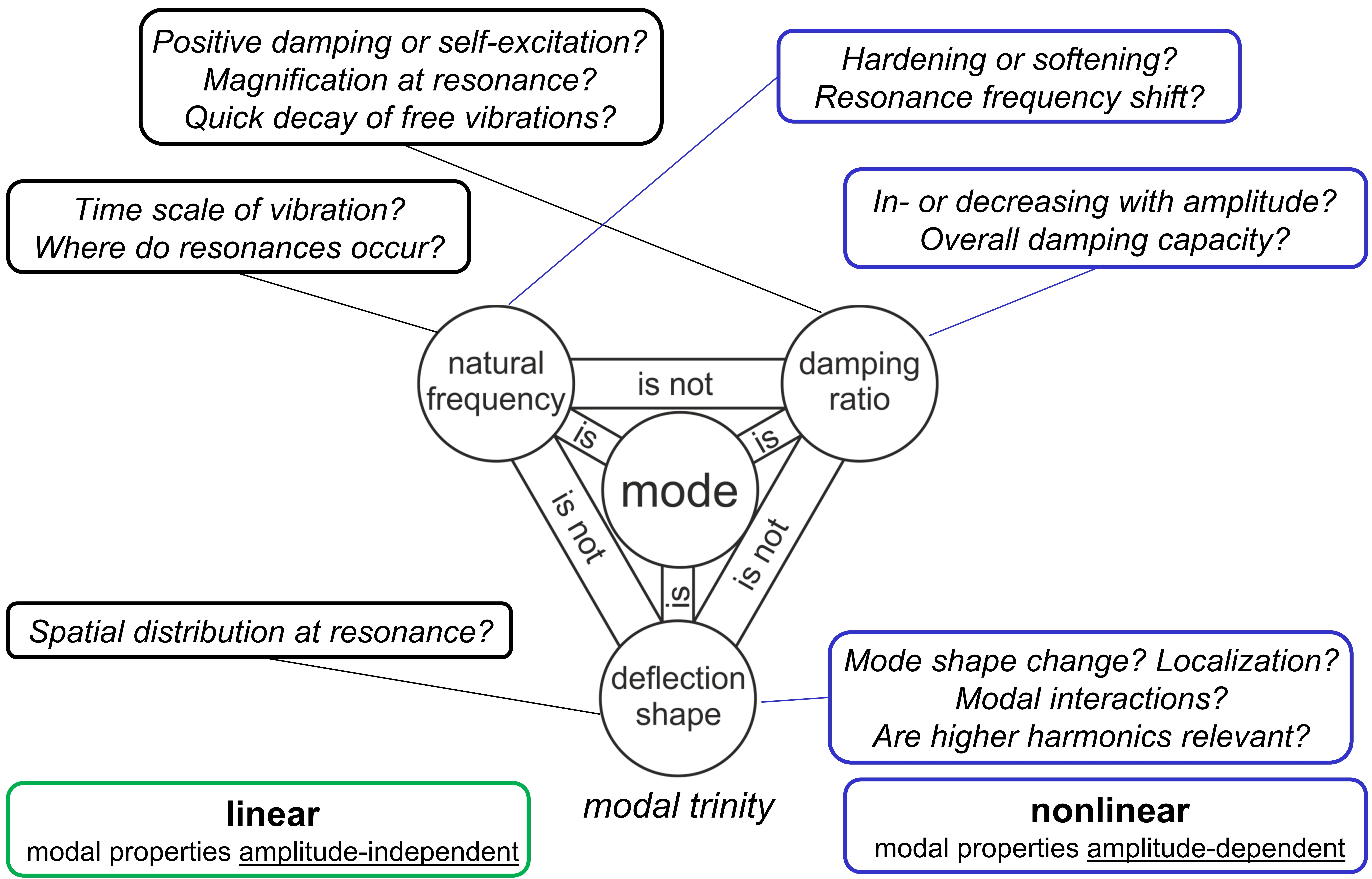}{Modal trinity - what information can be inferred on the vibration signature in the linear and in the nonlinear case.}{0.8}
\\
Modes not only characterize the vibration.
They also \emph{simplify the quantitative analysis}.
Thanks to the superposition principle and orthogonality properties in the linear case, one can simplify the system to a set of decoupled modal oscillators\footnote{This holds strictly only under some additional requirements: time-invariance, only modal damping, no gyroscopic forces.}.
Superposition is invalid by definition in the nonlinear case.
As in the linear case, however, a single mode dominates the response in certain scenarios.
This is expected if one drives the system near a well-separated (primary) resonance.
This may also happen under self-excitation, or combined forced and self-excitation \cite{Heinze.2019,Jahn.2020}.
These scenarios are of very high engineering relevance.
It should then be possible to reduce the problem to a single nonlinear modal oscillator, with amplitude-dependent properties (modal frequency $\ommod(a)$, damping ratio $\Dmod(a)$, deflection shape $\vv(a)$), as indicated in \fref{NonlinearModeTheory}-right.
\fig[h!]{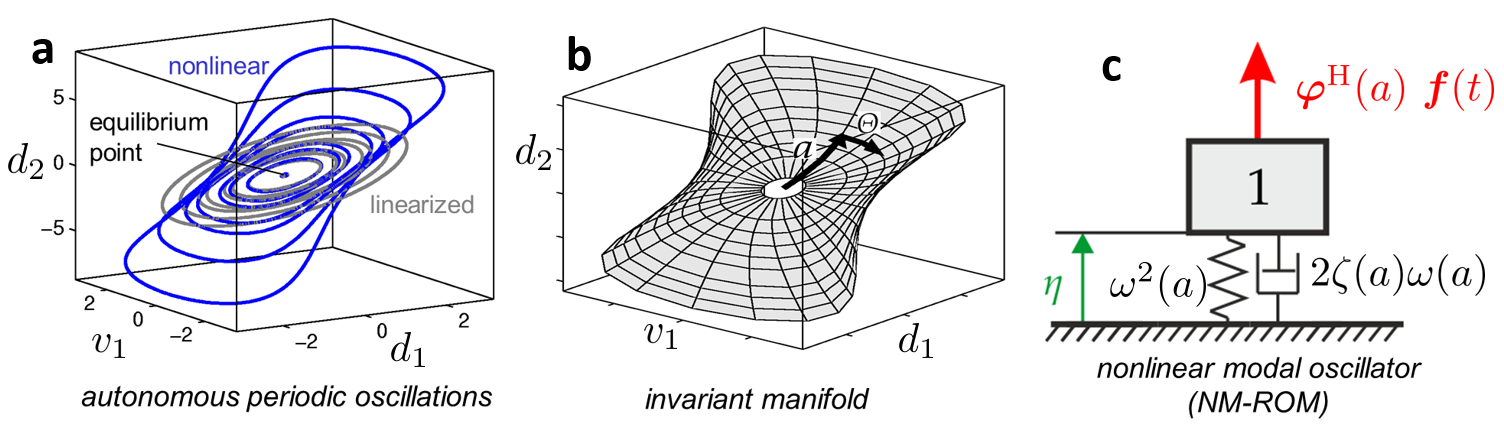}{Nonlinear mode: (a) autonomous periodic oscillations; (b) invariant manifold; (c) nonlinear modal oscillator. NM-ROM: Nonlinear-mode-based reduced order model.}{0.9}
\\
The reduction to a single nonlinear mode is mathematically formalized by what we will refer to as \emph{Single-Nonlinear-Mode Theory (SNMT)}.
To use that theory, one needs an appropriate mathematical definition of a nonlinear mode in terms of the aforementioned amplitude-dependent parameters.
The \emph{Extended Periodic Motion Concept (EPMC)} provides such a definition.
As mentioned above, a nonlinear mode characterizes the vibration signature under some restrictions; the restriction is that SNMT holds.
The range of validity of SNMT ends, in particular, with the appearance of resonant modal interactions (defined later).
EPMC and SNMT are the focus of this article; for a general overview on nonlinear modes, we refer to review articles \cite{Avramov.2013,Mikhlin.2024}.
\\
Potential causes of nonlinear behavior are numerous.
In this work, it is important to distinguish smooth from non-smooth forms of nonlinear behavior.
Common examples of smooth behavior are geometrically nonlinear behavior (\eg large rotations, bending-stretching coupling), hyper-elastic material behavior, and electro-static/-dynamic forces.
EPMC and SNMT are applicable to smooth behavior.
Arguably the most important benefit of the EPMC is that it is not restricted to smooth behavior, but it is applicable also to non-smooth behavior.
It seems useful to recall the technical importance of non-smooth behavior and, closely related, hysteresis, in \ssref{motivation}.
Subsequently, we present the further outline of this article in \ssref{outline}.

\subsection{Non-smoothness and hysteresis: important features and engineering relevance\label{sec:motivation}}
Damping is of utmost engineering relevance, in particular, in the realm of what is denoted noise, vibration and harshness.
In the absence of specific mitigation devices, damping is very light, with damping ratios of relevant modes of typically $\ll 1\%$, often $<0.1\%$.\footnote{Throughout this work, the damping ratio $\Dmod$ is measured as fraction of critical damping. It is not to be confused with the logarithmic decrement $\Lambda=2\pi\Dmod/\sqrt{1-\Dmod^2}$.}
Damping is especially low for modern, high-efficiency and lightweight structures and systems.
Structural damping is then usually dominated by dry frictional dissipation at mechanical connections \cite{Gaul.1999,Brake.2018}.
In fact, friction dampers are deliberately introduced for passive vibration mitigation.
Without friction damping, the blades of modern gas and steam turbines would not survive resonances \cite{srin1997,popp2003a}.
\\
Dry friction at contact interfaces (at the surface or at cracks within the solid) is described via the Coulomb law or other hysteresis models.
Throughout this work, \emph{hysteresis model} refers to a rate-independent relation between generalized force and coordinate.
As the name suggests, rate-independence means that the sign of the (relative) velocity matters but not the magnitude.
Such models are \emph{inherently non-smooth} and have the capacity of \emph{persistent memory}. 
\\
The capacity of persistent memory is illustrated in \fref{creep} for the case of a spring-mass system subjected to dry friction:
It preserves its position $q_0$ indefinitely, provided that $\left|kq_0\right|\leq \mu N$ and external forces do not induce sliding.
If regularization is applied to obtain a smooth model, the capacity of persistent memory is lost.
The spring-mass system, for instance, creeps asymptotically to the position $q_0=0$ where the spring is unstressed (\fref{creep}-right).
The distinction between states like stick and slip is only possible with non-smooth models.
The engineering relevance of persistent memory, and the mathematical implications (set-valued nonlinear modes) are an important topic of this work.
\begin{figure}[h!]
    \centering
    \includegraphics{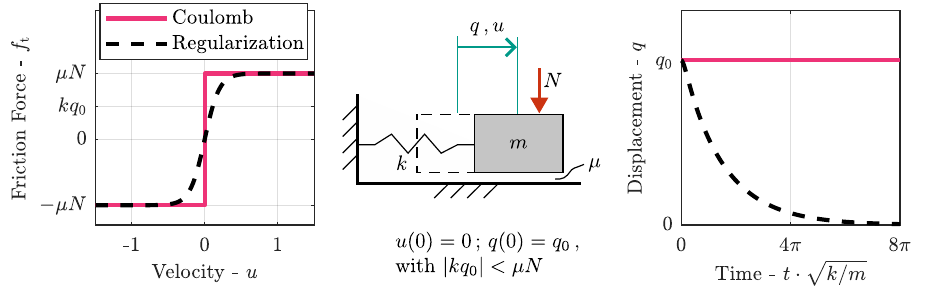}
    \caption{Sticking vs. creeping of a spring-mass system subjected to Coulomb vs. regularized Coulomb friction.}
    \label{fig:creep}
\end{figure}
\\
Hysteresis models generally affect both \emph{stiffness and damping} in a \emph{nonlinear} way.
For increasing amplitude of a periodic vibration, typically, the force of hysteresis models saturates.
Thus, the effective stiffness decreases.
At the same time, an area is enclosed in the force-displacement hysteresis cycle.
This corresponds to the dissipated energy.
As a direct consequence of the force saturation, the dissipated energy does not grow with the square of the displacement amplitude (as opposed to a linear damping element).
The Jenkins element (also called elastic dry friction or Prandtl element), depicted in \fref{hysteresis}, is by far the most popular model for dry friction damping, and it is also commonly used to describe inelastic material behavior (internal friction).
\begin{figure}[h!]
    \centering
    \includegraphics{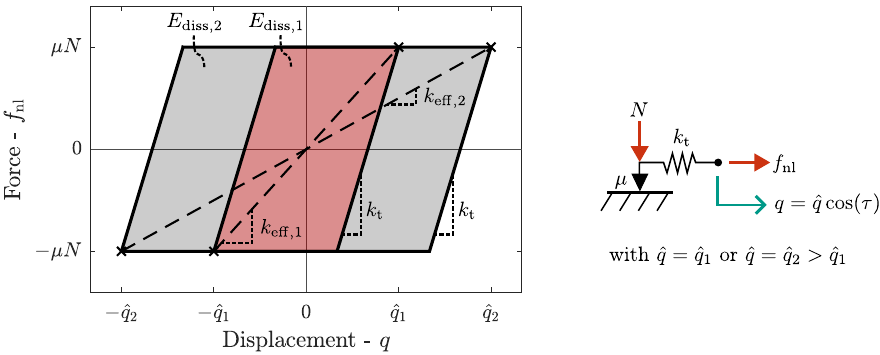}
    \caption{Force-displacement hysteresis of the Jenkins element under mono-harmonic input.}
    \label{fig:hysteresis}
\end{figure}
\\
Hysteresis models are common in many physical domains, and not restricted to dry friction, or inelastic material behavior.
Further examples from solid mechanics that give rise to hysteresis cycles between forces and displacements are shape memory alloys, piezo-electric ceramics, and elastomers (Payne effect).
Hysteresis occurs also beyond solid mechanics.
In fluid mechanics, for instance, the flow attachment or separation may depend on the history (including the direction of change) of \eg the angle of attack.
\\
Besides hysteresis, non-smooth behavior arises, for instance, when modeling mechanical systems subjected to contact without (and, of course, with) friction, and electrical circuits with diodes or switches.
Both (stick-slip) friction and opening-closing contact events are responsible for a large part of unwanted noise, namely in the form of squeak and rattle, respectively \cite{Qatu.2009}.
Recurrent opening-closing contact events occur, \eg, in rotor dynamics \cite{Sinou.2009}, in aircraft engines where the blades may undergo rub-impacts with the casing under certain conditions \cite{Batailly.2012}, and miniature acceleration sensors and gyroscopes (Microelectromechanical systems; MEMS) \cite{Ghisi.2009}.
Those contact events are usually undesired.
In contrast, recurrent impacts are actually required in atomic force microscopy \cite{Garca.2002},
ultrasonic machining \cite{Nath.2008}, and percussive drilling \cite{Wiercigroch.2005}.
In the contact normal direction, unilateral interactions are commonly modeled to describe opening-closing events.
Like hysteresis, unilateral contact models are typically non-smooth.
\\
One may be tempted to view the distinction between smooth and non-smooth as a nuance, since any non-smooth relation can be cast into a smooth one by \emph{regularization}.
Besides the aforementioned qualitative discrepancy (loss of persistent memory), this leads to another important problem:
When the regularization is made sharp enough to avoid severe dependence of the solution on the regularization parameter(s), poor numerical performance is often observed.
This applies, among others, to time step integration and the direct computation of limit states using, \eg, harmonic balance.
For those reasons, regularization is not generally advised.
Computational methods dedicated to non-smooth behavior and hysteresis often achieve better numerical robustness and efficiency \cite{Leine.2004,Acary.2008}.
This motivates a nonlinear mode definition applicable to non-smooth behavior and hysteresis.

\subsection{Outline of this article\label{sec:outline}}
The further outline of this article is as follows.
The definition of nonlinear modes including the EPMC is addressed in \sref{EPMC}.
The truncation to a single nonlinear mode (SNMT) is treated in \sref{SNMT}.
The usefulness for engineering tasks of EPMC and SNMT is illustrated and discussed in \sref{use}.
Concluding remarks and an outlook are given in \sref{conclusions}.

\section{Definition of nonlinear modes\label{sec:EPMC}}
For sufficiently smooth, conservative mechanical systems, there is consensus on the definition of nonlinear modes.
In \ssref{conservative}, we revisit this definition briefly.
This will turn out to be included in the EPMC as special case.
An overview of the EPMC is then given in \ssref{glance}.
In \ssref{justification}, we aim to justify the EPMC using asymptotic analysis; in particular, we seek to analyze the (non-)intrusiveness of the artificial term introduced by the EPMC.
In \ssref{problem}, the EPMC is presented in its most general form, including non-smooth behavior and hysteresis.
Special attention is paid to a rigorous mathematical formulation; remarks on well-posedness and computational implementation are also provided.
Finally, the main limitation of EPMC and SNMT, namely resonant modal interactions, is defined, and alternatives to the EPMC are discussed in \ssref{interactions} and \ssref{definitions}, respectively.

\subsection{Conservative systems\label{sec:conservative}}
For simplicity, we consider a mechanical system subjected to scleronomic constraints, so that its configuration can be fully described by a set of $\ndof$ generalized coordinates, stacked in the vector $\q$.
For convenience, we exclude nonlinear inertia terms and gyroscopic forces.
The kinetic energy can then be expressed as $E_{\mrm{kin}} = 1/2\dq^{\mrm T}\M\dq$, where $\dq=\dot{\q}$, overdot denotes derivative with respect to time $t$, and $\M$ is the symmetric and positive definite mass matrix.
Further, we assume a potential energy $E_{\mrm{pot}}(\q)$, which is at least twice continuously differentiable.
One may use the Lagrange formalism to derive the equations of motion,
\ea{
\M \ddq + \K\q + \fnlcons\left(\q\right) = \mm 0\fp \label{eq:cons}
}
Herein, $\ddq = \dot{\dq}$ is the acceleration vector.
Without loss of generality, we count $\q$ from a equilibrium configuration.
For convenience, we split the derivative of the potential energy as $\partial E_{\mrm{pot}}/\partial \q = \K\q + \fnlcons(\q)$ into a linear part $\K\q$ and a nonlinear part $\fnlcons(\q)$.
The symmetric stiffness matrix is defined as $\K = [K_{ij}]$ where $K_{ij} = {\left.\partial^2 E_{\mrm{pot}}/(\partial q_i\partial q_j)\right|}_{\q = \mm 0}$.
Consequently, ${\left.\partial \fnlcons / \partial \q\right|}_{\mm 0}=\mm 0$.
We further assume that $\K$ is positive definite, so that the equilibrium configuration $\q=\mm 0$ is locally stable (in the Lyapunov sense).
\\
For the underlying linear system ($\fnlcons=\mm 0$), one can define classical \emph{linear normal modes},
\ea{
\left(\K-\omlinm^2\M\right)\philinm = \mm 0\quad m=1,\ldots,\ndof\fk \label{eq:EVP}
}
where $\omlinm$ and $\philinm$ are the $m$-th modal frequency and the associated deflection shape, respectively.
With the above specified properties of $\K$, $\M$ (symmetric, positive definite), modal frequencies and deflection shapes are real.
Further, the modal frequencies are non-zero; without loss of generality, we use $\omlinm>0$.
\\
We assume that the modal frequencies are not integer multiples of each other,
\ea{
\omlinm\neq h \omlinl\fk \quad \forall m\neq\ell,\,\, h\in\mathbb N\fp\label{eq:nonResonanceCondition}
}
\erefFull{nonResonanceCondition} are called \emph{non-resonance conditions}.
Under those conditions, the \emph{Lyapunov's center manifold theorem} holds.
It states the existence of $\ndof$ two-dimensional invariant manifolds in the state space spanned by $\q$, $\dq$.
The manifolds are densely filled with periodic orbits. 
Each manifold emerges as the continuation of a linear normal mode; it is tangent at the origin ($\q=\mm 0$, $\dq=\mm 0$) to its linear counterpart (\fref{NonlinearModeTheory}).
These manifolds are also called Lyapunov subcenter manifolds or, in the context of mechanical systems, \emph{nonlinear normal modes}.
\\
From the above, it follows that there are \emph{two fully equivalent approaches} to construct a nonlinear mode:
\begin{enumerate}[label=(\alph*)]
    \item \emph{periodic motion concept}
    \item \emph{invariant manifold concept}
\end{enumerate}
For (a), the task is to compute a family of periodic orbits.
One can take the single-harmonic oscillation in a given linear normal mode as point of departure near the origin, and then apply numerical continuation with respect to a suitable amplitude parameter.
For (b), one introduces a nonlinear mapping, $\q=\mathcal D(\mm y)$, $\dq=\mathcal V(\mm y)$, where the vector $\mm y$ contains two variables, such as an amplitude and a phase, which ensure a unique parametrization.
Further, the reduced dynamics on the manifold are governed by a homogeneous first-order differential equation, $\dot{\mm y}=\flow(\mm y)$.
Substituting the above into \eref{cons}, one eliminates time and obtains what is referred to as \emph{invariance equations}, namely a system of partial differential equations in the sought $\mathcal D$, $\mathcal V$ and $\flow$.
\\
Within the invariant manifold approach, one of the most popular computation methods is referred to as \emph{direct parametrization}.
Here, $\mathcal D$, $\mathcal V$ and $\flow$ are sought as polynomial expansions in $\mm y$.
The coefficients are obtained sequentially, from one order to the next, starting from the linear case.
This method has been demonstrated to be useful for reduced order modeling, among others, of finite element models having a large number of nodal degrees of freedom.
The method is restricted to smooth problems and seems ideal for the case where $\fnlcons$ is a low-order polynomial in $\q$, or can be approximated well by its low-order Taylor series expansion.
An important example is geometrically nonlinear behavior.
The described method has also been generalized to smooth non-conservative systems, \ie, to compute Spectral Sub-Manifolds \cite{Haller.2016}.
Even in the realm of conservative with smooth nonlinear behavior, there are strict limitations of the asymptotic expansion technique.
Reasonable results can only be obtained up to a certain amplitude \cite{FigueiredoStabile.2026}, and reliable estimates of the validity range are still lacking.
\\
Remarkably, the theoretical roots of the above go back to the cornerstones of dynamical systems theory, including the work of Poincaré \cite{Poincare.1893} and Lyapunov \cite{Lyapunov.1907} around the beginning of the 20th century.
Lyapunov's center manifold theorem was mentioned above.
The direct parametrization method is related to Poincaré's normal form theory \cite{Cabre.2003}, see also Chapter 2 of \cite{Touze.2024}.
Yet, the term nonlinear (normal) mode is commonly attributed to the work of Kauderer \cite{Kauderer.1958} and Rosenberg \cite{Rosenberg.1962} in the middle of the 20th century.

\subsection{Extended Periodic Motion Concept (EPMC) at a glance\label{sec:glance}}
In contrast to the conservative case, there is no consensus on the definition of nonlinear modes in the non-conservative case.
In the following, we focus on the definition of nonlinear modes in accordance with the EPMC.
Alternative definitions are discussed in \ssref{definitions}.
\fig[h!]{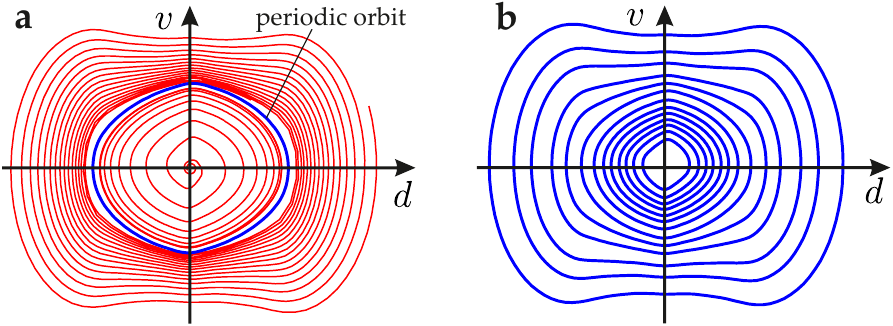}{Visualization of different conceptions of nonlinear modes of non-conservative systems: (a) damped motion concept, (b) periodic motion concept.}{1.0}

\subsubsection{Problem setting}
Consider a slightly modified version of the conservative system governed by \eref{cons},
\ea{
\M\ddq + \K\q + \fnl\left(\q,\dq\right) = \mm 0\fp\label{eq:damped}
}
Herein, we have replaced the term $\fnlcons(\q)$ in \eref{cons} by $\fnl(\q,\dq)$.
Recall that $\q\in\mathbb R^{\ndof\times 1}$.
Analogous to the conservative case, we assume that $\fnl$ is continuously differentiable in both arguments.
As in the conservative case, we count $\q$ from a static equilibrium configuration.
This implies $\fnl(\mm 0,\mm 0)=\mm 0$.
The assumptions on $\M$ and $\K$ still hold (symmetric, positive definite; non-resonance conditions).
\\
\eref{EPMC} describes a relatively simple problem setting.
This purpose of this setting is just to explain the main idea of the EPMC.
The simplicity of the problem setting excludes non-smooth behavior and hysteresis.
The problem setting is generalized accordingly in \ssref{problem}.

\subsubsection{Main idea of the EPMC; artificial term}
The point of departure of the EPMC is to remark that the autonomous motions of \eref{damped} will generally not be periodic (\fref{damped_vs_periodic}a).
Near an asymptotically stable fixed point, for instance, the motions decay; \ie, all trajectories in state space approach the corresponding fixed point.
Consequently, the conventional periodic motion concept, described in \ssref{conservative}, cannot be applied to construct the nonlinear modes.
The simple idea of the EPMC is to \emph{make} the motions periodic (\fref{damped_vs_periodic}b).
Therefore, the system must be modified, and in this sense, the EPMC is generally \emph{intrusive}.
The intent is to construct the modification as non-intrusive as possible.
To this end, the EPMC introduces a mass-proportional viscous damping term, $\xi\M\dq$,
%
\ea{
\M\ddq + \K\q + \fnl\left(\q,\dq\right) - \xi\M\dq = \mm 0\fp\label{eq:EPMC}
}
Periodic solutions of \eref{EPMC} are possible if $\xi$ is just as large as necessary that the \emph{artificial term} ($\xi\M\dq$) injects enough energy to compensate for the natural dissipation (due to $\fnl\left(\q,\dq\right)$) in period-average. 
The intrusiveness of the artificial term is analyzed in \ssref{justification}, and resonant modal interactions are found as main limitation of the EPMC, see also \ssref{interactions}.

\subsubsection{Family of periodic motions; invariant manifold}
The EPMC defines a nonlinear mode as a family of periodic motions.
We formally discuss the persistence of periodic solutions, in accordance with the EPMC, under variation of an amplitude parameter in \aref{continuation}.
Of particular interest are those families of periodic motions that are connected to the origin $\q=\mm 0$ and continuously extend a linear mode to higher amplitude.
\\
Since $\fnl$ is continuously differentiable, the periodic orbits can be represented by a convergent Fourier series.
The family of periodic motions occupies a two-dimensional invariant manifold.
Thus, we can express the invariant displacement manifold in spectral decomposition,
\ea{
\qIM\left(a,\tau\right) = \Re\left\{\sum\limits_{h=0}^\infty~\hat{\q}_{h}(a)~\ee^{\ii h \tau}~\right\}\fp \label{eq:IM}
}
Herein, $\ii=\sqrt{-1}$ is the imaginary unit.
The manifold is parameterized by two coordinates, amplitude $a$ and phase $\tau$, which are defined later.
An expression analogous to \eref{IM} holds for the invariant velocity manifold $\vIM(a,\tau)$.
The periodic oscillation of a given mode at amplitude $a$ can be recovered by $\q(t) = \qIM(a,\ommod t)$ and analogous for $\dq(t)$.
$\ommod>0$ is defined as modal (angular) frequency.
$T=2\pi/\ommod$ is the fundamental period of the modal oscillation.
We establish in \ssref{justification} that the modal damping ratio $\Dmod$ is related to $\xi$ via $\xi = 2\Dmod\ommod$.
\\
We define the modal frequency $\ommod(a)$, the modal damping ratio $\Dmod(a)$, and the invariant manifold in state space ($\qIM(a,\tau)$, $\vIM(a,\tau)$), or equivalently, the Fourier coefficients of the periodic modal oscillation,
as \emph{modal parameters}.
The modal parameters are amplitude-dependent.

\subsubsection{Isolated nonlinear modes; essentially nonlinear systems\label{sec:essential}}
As stated above, of particular interest are nonlinear modes that continue a corresponding linear mode.
In the conservative case, it was proposed to generalize the definition to include families of periodic orbits that are not connected to the equilibrium configuration \cite{Vakakis.1997}. 
Those \emph{isolated families of periodic orbits} do not fall into the definition of Lyuapunov's subcenter manifolds.
When counting those as nonlinear modes, one may have more nonlinear modes than linear ones.
Isolated nonlinear modes are crucial for analysis and design of essentially nonlinear systems.
A common example is a Nonlinear Energy Sink (NES), which is a relatively light oscillator connected in a purely nonlinear way (with vanishing linear part) to its host structure.
Formally, one then has a non-hyperbolic fixed point, and the corresponding stiffness matrix $\K$ of such a system is only positive semi-definite.
The EPMC applies also to isolated nonlinear modes \cite{Youssef.2021,Wang.2025b}.
However, this is not a focus of this work.

\subsubsection{Conservative systems as special case\label{sec:cons}}
It is important to emphasize that the EPMC is fully consistent with the conventional definition of nonlinear modes in the conservative case.
To formally show this, we replace $\fnl(\q,\dq)$ in \eref{EPMC} again by $\fnlcons(\q)$.
Multiplying  from the left by $\dq^{\mrm T}$ on both sides of the equation yields
\ea{
\frac{\dd}{\dd t} \left( E_{\mrm{kin}} + E_{\mrm{pot}} \right) + \xi\dq^{\mrm T}\M\dq &=& 0\fp \label{eq:DnullCons}
}
In the conservative case, the sum of kinetic and potential energy is time-invariant, so that the first term vanishes.
For positive definite $\M$, $\dq^{\mrm T}\M\dq>0$ for any non-stationary trajectory ($\dq\neq\mm 0$).
In particular, this implies $\xi=0$ along each periodic orbit embedded within the Lyapunov subcenter manifolds (excluding the origin).
Thus, the Lyapunov subcenter manifolds are contained as special case in the EPMC.

\subsubsection{Self-excited systems\label{sec:self}}
Self-excitation is responsible for a large number of vibration and acoustic phenomena in nature and technology.
Consider the case of an asymptotically stable equilibrium configuration which undergoes a Hopf bifurcation.
Trajectories departing in the neighborhood of the (unstable) equilibrium configuration may then approach a limit cycle.
\\
When constructing a nonlinear mode in accordance with the EPMC, by continuing periodic orbits, one may encounter a locally vanishing $\xi$.
This indicates a self-excited limit cycle of the original system governed by \eref{damped}.
This way, the EPMC can be useful to uncover limit cycles.
Examples are given in \ssref{selfExcitation}.

\subsection{Justification of the EPMC\label{sec:justification}}
An important contribution of the present work is a discussion of the \emph{intrusiveness of the artificial term} $\xi\M\dq$, introduced by the EPMC.
To keep the main part brief, we provide the analysis in \aref{intrusiveness}.
Here, we summarize the underlying assumptions and main results.
\\
Point of departure is the problem setting in \ssref{glance}.
We additionally assume that $\fnl$ is \emph{small}, and apply perturbation calculus in the frequency domain.
We establish that the EPMC is consistent in the linear case under modal damping.
We also derive the relation $\xi = 2\Dmod\ommod$.
We demonstrate that secondary modal and / or harmonic contributions are small under what we define as order-$\eps$-non-resonance conditions in \eref{epsNonResonanceCondition}.
Concerning the intrusiveness, we arrive at the important result:
\emph{For damping of order $\mathcal O(\eps^\order)$ with $\order\geq 1$, the artificial term has at most $\mathcal O(\eps^{\order+1})$ effects on the invariant manifold and the modal frequency.}
Further, we establish that \emph{light harmonic forcing generally causes a stronger distortion} of the periodic orbits than the artificial EPMC term, which challenges the generally accepted deformation-at-resonance property.
Finally, we discuss the particular (mass proportional) form of the artificial term is discuss alternatives in \aref{artificialTerm}.

\subsection{Generalization of the problem setting\label{sec:problem}}
In \ssref{glance}, the EPMC was introduced for a relatively simple problem setting.
The purpose of the present section is to generalize this definition to a much broader class of problems.
In particular, non-smooth behavior and hysteresis are accounted for, and particular attention is paid to their rigorous mathematical formulation.
The engineering relevance of those aspects was explained already in \ssref{motivation} and shall not be repeated here.
\\
In the most general setting, we consider the equation system:
\ea{
\M \ddq + \K\q + \fnl\left( \q, \dq, \ddq, \z, \dz \right) - \xi\M\dq &=& \mm 0 \fk \label{eq:generalizedEPMC}\\
\c\left(\q,\dq,\z,\dz\right) = \mm B\dz + \mm b\left(\q,\dq,\z\right) &=& \mm 0\fp \label{eq:c}
}
As in \eref{EPMC}, we have $\q\in\mathbb R^{\ndof\times 1}$, $\ddq=\ddot{\q}$, $\dq=\dot{\q}$.
$\M$ and $\K$ are the symmetric mass and stiffness matrices.
In contrast to \eref{EPMC}, one cannot express $\fnl$ as explicit function of $\q$ and $\dq$ alone.
In fact, $\fnl$ generally depends on auxiliary variables (internal state variables) contained in the vector $\z\in\mathbb R^{\nz\times 1}$ and possibly their time derivatives in the vector $\dz$.
$\z$ is governed by \eref{c}.
In \eref{c}, the matrix $\mm B\in\mathbb R^{\nz\times\nz}$ is a Boolean diagonal matrix in most cases.
For diagonal 1, we have an ordinary differential equation in the respective entry of $\z$.
For diagonal 0, we instead have an algebraic equation.
$\fnl$ and $\mm b$ are continuous in all their arguments.
Their derivatives are only piecewise continuous in general.
With this, \erefs{generalizedEPMC}-\erefo{c} form a \emph{non-smooth differential-algebraic equation system}.
\\
Examples of popular hysteresis and contact models, formulated in accordance with \erefs{generalizedEPMC}-\erefo{c}, are given in \ssref{examples}.
The general EPMC definition above cannot be found in the literature.
Instead, an abuse of notation was made, where the additional equations \erefo{c} were omitted and the nonlinear forces were written as $\fnl(\q,\dq)$ falsely suggesting an explicit functional relationship.
Only with a mathematically sound formulation, one can discuss critical aspects, including continuity and well-posedness (\ssref{genUnique}), and select an appropriate computational method (\ssref{comp}).
\\
We define a nonlinear mode as a family of periodic solutions of \erefs{generalizedEPMC}-\erefo{c} in terms of the unknowns $\q$, $\dq$, and $\z$.
We formally discuss the persistence of those periodic solutions under variation of an amplitude parameter in \aref{continuation}.
For the following, it does not matter whether the considered nonlinear mode departs from a linear one or it is isolated.
Hence, we do not use any (mode) index in connection with the modal parameters (modal frequency $\ommod$, damping ratio $\Dmod$, invariant manifold).
As derived in \aref{intrusiveness}, $2\Dmod\ommod = \xi$ holds.
For clarity, we remark that the two-dimensional invariant manifold consists of a displacement manifold $\qIM(a,\tau)$, a velocity manifold $\vIM(a,\tau)$, and a constraint manifold $\zIM(a,\tau)$.
Herein, the variables $a$ and $\tau$ are to be properly defined to ensure a unique parametrization.

\paragraph{\underline{Remark on nonlinear inertia terms}} Even though this is not a focus of this article, it should be noted that \erefs{generalizedEPMC}-\erefo{c} also allow to handle nonlinear inertia terms.
Consider the case where the kinetic energy is quadratic in $\dq$, and nonlinear in $\q$, in particular due to large rotations.
Then the Lagrange formalism naturally yields a term $\M(\q)\ddq$.
For convenience, we split this term as $\M(\q)\ddq = \M(\mm 0)\ddq + \left(\M(\q)-\M(\mm 0)\right)\ddq$.
We then define $\M=\M(\mm 0)$ so that the first term is equal to the linear term $\M\ddq$ in \eref{generalizedEPMC}, whereas the second term is contained in $\fnl$, which therefore is a function also of $\ddq$ (in contrast to \eref{EPMC}).
With this, the artificial term in \eref{generalizedEPMC} features a constant mass matrix $\M$.
An alternative is to use $\M(\q)$ within the artificial term.
To the best of our knowledge, the EPMC has never been applied to a system featuring nonlinear inertia effects.
It thus remains an open question whether $\xi\M(\mm 0)\dq$ or $\xi\M(\q)\dq$ is better suited as artificial term.

\paragraph{\underline{Remark on multi-physical / not purely mechanical systems}}
In principle, the vector $\z$ may contain non-mechanical state variables governed by a set of ordinary or differential-algebraic equations \erefo{c}.
Among others, this could be useful to model mechanical systems equipped with sensors, actuators that are subjected to feedback control, or passive means of vibration mitigation via piezo-electric transducers and shunt circuits.
In any case, the system must be autonomous.
Like nonlinear inertia effects, this is viewed as outside the scope of this article and an interesting avenue of future work.

\subsubsection{Examples of hysteresis and contact models\label{sec:examples}}
$\fnl$ is generally the sum of possibly many nonlinear elements.
We always consider a single nonlinear element in the following.
The combination of nonlinear elements is straight-forward.
\\
A nonlinear element may generally depend on all coordinates and their time derivatives, and produce forces that are distributed to each entry of the vector $\fnl$.
Geometrically nonlinear behavior, for instance, would typically lead to such a global nonlinear element.
The EPMC is applicable to globally nonlinear behavior.
Yet, the examples in this section are restricted to hysteresis and contact models, and we focus on 1D nonlinear elements.
\\
A 1D nonlinear element is defined as
\ea{
\fnl &=& \mm w_f z_f\fk \label{eq:onedimF}\\
q_f &=& \mm w_f^{\mrm T}\q\fp \label{eq:onedimQ}
}
These have a single coordinate $q_f$ as input, and produce a single force $z_f$ as output.
Herein the vector $\mm w_f$ describes how the force $z_f$ is distributed within the mechanical system.
This vector also describes how $q_f$ depends on $\q$.
In the simplest case, where the element is attached between one particular coordinate (entry of $\q$) and the ground, $\mm w_f$ is a unit vector.
In general, a coordinate transform is necessary to obtain the relative displacement $q_f$, so that $\mm w_f$ may have arbitrary real entries.
\\
Among the most popular linear elements for damping are the Kelvin-Voigt model and the Maxwell model.
These linear elements are also treated in the following, in order to illustrate the notation.
We then proceed to popular non-smooth elements and hysteresis models (\fref{hysteresis_models}).
%
\begin{figure}[h!]
    \centering
    \includegraphics{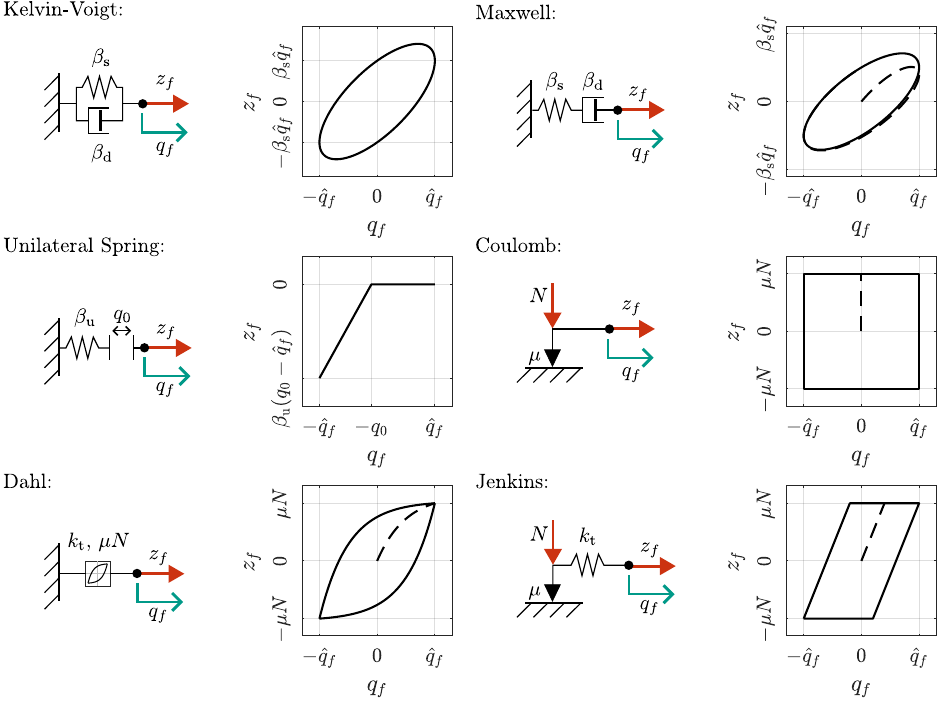}
    \caption{Common 1D linear elements, nonlinear contact and hysteresis elements. In addition to the mechanical model, the force-displacement relation obtained under harmonic input displacement $q_{f}=\hat{q}_{f}\sin(\tau)$ is shown. Note that some elements feature an initial loading curve (dashed line), before approaching the steady state (solid line).}
    \label{fig:hysteresis_models}
\end{figure}

\paragraph{\underline{Remark on splitting stiffness and damping effects}}
It should be emphasized that most nonlinear elements not only introduce damping but also stiffness.
In the case of the Kelvin-Voigt element, one can still separate spring and damper and consider these as independent models.
In the case of hysteresis models, such a separation is generally impossible.
Take a Jenkins element as example, which corresponds to a linear spring in series with a slider subjected to dry Coulomb friction (\fref{hysteresis_models}):
As long as it sticks, it provides stiffness only (no damping).
As soon as it undergoes recurrent stick and slip, it provides reduced stiffness and positive damping.
Stiffness loss and damping are intimately linked to each other.
This applies to all (rate-independent) hysteresis models, including frictional contact.

\paragraph{Kelvin-Voigt element\label{sec:kelvinVoigt}}
Here, we have a spring with constant $\beta_{\mrm s}$ and a dashpot damper with constant $\beta_{\mrm d}$ arranged in parallel (\fref{hysteresis_models}).
In the format of \eref{c}, this can be written as
\ea{
c_f &=& z_f - \beta_{\mrm s} q_f - \beta_{\mrm d} \dot{q}_f = 0\fp \label{eq:kelvinVoigt}
}
We can solve \eref{kelvinVoigt} for $z_f$, to obtain an explicit function of $q_f$, $\dot{q}_f$.
We can then substitute this relation, along with \erefs{onedimF}-\erefo{onedimQ}, into \eref{generalizedEPMC}.
Subsequently, $\fnl$ depends only on $\q$ and $\dq$.
This way, we have eliminated the auxiliary variable $z_f$ and made \eref{c} obsolete.

\paragraph{Maxwell element\label{sec:Maxwell}}
Here, spring and damper are arranged in series.
This is described by
\ea{
c_f &=& \frac{\dot{z}_f}{\beta_{\mrm d}} + \frac{z_f}{\beta_{\mrm s}} - \dot{q}_f = 0\fk \label{eq:Maxwell}
}
which is of the form of \eref{c}.
Thus, $\dot{z}_f$ depends on $z_f$ itself, we cannot solve explicitly for $z_f$, but we need to retain $z_f$ as auxiliary variable, even in this linear case.
Consequently, an initial value for $z_f$ is needed to simulate the behavior of the element.
For periodic input $q_f$, an initial loading curve is obtained which depends on the initial value of $z_f$.
A periodic evolution of $z_f$ is then approached, so that the force-displacement relation approaches a (closed) hysteresis cycle.
The Maxwell element describes rate-dependent hysteresis.
All other hysteresis models in this work are rate-independent.

\paragraph{Unilateral spring\label{sec:unilateralSpring}}
A unilateral spring with initial clearance $q_0>0$ and stiffness $\beta_{\mrm u}$ is described by
\ea{
c_f &=& z_f - \beta_{\mrm u} \min(q_f+q_0,0) = 0\fp \label{eq:unilateralSpring}
}
Other names for this element are elastic stop, or soft / penalty-regularized constraint.
Analogous to the Kelvin-Voigt element, one can solve explicitly for $z_f$ and redefine $\fnl$ as function of $\q$ only.

\paragraph{Dry friction element\label{sec:Coulomb}}
\begin{figure}[h!]
    \centering
    \includegraphics{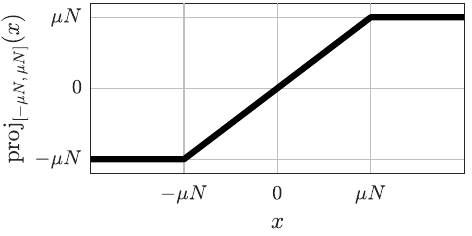}
    \caption{Projection of $x$ onto $[-\muN, \muN]$.}
    \label{fig:proj}
\end{figure}
%
To ensure that the sign convention is consistent with our recent publications, we redefine $\fnl = -\mm w_f z_f$ here.
In the literature, Coulomb's law of dry friction is often not adequately stated, and instead an explicit relation like $z_f = \muN\operatorname{sgn}(\dot q_f)$ is written, which does not properly treat the sticking case.
There are different adequate formulations, including complementary inequality constraints.
In accordance with the framework in \erefs{generalizedEPMC}-\erefo{c}, we seek to use non-smooth equations.
To this end, we formulate Coulomb's law of dry friction as
\ea{
c_f &=& z_f - \proj_{[-\muN, \muN]}\left(z_f-\varepsilon \dot{q}_f\right) = 0\fp \label{eq:Coulomb}
}
Herein, $\muN$ is the friction limit force, $\proj_{\mathcal C}(x)$ denotes the projection of $x$ onto the convex set $\mathcal C$, and $\varepsilon$ is a positive but otherwise arbitrary real number.
The projection returns the point in $\mathcal C$ that is closest to $x$.
In particular, it returns $x$ if $x$ is in $\mathcal C$.
In the case of the 1D Coulomb law, $\mathcal C = [-\muN, \muN]$.
The corresponding projection is illustrated in \fref{proj}.
If $\muN<x$, the projection returns $\muN$; if $x<-\muN$, it returns $-\muN$; if $x$ is in the interval $[-\muN, \muN]$, it returns $x$.
Projections are continuous; their generalized derivatives are set-valued.
\\
Writing the Coulomb law as non-smooth equation, as in \eref{Coulomb}, can be interpreted as \emph{augmented Lagrangian} approach \cite{Alart.1991,Leine.2004}.
The projection-based formulation may seem cryptic at first sight.
Thus, it seems useful to demonstrate that \eref{Coulomb} indeed describes the Coulomb law:
For sticking contact, $\dot q_{f}=0$, one obtains $z_f = \proj_{[-\muN, \muN]}\left(z_f\right)$, which correctly implies $z_f \in [-\muN, \muN]$ for the friction force $z_f$.
For sliding contact, $\dot{q}_f\neq 0$, one can establish that $z_f$ is indeed at the boundary of the interval and that $\dot{q}_f$ has arbitrary magnitude, but points strictly in the direction opposite to the friction force $z_f$, so that $z_f = -\muN \operatorname{sgn}(\dot q_f)$.

\paragraph{Hysteresis element\label{sec:Duhem}}
As established in the review \cite{Mathis.2020}, the Duhem model is one of the most general models for a 1D hysteresis element.
In the simple case, it is governed by the set of equations:
\ea{
c_f &=& \dot{z}_f - h(q_f,z_f,z_s)\dot{q}_f = 0\fk \label{eq:Duhem}\\
c_s &=& z_s - \proj_{[-1,1]}\left(z_s+\varepsilon\dot{q}_f\right) = 0\fp \label{eq:Sign}
}
Herein, $z_s$ is governed by \eref{Sign}, which involves a projection similar to \eref{Coulomb}.
For $\dot q_f>0$, we obtain $z_s=1$, for $\dot q_f<0$ we obtain $z_s=-1$, whereas $z_s$ is in $[-1, 1]$ for $\dot q_f=0$.
With this, the relation between $\dot q_f$ and $z_s$ is set-valued; \ie, the sign of $\dot q_f$ is not a function in the classical sense, but rather, $z_s$ encodes a sign-type variable.
One can eliminate time in \eref{Duhem}, and bring the equation into the form $\dd z_f/\dd q_f = h(q_f,z_f,z_s)$.
This way, one can verify that \erefs{Duhem}-\erefo{Sign} indeed describe a \emph{rate-independent} relation.
Special cases of the Duhem model are the popular Bouc, Prager, Valanis and Dahl elements.
Those models can be directly brought into the form of \erefs{Duhem}-\erefo{Sign}.
In those cases, $h$ in \eref{Duhem} is analytic in all three arguments.
Other cases of the Duhem model are the Bouc-Wen and the aforementioned Jenkins element.
For those, we actually need the sign of $z_f$ or derived quantities. 
To this end, additional equations like \eref{Sign} are introduced, and the auxiliary variables, which encode a sign-type variable, appear as additional arguments of the analytic function $h$ within \eref{Duhem}.
It is common practice to combine several Prager and / or Prandtl elements in parallel or series.

\paragraph{3D frictional-unilateral contact\label{sec:3Dcontact}}
For simplicity, we assume small sliding (linear contact kinematics).
We may then impose the Coulomb-Signorini conditions at a certain contact point by
\ea{
\fnl &=& - \mm W\z\fk \label{eq:wz}\\
\g &=& \mm W^{\mrm T}\q + \gimp\fk \label{eq:g}\\
\c_{\mrm a} &=& \z - \projC{\z - \varepsilon\gam}= \mm 0\fp \label{eq:contact}
}
Herein, $\g$ is the contact gap, \ie, the relative displacement at the contact point.
Suppose that it is sorted as $\g = [g_{\mrm{n}};g_{\mrm{t1}};g_{\mrm{t2}}]$, where semicolon denotes vertical concatenation, $g_{\mrm n}$ is the normal gap, and $g_{\mrm{t1}}$, $g_{\mrm{t2}}$ are the relative displacements in the two orthogonal tangential directions.
$\z$ represents the vector of Lagrange multipliers, which can also be interpreted as contact force vector.
It is sorted analogously, $\z = [z_{\mrm n};z_{\mrm t1}; z_{\mrm t2}]$.
The total gap $\g$ is the initial gap $\gimp\geq 0$ plus a dynamic part, $\mm W^{\mrm T}\q$, due to the displacement $\q$, where $\mm W\in\mathbb R^{\ndof\times 3}$ is the kinematic matrix.
$\gam = \dot{\g}$ is the gap velocity.
The admissible set of contact forces is $\mathcal C = \mathbb R_0^+ \times \mathcal D\left(\mu z_{\mrm{n}}\right)$, where $\mathcal D\left(r\right)$ is the planar disk of radius $r$, and $\mu$ is the friction coefficient.
The admissible set ensures that the normal contact forces are not tensile, and the tangential contact forces remain within the Coulomb disk.
Also, the normal gap velocity is non-negative; the tangential velocity is zero within the Coulomb disk (sticking) and points in the direction opposite to the friction force at the boundary (sliding).
\eref{contact} and, thus, the aforementioned constraints, are imposed only in the case of closed contact, $g_{\mrm{n}}\leq 0$.
If the contact is open, $g_{\mrm n}>0$, the gap velocity is not constrained, and we must replace \eref{contact} by $\c = \mm 0$, and set $\z=\mm 0$.
For positive definite $\M$, an impact law must be specified in addition to the described constraints, to obtain a well-posed problem \cite{Doyen.2011b}.

\subsection{Set-valued nonlinear modes; memory\label{sec:genUnique}}
Recall that \erefs{generalizedEPMC}-\erefo{c} generally forms a non-smooth differential-algebraic equation system.
By applying \emph{regularization}, one could derive a smooth differential-algebraic equation system.
In the case of hysteresis, one could replace \eref{Sign} \eg by $z_{s,\mrm{reg}} = \tanh{\dot q_f/\epsreg}$.
The smaller the regularization parameter $\epsreg$, the more does this function resemble the sign of $\dot q_f$.
As already illustrated in \ssref{motivation}, however, a qualitative feature is lost by regularization:
One removes the possibility to have persistent memory.
The importance of this aspect is addressed in this section, both from a theoretical and from an engineering perspective.

\subsubsection{Set-valued static equilibrium}
It is important to understand that the above mentioned memory is closely linked to a set of non-hyperbolic static equilibrium configurations.
We first consider the case where only a single nonlinear element is present in the otherwise linear mechanical system, and this nonlinear element is a 1D dry friction element.
Suppose further that the friction element is sticking, so that we have $\dot q_f = 0$, and hence the friction force $z_f$ is a reaction force to ensure the displacement constraint $q_f=q_f^{\mrm{st}}$.
At the static equilibrium, $\dq=\mm 0$, $\ddq=\mm 0$, so that \eref{generalizedEPMC} reduces to the balance between elastic forces $\K\q$ and the reaction force $\fnl = -\mm w_f z_f$.
Sticking implies that the friction force assumes a value within the interval bounded by the Coulomb limit, $\left|z_f\right|\leq\muN$ (admissible set of sticking friction force).
Each admissible static value $z_f = z_f^{\mrm{st}}$ corresponds to a slightly different $q_f^{\mrm{st}}$, and thus a slightly different static equilibrium configuration $\q=\q^{\mrm{st}}$.
For regular $\K$, we can derive $\q^{\mrm{st}} = \K^{-1}\mm w_{\mrm f} z_f^{\mrm{st}}$.
Thus, the \emph{static equilibrium is set-valued}.

\subsubsection{Loss of memory by regularization}
If an admissible initial displacement, $q_f^{\mrm{st}}$, at the location of the dry friction element is given, this value is preserved in the absence of external loads.
This holds also under dynamic loads provided that the dry friction element remains sticking.
In this sense the dry friction element possesses memory.
One can easily verify that long-term memory is lost by regularization.
Consider the above example for regularization, $z_{s,\mrm{reg}} = \tanh{\dot q_f/\epsreg}$.
The first-order Taylor series expansion of $z_{s,\mrm{reg}}$, around the equilibrium, $q_f=0$, $\dot q_f=0$, is $\dot q_f/\epsreg$.
Hence, the regularized hysteresis element acts as viscous damper near the equilibrium configuration.
In the autonomous case, thus, an initial displacement $q_f^{\mrm{st}}\neq 0$ will asymptotically approach $q_f=0$, as illustrated in \fref{creep}.
This is in contrast to the non-regularized case, where the initial displacement $q_f^{\mrm{st}}$ is maintained.
Hysteresis models rely on \eref{Sign}, which is analog to \eref{Coulomb}.
Thus, all hysteresis models, such as the Bouc/Bouc-Wen, Prager, Dahl, Jenkins, Prandtl, Valanis elements can be \emph{sticking} analogous to the Coulomb dry friction element, and hence possess memory.
This also holds for 2D and 3D frictional contact elements.
In the following, we focus on frictional contact.

\subsubsection{Single vs.~multiple elements; coupling}
Interestingly, even though the static equilibrium is set-valued, the dynamic part of the solution is independent of $q_f^{\mrm{st}}$ (and thus $\q^{\mrm{st}}$) in the considered case of a single permanently sticking dry friction element.
In particular, we still have classical linear normal modes independent of $q_f^{\mrm{st}}$.
We do not provide a detailed proof here, but as this is a quite important observation, let us indicate how this could be formally proven in the following paragraph.
\\
Sticking corresponds to the constraint $q_f=q_f^{\mrm{st}}$.
Without loss of generality, we can introduce new variables to count from the equilibrium configuration, $\Delta\q=\q-\q^{\mrm{st}}$.
Specifically, we can write $\Delta\q = \mm L\q_{\mrm{r}}$, where $\q_{\mrm r}\in\mathbb R^{\ndof-1\times 1}$ and the matrix $\mm L\in\mathbb R^{\ndof\times \ndof-1}$ is defined by $\mm w_f^{\mrm T}\mm L = \mm 0$.
Substituting this into \eref{generalizedEPMC}, and multiplying by $\mm L^{\mrm{T}}$ from the left on both sides, we obtain $\mm M_{\mrm r}{\ddq}_{\mrm{r}} + \mm K_{\mrm{r}}\q_{\mrm r} = \mm 0$, where $\mm M_{\mrm r} = \mm L^{\mrm T}\M\mm L$ and $\mm K_{\mrm r} = \mm L^{\mrm T}\K\mm L$ and $\ddq_{\mrm r} = \ddot{\q}_{\mrm r}$.
Thanks to the linearity of the problem, we obtain an eigenvalue problem with the same coefficient matrices for every value of $q_f^{\mrm{st}}$ (and thus $\q^{\mrm{st}}$).
Hence, we obtain the same linear normal modes independent of $q_f^{\mrm{st}}$.
\\
The above finding that the dynamic part of the solution is independent of $q_f^{\mrm{st}}$ holds only if the problem is linear under imposed constraint $q_f=q_f^{\mrm{st}}$.
As soon as there is another nonlinear element, this independence is generally lost.
If we add a smooth nonlinear spring, as illustrated in \fref{Jenkins_Frequency}, a different equilibrium configuration corresponds to a different initial force in this spring, which leads to a different tangent stiffness.
Consequently, we obtain different linear normal modes, and, in particular, different linear natural frequencies, for each $q_f^{\mrm{st}}$ (\fref{Jenkins_Frequency}).
The situation is similar if we replace the smooth nonlinear spring by a unilateral spring or a 2D / 3D contact element.
Depending on the value of $q_f^{\mrm{st}}$, those elements may be open and have a specific gap, or closed and have a specific normal load.
\begin{figure}[h!]
    \centering
    \includegraphics{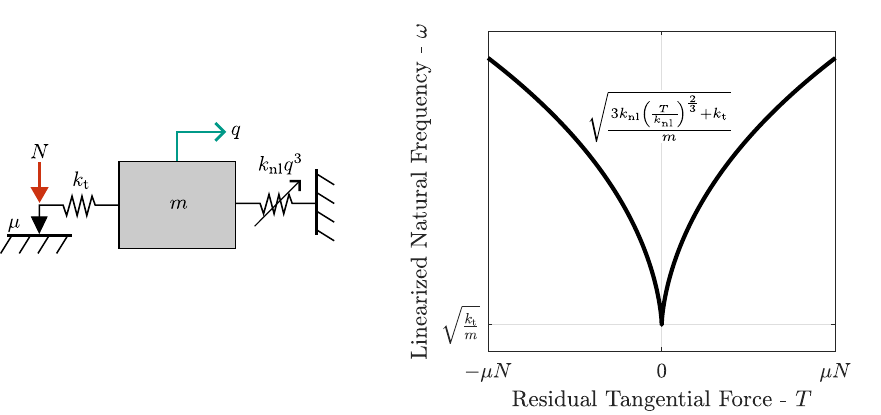}
    \caption{Set-valued linear natural frequency of an oscillator with cubic spring and Jenkins element.}
    \label{fig:Jenkins_Frequency}
\end{figure}
\begin{figure}[h!]
    \centering
    \includegraphics{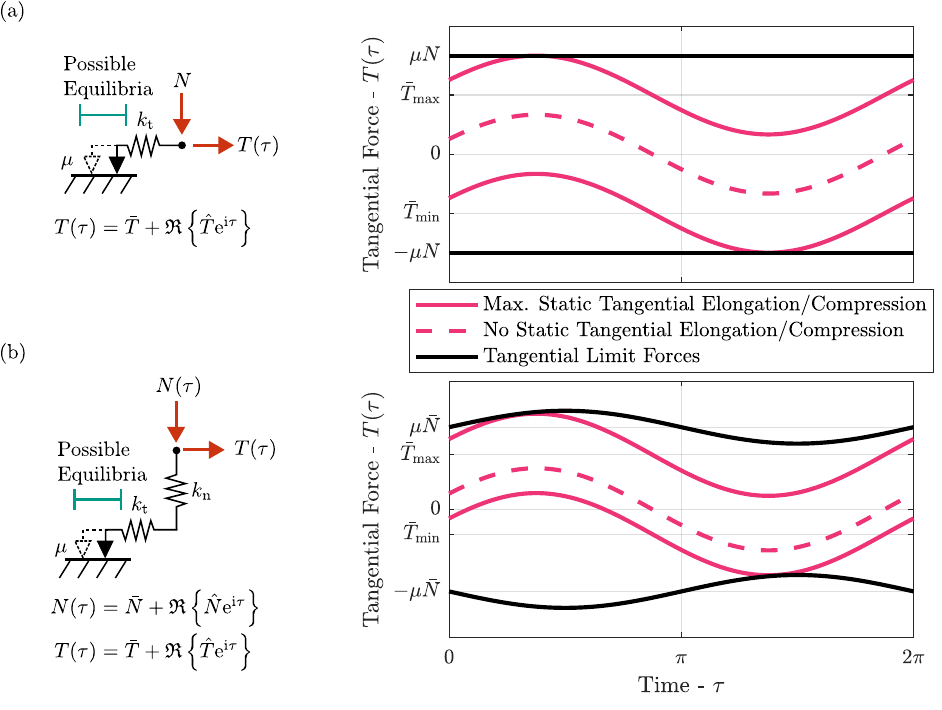}
    \caption{Set-valued static equilibrium position, and effect of the given equilibrium position on the dynamic tangential forces of (a) a 1D, and (b) a 2D Jenkins element under harmonic input.}
    \label{fig:Jenkins_Equilibria}
\end{figure}
\\
The above leads to the notion of \emph{set-valued modal parameters already in the linear case}.
Under some conditions, periodic motions may be independent of the memory residing in hysteresis elements, or the effect of this memory may be negligible.
This is further discussed below.

\subsubsection{Erosion vs.~preservation of memory under periodic loading}
The erosion or preservation of memory under periodic loads has been studied primarily in the realm of linear-elastic solids subjected to frictional contact.
The memory resides within the permanently sticking parts of the contact interface.
More specifically, it is preserved in the form of the relative tangential displacement there.
Since this displacement remains after the system has settled to a static equilibrium configuration, it is called \emph{residual slip}.
In the case of the 1D dry friction element discussed before, this residual slip would be quantified by $q_f^{\mrm{st}}$.
\\
Consider now the case where the system is subjected to cyclic loads.
The long-term behavior of the system then hinges on the preservation or erosion of its memory.
Specifically, when all elements experience recurrent sliding and / or lift-off (no permanently sticking elements), the system eventually loses its memory; \ie, the long-term behavior is independent of the initial static equilibrium \cite{Klarbring.2007}.
Conversely, if at least one element is permanently sticking, the long-term behavior generally depends on the residual slip in those elements.
In the case of a linear-elastic 3D solid, in particular, the residual slip affects the dynamic long-term behavior if normal-tangential coupling is present, meaning that the normal displacement is influenced by the friction force.
Such a coupling may stem from the pairing of dissimilar materials \cite{Barber.2008,Ponter.2016,Flicek.2017}, the alignment of two contacts under an angle (geometric coupling), or due to the elastic coupling between normal and tangential contact directions via the underlying flexible structures, not necessarily with respect to the same contact area, but possibly among different contact areas.
\\
In the case of a real technical device or system, the value of the slip in permanently sticking contacts depends on the history (assembly; deterministic and random quasi-static and dynamic loads), and is unknown in practice.
The evolution of the mean components of contact stresses and slip under vibrations is referred to as settling \cite{Brake.2019,Brake.2021}.
Settling is viewed as one of the main reasons for non-repeatability of vibration tests.
In the context of friction damping and jointed structures, research on residual slip and settling goes back at least to the late 1990s \cite{yang1998e} and continues to be an important active research area \cite{firr2009,firr2011,Zucca.2014,Ferhatoglu.2025,Balaji.2026}.
Experimental results show that the resonant vibration level of a system containing friction contacts can vary by $300\%$ depending on the residual slip \cite{Botto.2018,Hartung.2018,Gastaldi.2021}.
This clearly demonstrates that the described phenomenon is not a technical nuance.
\\
From the above discussion, we can infer the following for periodic solutions of \erefs{generalizedEPMC}-\erefo{c}:
For sufficiently high vibration amplitudes, all contacts are expected to undergo recurrent sliding and / or liftoff.
The system may then settle onto the same periodic orbit, regardless of the initial conditions.
At sufficiently high vibration amplitude, thus, locally single-valued nonlinear modal parameters are expected (provided that no further bifurcations occur).
In contrast, set-valued nonlinear modes are generally expected at smaller amplitudes.

\subsubsection{Summary and practical implications}
The above discussion on hysteresis implies that neither the static equilibrium, nor the linear normal modes, nor the nonlinear modes are locally single- but generally set-valued.
This is a physically real, experimentally observable phenomenon.
Existence and uniqueness proofs of EPMC modes are therefore bound to fail in the general case.
\\
This leaves an important open question:
How to gain confidence into existence and deal with non-uniqueness / set-valued modal parameters in practice?
To gain confidence into existence, we recommend \emph{numerical convergence studies}.
As discussed in \ssref{comp}, a popular method for computing nonlinear modes according to the EPMC is harmonic balance.
Here, it is common practice to increase the harmonic truncation order until the results do not significantly change anymore.
If the Fourier series of the approximation converges, there should be a nearby exact periodic solution.
Time step integration can be useful to cross-verify the periodic orbits computed with harmonic balance.
To deal with set-valued modal parameters related to residual slip, we recommend uncertainty quantification using numerical optimization \cite{Ferhatoglu.2025}, see also \aref{HB}.
For some systems, the static equilibrium might be known with some certainty, and / or it might be known that the described normal-tangential coupling is negligible.
A justified and practical approach is then to impose the static equilibrium.

\subsection{Computation of nonlinear modes\label{sec:comp}}
Modal parameters in accordance with the EPMC can be identified from physical experiments, as described in \ssref{ENMA}, or from a mathematical model.
The most popular method for constructing nonlinear modes in accordance with the EPMC is harmonic balance.
We describe a possible implementation in \aref{HB}, including the topics of amplitude and phase normalization, numerical path continuation, and the implicit treatment of hysteresis by a time-marching scheme.

\subsection{Limitation: resonant modal interactions\label{sec:interactions}}
For weakly nonlinear systems, secondary modal and / or harmonic contributions are small under the order-$\eps$-non-resonance conditions stated in \eref{epsNonResonanceCondition}.
Resonant modal interactions are associated with strong secondary modal / harmonic contributions.
These are expected already for weakly nonlinear behavior if the non-resonance conditions are violated.
These may also appear in the strongly nonlinear case (where non-resonance conditions based on linear natural frequencies are not meaningful).
If strong secondary harmonic / modal contributions are present, and, at the same time, damping is not very light, the artificial EPMC term may severely distort the dynamics.
If the artificial term severely distorts the invariant manifold, then the constructed nonlinear mode is meaningless in the sense that it does not adequately represent the underlying autonomous system, and it cannot be expected to accurately describe the periodic response to resonant harmonic forcing.
\\
If there are resonant modal interactions, the system no longer behaves as single nonlinear modal oscillator; \ie, the truncation to a single nonlinear mode is invalid.
In that regime, it is impossible to define meaningful modal parameters, such as a modal frequency, since the dynamics take place on a higher-dimensional (more than two-dimensional) invariant manifold, and the flow on this manifold generally features more than one fundamental frequency.
With this, the EPMC shares an important limitation with the truncation to a single nonlinear modal oscillator (\cf \sref{SNMT}).
When constructing a nonlinear mode, \ie, when carrying out a nonlinear modal analysis, either by computation or by testing, one should seek for indications of resonant modal interactions.
This way, one can determine the range of utility of the EPMC (meaningful modal parameters) and the SNMT (validity of truncating to single modal oscillator).
There are no established criteria to distinguish weak from strong modal / harmonic contributions or resonant modal interactions in the strongly nonlinear case.
We propose such a criterion in the following.
\\
Given a mathematical model, one can suppress all linear normal modes other than the considered one (by conventional modal truncation).
If this truncation has no significant effect on the resulting dynamics, one can speak of \emph{negligible modal interaction}.
For increasing amplitude, weak secondary modal and harmonic contributions generally appear.
Consequently, the periodic modal oscillation no longer takes place in a plane nor along an ellipse in state space (\fref{NonlinearModeTheory}).
Weak secondary modal / harmonic contributions are also referred to as \emph{mode warping}.
This interaction is inherently captured within the EPMC, and, by itself, does not violate the truncation to a single nonlinear mode, as shown in \ssref{RubBerOne}.
\begin{figure}[h!]
    \centering
    \includegraphics{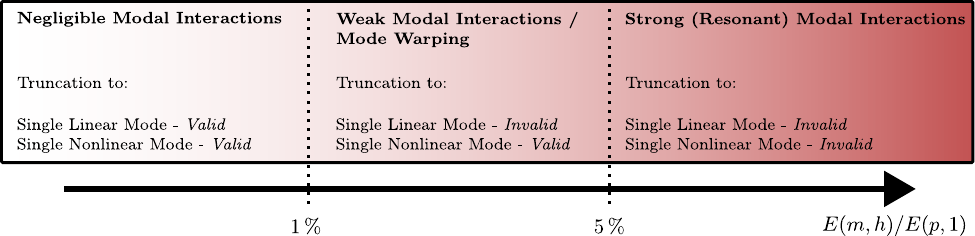}
    \caption{Conditions on the validity of the truncation to a single linear or nonlinear mode.}
    \label{fig:Modal_Interactions}
\end{figure}
\\
To distinguish between weak, strong and resonant contribution, it is useful to quantify modal and harmonic contributions.
In accordance with the perturbation analysis in \aref{intrusiveness}, we measure these contributions in terms of the linear normal modes of the underlying conservative system.
Specifically, we introduce $E(m,h)$, which is the contribution of mode $m$ and harmonic $h$ to the period-average of the mechanical energy 
\ea{
E(m,h) = \frac14\left(~ \left(h\ommod\right)^2 ~+~ \omega_m^2 ~\right) \left|\hat{\eta}_{m,h}\right|^2\fk \quad m=1,\ldots,\ndof\fk\quad h=0,1,\ldots\fk\label{eq:Emh}
}
where $\hat{\eta}_{m,h} = \philinm^{\mrm{T}}\M\hat{\q}_h$ is the $h$-th Fourier coefficient of the periodic oscillation of the coordinate of linear normal mode $m$.
In an experimental setting, where $\philinm^{\mrm{T}}\M$ is not directly available, one can estimate $\hat{\eta}_{m,h}$ using the pseudo-inverse of the modal matrix, \ie, the matrix containing the mass-normalized modal deflection shapes as columns \cite{Woiwode.2024}.
\\
Suppose we analyze the nonlinear mode departing from linear normal mode $p$.
It is then useful to scale all other contributions by $E(p,1)$, \ie, the fundamental harmonic of considered mode $p$.
Harmonic $h$ of mode $m$ is defined to have a \emph{strong contribution} if $E(m,h)/E(p,1)$ exceeds a certain threshold, say $5\%$.
If, in addition, $E(m,h)/E(p,1)$ reaches a local maximum under variation of the amplitude, we define this as $1:h$ \emph{resonant interaction} between mode $m$ and mode $p$.
In some cases branching points occur under variation of the amplitude, which may also invalidate the truncation to a single nonlinear mode.
\\
In \sref{use}, we illustrate examples ranging from mode warping to resonant interactions.
In particular, it will be demonstrated that the nonlinear modal analysis reveals the frequency-amplitude windows in which resonant interactions are to be expected and in which not.
This permits to estimate, posterior to the modal analysis, in what ranges the obtained modal parameters are meaningful and the truncation to a single nonlinear mode is valid.

\subsection{Discussion of alternatives to the EPMC\label{sec:definitions}}
Recall that there is scientific consensus on the definition of nonlinear modes in the conservative case, where periodic motion concept and invariant manifold concept yield fully consistent results (\ssref{conservative}).
In the presence of dissipation, one has no longer periodic autonomous motions.
Here, the EPMC cheats in the sense that it makes the motions periodic using an artificial negative damping term.
An alternative is to accept that the autonomous motions are not periodic, which we refer to as \emph{damped motion concept}.
One can then either seek to compute the typically decaying (or pseudo-periodic) oscillations directly, or construct the invariant manifold they occupy.
Before addressing those two different approaches, it is useful to discuss the general benefits of the EPMC over the damped motion concept.
\\
An important benefit of the EPMC over the damped motion concept is that there are well-established analytical and computational methods available for periodic solutions, while there are much fewer in the pseudo-periodic case.
Periodic oscillations are also favorable for testing (\cf~\ssref{ENMA}):
First, one can observe the steady state over several periods to mitigate the effect of inevitable noise.
Second, to let a system decay autonomously, one has to remove the excitation without distortion, which is difficult in practice, or even impossible in the case of base excitation.
When testing periodic oscillations, the excitation can simply persist.
Further, the nonlinear modes according to the EPMC, whether identified from a physical experiment or a mathematical model, better represent periodic behavior.
More specifically, when truncating to a single nonlinear mode, one obtains more accurate results for (steady-state) periodically forced and / or self-excited oscillations if one uses the modal parameters obtained with the EPMC rather than with the damped motion concept, as shown in \cite{Jahn.2019b,Sun.2021}.
Conversely, one can expect that the damped motion concept better represents the decaying oscillations.
However, the freely decaying oscillations along a damped invariant manifold are of zero technical relevance.
Freely decaying oscillations are, of course, of very high technical relevance under impulsive/shock-type load.
But such a load will excite a large number of modes which determine, in particular, the early dynamics immediately following the load application.
Perhaps the trajectory is attracted to an invariant manifold associated with one of the modes after a while.
But this later time section is characterized by relatively low vibrations, and is, thus, not of primary engineering importance.

\subsubsection{Damped motion concept: Constructing the invariant manifold}
Shaw and Pierre \cite{shaw1991} proposed to define a nonlinear mode as the invariant manifold containing the autonomous damped oscillations that decay towards an equilibrium configuration.
As it turns out, this definition generally does not lead to unique results \cite{Neild.2015}.
Haller  and Ponsioen tackled this with the Spectral Sub-Manifold definition \cite{Haller.2016}.
Uniqueness is guaranteed if the order of the expansion used to obtain an asymptotic approximation to the Spectral Sub-Manifold is at least equal to the so-called \emph{spectral quotient} $\Sigma$ plus one.
Using the nomenclature from \ssref{justification}, we have
\ea{
\Sigma = \operatorname{Int}\left[\frac{\max\limits_{m\neq p} \Dmodm\ommodm}{\Dmodp\ommodp}\right]\fk \label{eq:sigma}
}
where the denominator is the decay rate of the considered (or master) mode $p$, and the numerator is the strongest decay rate among all remaining (or slave) modes $m\neq p$.
As pointed out by Touzé \cite{Touze.2024}, $\Sigma$ goes to infinity in the case of continuum models, since $\ommodm\to\infty$ as $m\to\infty$ while $\Dmodm\neq 0$.
For a reasonably fine FE model, $\Sigma$ is so high that uniqueness would require prohibitively large expansion orders.
\\
An important restriction of the classical Spectral Sub-Manifold definition is that it is only applicable to continuous ordinary differential equation systems.
As discussed in \ssref{problem}, hysteresis and contact generally lead to non-smooth differential-algebraic equation systems.
Hence, regularization would be needed to achieve applicability.
Further, the available methods for computing Spectral Sub-Manifolds are designed for low-order polynomial nonlinear behavior, where asymptotic expansion is a useful and efficient approach.
In contrast, accuracy cannot be expected for reasonable expansion orders and/or over a wider amplitude range, in the case of regularized non-smooth behavior such as hysteresis or contact.
We demonstrate this numerically for a simple example in \ssref{SSMfail}.

\subsubsection{Damped motion concept: Computing the decaying oscillations}
Laxalde and Thouverez \cite{laxa2009} proposed to compute the autonomous oscillations of non-conservative systems using a truncated Fourier series with decaying coefficients.
Interestingly, their Fourier-based approximation method yields a governing equation system very similar to \eref{HBeq}, \ie, when applying harmonic balance to compute an EPMC mode.
Further, the Fourier coefficients of the nonlinear forces are evaluated for periodic displacement and velocity input, arguing that the decay is negligible over a single period, for the technically relevant case of light damping.
A benefit of the EPMC over the described approach is the aforementioned more accurate representation of periodic dynamics \cite{Jahn.2019b,Sun.2021}.
Also, the EPMC permits to use any method for computing periodic solutions, including Shooting and orthogonal collocation, not just a specific Fourier-Galerkin method.
Finally, stability theorems and bifurcation analysis techniques are available for periodic limit states, but not for decaying oscillations.

\subsubsection{Phase-resonance nonlinear modes}
The phase-resonance nonlinear modes defined by Volvert and Kerschen \cite{Volvert.2021} have the important benefit that they capture also secondary (\eg super-harmonic) resonances.
In contrast, the EPMC aims to define a reduced space for approximating, in particular, primary resonances.
A benefit of the EPMC is that it simplifies to the conventional periodic motion concept in the conservative case, which, in turn, is fully consistent with the Lyapunov subcenter manifolds.
Such a consistency cannot be claimed for phase-resonance nonlinear modes.
Indeed they require damping; \ie, they are not defined in the undamped case, where non-zero resonant forcing would lead to unbounded behavior.
Further, as established in \arefs{intrusiveHarmonicForcing}-\arefo{nonintrusive}, the external forcing term, needed for phase-resonance nonlinear modes, is generally more intrusive than the artificial EPMC term.
Consequently, the resulting modal parameters have a higher sensitivity to the selected force pattern.
Finally, an important benefit of the EPMC is its applicability to self-excited systems.

\subsubsection{Quasi-static nonlinear modes}
By quasi-static nonlinear modes we mean modes whose amplitude-dependent parameters are obtained by so-called \emph{quasi-static modal analysis} (QSMA) \cite{Allen.2016}.
An important benefit of QSMA is that it is known to be useful for systems featuring hysteresis and contact.
\\
The idea of QSMA is as follows:
First, a conventional modal analysis step is done by assuming linear behavior around the considered static equilibrium configuration.
Second, a static load of the form, $\M\philinp\alpha$ is applied, while the scale factor $\alpha$ is successively increased.
From the results, an initial loading curve can be computed in the modal force-displacement diagram.
From this curve, a hysteresis cycle can be constructed for each computed displacement level using the Masing rules.
From those results, finally, one obtains an estimate of the natural frequency and the damping ratio, of the considered mode, as function of the displacement level \cite{Allen.2016,Lacayo.2019b}.
\\
An important benefit of QSMA is that all demanding analysis steps can be done with conventional FE tools.
QSMA is a widespread method for jointed structures.
The maturity of the method has been demonstrated for real-world applications, including the Orion Multi-Purpose Crew Vehicle \cite{Allen.2020}.
An important deficiency of QSMA is that it is limited to weakly nonlinear behavior (\eg only a few percent modal frequency shift), and scenarios where the (global) modal deflection shape does not change significantly.
Locally at a contact or hysteresis element, the deflection shape may change substantially with the displacement.
This is generally allowed in QSMA.
Still the deviation between the actual deflection shape and that used in the applied forcing gives rise to some inconsistency, which limits the accuracy of that method.
In addition, since the common implementation of QSMA relies on the Masing rules, which are restricted to fixed normal load, inaccurate results are obtained in the case of substantial normal load variation, or even recurrent opening-closing events \cite{NajeraFlores.2023}.
Finally, due to the restriction to quasi-static analysis, the method is not applicable to nonlinear behavior that depends on velocities or accelerations.

\section{Truncation to a single nonlinear mode\label{sec:SNMT}}
As mentioned before, a nonlinear mechanical system can be simplified to a single nonlinear modal oscillator.
This truncation is formalized by the Single-Nonlinear-Mode Theory (SNMT), also referred to as single nonlinear mode method or similar.
The main restriction is that resonant modal interactions, as defined in \ssref{interactions}, remain absent.
In \ssref{derivation}, we explain how to obtain the governing equation of the modal oscillator, using an invariant manifold obtained with the EPMC as reduced basis.
Subsequently, we discuss previous versions and alternative ways to this equation (\ssref{previous}).
Further, we explain the relation to the energy balance method (\ssref{energyBalance}) and the conventional truncation to a single linear mode (\ssref{linearModeTruncation}).

\subsection{From nonlinear mode to modal oscillator equation\label{sec:derivation}}
As point of departure, we consider the following differential equation system:
\ea{
\M\ddq + \K\q + \fnl\left( \q, \dq, \ddq, \z, \dz \right)
= \mm f &=& \begin{cases}
-\mm D \dq & \text{light damping}\\
\mm f_{\mathrm{ex}}(t) & \text{imposed forcing}\\
-\cpl & \text{coupling forces (for sub-structuring)}
\end{cases}\fp \label{eq:extendedODE}
}
Compared to \eref{generalizedEPMC}, the right-hand side is non-zero.
It generally contains additional terms (light damping; imposed forcing; coupling forces).
All additional terms are optional, \ie, each of them can be present or not.
Those terms are included to make the reduced model as widely applicable as reasonably possible.
Besides \eref{extendedODE}, \eref{c} still holds.
\\
The invariant manifold associated with a given nonlinear mode, defined in accordance with the EPMC (\erefs{generalizedEPMC}-\erefo{c}), will serve as \emph{reduced basis}.
For the theory in this section, it does not matter whether the considered nonlinear mode departs from a linear one or it is isolated.
In practice, one selects the nonlinear mode based on the considered load scenario.
Under imposed periodic loading, for instance, primary resonances may occur, where an excitation frequency coincides with a modal frequency.
The associated mode should then be selected for the truncation.
In the autonomous case, a conventional eigenvalue analysis of the underlying linear system reveals which mode(s) tend(s) to self-excitation, and should be further investigated.
In the following, we assume that an appropriate nonlinear mode has been selected, and its parameters have been obtained in the amplitude range of interest.
\\
It is useful to consider the invariant manifold in its spectral (Fourier) decomposition.
For the invariant displacement manifold, we can write
\ea{
\qIM\left(a,\tau\right) = \Re\left\{\sum\limits_{h=0}^\infty~\hat{\q}_h(a)~\ee^{\ii h \tau}~\right\}\fp \label{eq:NMreducedBasis}
}
The manifold is parameterized by two coordinates, amplitude $a$ and phase $\tau$.
As pointed out in \ssref{problem}, besides the displacement manifold, we have a velocity manifold $\vIM(a,\tau)$ and a constraint manifold $\zIM(a,\tau)$.
\\
It seems useful to stress that expressing the invariant manifold as in \eref{NMreducedBasis} \emph{does not imply that harmonic balance} has to be applied for its computation.
In fact, we only have to assume that the periodic solutions $\q$, $\dq$ and $\z$ of \erefs{generalizedEPMC}-\erefo{c} have convergent Fourier series.
This is the case if $\fnl$, $\mm b$ are at least piecewise continuous functions in all arguments with piecewise continuous derivatives, as discussed in \aref{continuity}.
\\
For convenience, we define the modal amplitude $a$ and the \emph{modal deflection shape} $\mm\varphi(a)$ as follows:\footnote{Note that $a$ differs from the modal amplitude $\amod$ defined in \aref{HB}.}
\ea{
\hat{\q}_1(a) &=& a\,\mm\varphi(a)\fk \label{eq:anormTwo}\\
\mm\varphi^{\mrm H}(a)\,\M\,\mm\varphi(a) &=& 1\fp \label{eq:anormOne}
}
%
The most general form of SNMT relies on slow-fast decomposition, and allows for slowly time-varying parameters.
More specifically, the time variation is to be slow compared to the fast oscillation with period $T=2\pi/\Omega$.
Herein, $\Omega$  is either the excitation frequency (under imposed forcing near primary resonance), or it is the modal frequency $\ommod$ in the autonomous case.
It is then useful to introduce
\ea{
\tau = \theta + \int\limits_0^t\Omega(\overline t) \dd \overline t\fk\label{eq:tau}
}
where $\theta$ is the phase lag, which is allowed to slowly modulate in the sense that $|\dot{\theta}|\ll\Omega$.
The oscillation frequency $\Omega$ itself is also allowed to change slowly with time.
\\
By substituting \eref{NMreducedBasis} into \eref{extendedODE}, averaging over one period of the fast oscillation, and requiring the residual to be orthogonal to the invariant manifold, one obtains
\ea{
2\ii \Omega\left(\dot a +\ii a\dot\theta\right) + \left(~-\Omega^2 + 2\Dmod\left(a\right)\ommod\left(a\right)\, \ii\Omega + \ommod^2\left(a\right)~\right)a = \mm\varphi\herm\left(a\right)\,\hat{\mm f}_1 \ee^{-\ii\theta} \fp \label{eq:SNMT}
}
This is the \emph{central equation of SNMT}.
Details on the mathematical derivation are provided in \aref{derivationSNMT}.
\\
\eref{SNMT} is a first-order ordinary differential equation, governing the slow time evolution of the modal oscillator in terms of the amplitude $a$ and the phase lag $\theta$ (\emph{reduced dynamic model}).
Besides the aforementioned assumption of slow-fast decomposition (irrelevant at steady state), the derivation requires the additional terms summarized in $\hat{\mm f}_1$ (see right-hand side of \eref{extendedODE}) to be sufficiently small so that they do not significantly distort the invariant manifold.
Also, it must hold that $\Omega\approx\ommod$, and the fundamental harmonic of the modal oscillation must be dominant.
The last point is ensured, by definition, in the absence of resonant modal interactions defined in \ssref{interactions}.
The dominance of the fundamental harmonic is exploited by requiring that the residual is orthogonal with respect to the fundamental harmonic of \eref{NMreducedBasis} only (\cf~\aref{derivationSNMT}).
This permits to express the nonlinear terms in \eref{SNMT} in explicit form, dependent only on the already available quantities $\ommod(a)$, $\Dmod(a)$ and $\mm\varphi(a)$.
The price to pay is a slight inaccuracy if higher harmonics become prominent \cite{Sun.2020b}.
\\
\eref{SNMT} is very simple and still very powerful.
We discuss the usefulness of this equation for various engineering tasks comprehensively in \sref{use}.

\subsection{Previous versions and alternative ways to the modal oscillator equation\label{sec:previous}}
Single Nonlinear Mode Theory is often attributed to Szemplinska-Stupnicka \cite{Szem1979}.
Indeed, an equation similar to that in \eref{SNMT} is derived in \cite{SzemplinskaStupnicka.1975}.
A central theme of the work of Szemplinska-Stupnicka was to account for secondary modal contributions, \ie, a change of the modal deflection shape with amplitude.
This was shown to improve accuracy compared to the conventional truncation to a single linear mode (amplitude-independent deflection shape).
Among others, the work of Szemplinska-Stupnicka illustrates that linear viscous damping effectively leads to amplitude-dependent modal damping due to the amplitude-dependence of the mode shape (and the modal frequency).
\\
It is useful to emphasize that the work of Szemplinska-Stupnicka was restricted to nonlinear modes of smooth conservative systems.
Further, while secondary modal contributions were allowed, secondary harmonic contributions were excluded by Szemplinska-Stupnicka.
Even though \eref{SNMT} is obtained requiring orthogonality of the residual to the fundamental harmonic only, the secondary harmonic contributions are implicitly accounted for in our approach when constructing the nonlinear mode (during nonlinear modal analysis).
Also, the proposed SNMT consistently accounts for secondary harmonic contributions in the synthesis (\eref{NMreducedBasis}).
We illustrate the importance of such secondary harmonics within the range of utility of SNMT in \ssref{analysis}.
Finally, the method of Szemplinska-Stupnicka is restricted to the steady state ($\dot a = 0$, $\dot\theta = 0$).
As demonstrated in \ssref{analysis}, the modulation terms are useful for analyzing stability, studying basins of attraction of limit states, and for parameter sweeps such as a transient resonance passage (where the excitation frequency is continuously varied).
\\
For vanishing modulation terms $\dot a=0$, $\dot{\theta}=0$ (steady state), \eref{SNMT} seems quite intuitive.
Thus, it may be obtained as an ad-hoc generalization of the conventional truncation to a single linear mode to amplitude-dependent modal parameters.
Equations similar to \eref{SNMT} (without modulation terms) can be found also in the work of Jezequel \etal \cite{seti1992}, Imregun \etal \cite{chon2000a}, and Özgüven \etal \cite{Ozer.2009,Aykan.2013}.
The derivations in all those studies rely on the describing function method, or equivalently, on single-term harmonic balance (also called Krylov-Bogoliubov method). 
Thus, secondary harmonic contributions are excluded, just like in the work of Szemplinska-Stupnicka (as opposed to the SNMT presented herein).

\subsection{Relation to the energy balance method\label{sec:energyBalance}}
For sufficiently light linear damping, one may expect that the modal parameters, $\omega(a)$ and $\mm\varphi(a)$, and the invariant manifold are very close to the conservative limit case.
It may thus be justified to construct the nonlinear mode of the underlying conservative system, and to superimpose light damping and forcing as additional terms on the right-hand side of \eref{extendedODE}.
With this, we strictly have $\Dmod=0$ in \eref{SNMT}.
Under the conditions of steady state ($\dot a = 0$, $\dot\theta = 0$) and resonance ($\Omega=\ommod$), \eref{SNMT} then yields the condition
\ea{
\left|\mm\varphi\herm\left(a\right)\,\hat{\mm f}_1\right|= 0\fp \label{eq:energyBalance}
}
This condition was postulated in \cite{Hill.2015}, and used to calculate steady-state resonant forced responses.
That technique is now commonly referred to as \emph{energy balance method}.
The energy balance method is restricted to the resonant case.
Consequently, it does not provide a means to obtain the vibration response away from the conservative backbone.
This is in contrast to SNMT, which permits to obtain frequency response curves, including isolated branches, analyze stability, and more.
\\
Note that \eref{energyBalance} involves only the fundamental harmonic.
Kuether \etal \cite{Kuether.2015} proposed to augment the energy balance method to account for additional harmonics.
An equivalent condition was later derived in \cite{Cenedese.2019} via Melnikov function analysis.
The considered setting in \cite{Cenedese.2019} encompasses weak, smooth, possibly nonlinear damping.
A downside of the energy balance approach is that it does not yield explicit expressions of the nonlinear terms.
Instead, one generally has to evaluate integrals involving the nonlinear damping along the periodic orbits, which may lead to considerable computation effort.
Since the augmented energy balance accounts for multiple harmonics, the results will generally deviate from the SNMT presented herein.
In the regime of validity of EPMC and SNMT, resonant modal interactions must be absent, so that, by definition, the fundamental harmonic dominates.
Consequently, the difference between single- and multi-harmonic energy balance is not expected to be significant in this regime.

\subsection{Relation to the conventional truncation to a single linear mode\label{sec:linearModeTruncation}}
The conventional truncation to a single linear mode presumes an amplitude-invariant deflection shape.
As mentioned before, this was recognized as important limitation by Szemplinska-Stupnicka, which motivated her to work on the single nonlinear mode method.
For weakly nonlinear systems, one may expect that the modal deflection shape remains in good approximation constant.
On the other hand, already a local change of the stiffness may have a prominent effect on the global deflection shape.
To illustrate this, we consider a cantilevered beam with a cubic spring at its free end (as in \fref{NLvib2}(a)).
For sufficiently small amplitude, the nonlinear spring has negligible effect, so that the system behaves as if the nonlinear element was absent.
For sufficiently high amplitude, the effective stiffness of the nonlinear spring goes to infinity.
Consequently, the system behaves as if it was constrained at the location of the nonlinear element (presuming the mode does not localize in the nonlinear spring).
The effect of the mode shape variation on the amplitude-dependent frequency is illustrated in \fref{linearLimitCases}(a).
The situation is similar if we replace the smooth nonlinear spring by a symmetric rigid barrier with a certain gap/clearance.
If we replace the spring by a Coulomb dry friction element, the situation is reversed:
For sufficiently small amplitude, the element is sticking, which represents a tight constraint.
For sufficiently high amplitude, the element is almost permanently sliding.
Consequently, the friction limit force becomes negligible compared to the linear forces in the system, and the system behaves as if the friction element was absent.
\begin{figure}[h!]
    \centering
    \includegraphics{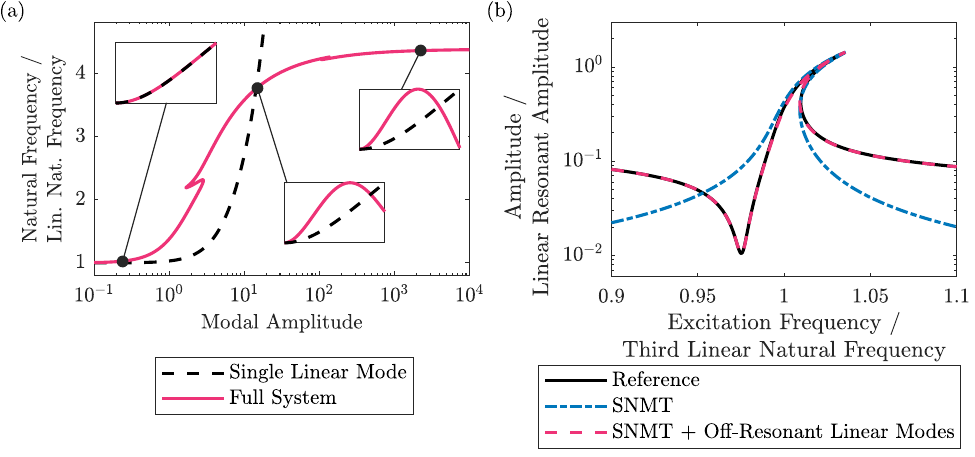}
    \caption{Analysis of the cantilevered beam with cubic spring from \fref{NLvib2}(a):
    (a) fundamental natural frequency of the full system and its single linear mode approximation (inner panels show modal deflection shape; clamping left end; cubic spring right end), and (b) frequency amplitude curve around the third natural frequency for concentrated harmonic forcing applied at $0.9\ell$ from the clamping, according to single nonlinear mode theory (SNMT) and SNMT plus off-resonant linear modes.
    }
    \label{fig:linearLimitCases}
\end{figure}
\\
EPMC and SNMT explicitly account for secondary modal contributions and, thus, a change of the modal deflection shape (mode warping).
Here, higher accuracy is generally expected than in the case of the conventional truncation to a single linear mode.

\subsection{Superposition of off-resonant linear modes\label{sec:superposition}}
It has been proposed in the past to augment the single-nonlinear-mode approximation by linearly superimposing the contributions of off-resonant linear modes.
In this section, we discuss under what conditions this somewhat debatable practice might be useful and when it should not be done.
We consider the nonlinear mode departing from linear mode $p$.
The associated amplitude-dependent modal frequency is $\ommodp(a)$, the damping ratio is $\Dmodp(a)$, and the invariant displacement manifold is $\qIMp(a,\tau)$.
\\
For simplicity, we assume harmonic forcing with imposed time-constant frequency $\Omega$ here, so that $\mm f = \Re\left\{\hat{\mm f}_1\ee^{\ii\Omega t}\right\}$.
At steady state, the approximate solution \eref{NMreducedBasis} of \eref{extendedODE} is then augmented as
\ea{
\q \approx \qIMp\left(a,\tau\right) + \Re\left\{\sum\limits_{m\neq p} \philinm \frac{\philinm^{\mrm T}\hat{\mm f}_1}{-\Omega^2 + 2\Dlinm\omlinm \ii\Omega + \omlinm^2}\ee^{\ii\Omega t}\right\}\fk\label{eq:offRes}
}
by simply adding all remaining modal contributions of the steady-state response as commonly done in linear structural dynamics.
The sum in \eref{offRes} involves all $m\in \lbrace 1,\ldots,\ndof\rbrace\backslash\lbrace p\rbrace$.
For large numbers of degrees of freedom $\ndof$, one may restrict the sum to a subset of modes, \eg those with $\omlinm$ closest to $\omlinp$ and / or a static correction term.
\\
The main theoretical concerns with \eref{offRes} are that, first, such a linear superposition is generally invalid, and, second, the superimposed terms should actually be negligible.
Let's discuss the magnitude of the superimposed terms first.
SNMT is valid if nonlinear mode $p$ dominates.
This is expected, in particular, if $\Omega\approx\ommodp$, \ie, we are close to a primary resonance with mode $p$.
Assuming that mode $p$ is well-separated, the term $\left|\omlinm^2-\Omega^2\right|$ is large for all $m\neq p$.
For light damping, $\Dlinm \ll 1$, thus, the magnitude of the complex amplitude of each mode $m\neq p$ is expected to be small.
In fact, if any of those were not small compared to the amplitude of mode $p$, the superposition is expected to fail.
\\
Under certain conditions, the superposition in \eref{offRes} is actually be useful.
First, at the \emph{transition to the quasi-linear regime}, \ie, at some distance from the resonance peak, the contribution of mode $p$ decreases.
This is illustrated for a numerical example in \fref{linearLimitCases}(b).
In that regime, the frequency response contains the contributions of multiple modes.
If we want to describe the transition to the quasi-linear regime accurately, \eref{offRes} is useful.
As we approach the quasi-linear regime, the superposition becomes valid and ensures consistency with the exact solution in the linear case.
Indeed, nearby anti-resonances may appear, which cannot be approximated by a single mode (\fref{linearLimitCases}(b)).
\\
Second, as in the linear case, the off-resonant contributions are expected to be important if we observe a system at a location \emph{close to a vibration node}, \ie, the corresponding entry of $\mm\varphi_{p}$ is relatively small compared to that of other $\philinm$ with $m\neq p$.
Third, if the forcing $\hat{\mm f}_1$ is such that $\left|\mm\varphi_{p}^{\mrm H}\hat{\mm f}_1\right|$ is relatively small, \ie, if the \emph{forcing is almost orthogonal} to the resonant mode, the off-resonant contributions may be non-negligible.
This is especially true if there are modes $m\neq p$ with relatively large $\left|\philinm^{\mrm T}\hat{\mm f}_1\right|$ and modal frequency $\omlinm$ not too far from $\Omega$.
\\
As stated before, the linear superposition is generally expected to fail.
In the special case where a given \emph{mode does not activate/influence nonlinear behavior}, however, it is valid to superimpose it.
In practice, this may be the case with rigid-body(-type) modes.
In an experimental setting, for instance, free boundary conditions are often mimicked with a soft suspension.
Rigid-body-type motion is then easily excited by numerous causes.
It may then be important to subtract the rigid-body-type motion to accurately identify the deflection shape of the nonlinear (elastic) modes of interest \cite{Pacini.2026}.
\\
In summary, thus, we recommend the superposition of off-resonant linear modes in the following cases:
\begin{itemize}
    \item if the transition to the quasi-linear regime must be captured,
    \item if a coordinate of interest is close to a vibration node of the resonant mode,
    \item if the forcing is almost orthogonal to the resonant mode, or
    \item rigid-body-type modes are likely to be excited (but do not activate significant nonlinear behavior)
\end{itemize}

\section{Usefulness for engineering tasks\label{sec:use}} 
In this section, we give an overview on the usefulness of nonlinear modes in general, and EPMC and SNMT in particular, for various engineering tasks.
The overall aim is to consolidate the knowledge presently scattered over many sources, and illustrate both opportunities and limitations.
\\
In \ssref{analysis}, we focus on the forced response analysis, including potential isolated branches, stability and basins of attraction.
In \ssref{design}, we give an overview of nonlinear-mode-based design, including optimization and uncertainty quantification tasks.
Self-excited systems are addressed in \ssref{selfExcitation}.
In \ssref{substructuring}, we highlight nonlinear-mode-based sub-structuring opportunities.
In \ssref{ENMA}, we show how SNMT allows one to devise testing methods for extracting amplitude-dependent modal parameters from physical experiments, and what one can subsequently do with such data.
\\
Besides reviewing material from previous computational and experimental studies, we present several numerical examples.
These are publicly available at \url{https://github.com/maltekrack/NLvib/EXAMPLES/13_NMoverview}.

\subsection{Analysis\label{sec:analysis}} 
The theory in this section uses the central equation of SNMT, \eref{SNMT}, as point of departure.
For a large part of this section, it does not matter whether the considered nonlinear mode departs from a linear one or it is isolated.
To improve readability, we do not introduce any mode index.
To apply SNMT, we need the amplitude-dependent modal parameters.
Specifically, we need the modal frequency $\ommod(a)$, the damping ratio $\Dmod(a)$, and the mass-normalized modal deflection shape, $\mm\varphi(a)$.
To reconstruct the complete solution in terms of $\q$, $\dq$ and $\z$, including higher harmonic content, we also need approximations of the respective invariant manifold ($\qIM(a,\tau)$, $\vIM(a,\tau)$, $\zIM(a,\tau)$).
\\
In the following, we exclude set-valued static equilibrium configurations (due to sticking hysteresis elements, \cf~\ssref{genUnique}).
This topic is discussed separately in \ssref{design}.
We also exclude bifurcations.
With those cases excluded, the modal parameters are known to evolve at least continuously, as established in \aref{continuation}.
We assume that the modal parameters are readily available as continuous functions.
In practice, the modal parameters are obtained at a discrete sequence of amplitude values, either computationally from a mathematical model (\ssref{comp}), or experimentally from a physical test (\ssref{ENMA}).
Subsequently, an interpolation can be used to obtain a continuous function.
To handle turning points with respect to $a$, one can interpolate along the arc-length.
\\
As pointed out in \ssref{derivation}, the right-hand-side term $\hat{\mm f}_1$ in \eref{SNMT} may describe light damping, imposed harmonic forcing and / or coupling forces.
\emph{Coupling} forces are discussed in \ssref{substructuring}.
\emph{Light damping} forces should be considered by projecting them onto the mode and taking their effect into account in terms of a modified damping ratio.
For linear viscous forces, $\mm f = -\mm D\dq$, for instance, the (fundamental harmonic) projection onto the mass-normalized mode shape is $-\vv\herm\left(\mm D\ii\Omega\vv a\ee^{\ii\theta}\right)$, so that the term $\vv\herm\mm D\vv$ has to be added to $2\Dmod(a)\ommod(a)$.
We assume that light damping has been treated accordingly, and consider $\Dmod(a)$ as properly modified damping ratio.
This leaves \emph{imposed harmonic forces} to be handled.
To this end, we consider $\hat{\mm f}_1$ as imposed with possible slow time-dependence, and we drop the index, \ie, we simply write $\hat{\mm f}$ instead of $\hat{\mm f}_1$ in this section.
\\
We start by splitting the complex scalar \eref{SNMT} into real and imaginary parts, and solve explicitly for $\dot a$ and $\dot\theta$,
\ea{
\dot a &=& -\Dmod\left(a\right)\ommod\left(a\right) a + \frac{1}{2\Omega} \imag{\vv\herm\left(a\right)\,\hat{\mm f} \ee^{-\ii\theta}}=:\flows_1(a,\theta)\fk\label{eq:fone}\\
\dot \theta &=& \frac{\ommod^2(a)-\Omega^2}{2\Omega} - \frac{1}{2\Omega a}\real{\vv\herm\left(a\right)\,\hat{\mm f} \ee^{-\ii\theta}} =: \flows_2(a,\theta)\fp\label{eq:ftwo}
}
We introduce the vector $\mm y = [a;\theta]$, and the vector field $\flow(\mm y) = [\flows_1(a,\theta);\flows_2(a,\theta)]$.
With this, we can compactly write \erefs{fone}-\erefo{ftwo} as
\ea{
\dot{\mm y} = \flow\left(\mm y\right)\fp\label{eq:dotxf}
}
This is an explicit, homogeneous first-order ordinary differential equation system.
\erefFull{dotxf} governs the flow on the invariant manifold of the given nonlinear mode.
For a given solution of the slow flow, the actual flow can be reconstructed by evaluating $\tau$ according to \eref{tau}.
\\
Fixed points of the slow flow, $\mm y_0$ with $\flow\left(\mm y_0\right) = \mm 0$, correspond to periodic orbits on the invariant manifold (\eref{NMreducedBasis}).
To analyze the behavior near a fixed point $\mm y_0$, we introduce the distance $\Delta\mm y = \mm y-\mm y_0$.
For sufficiently small $\Delta \mm y$, we can approximate $\flow$ by its first-order Taylor series expansion around $\mm y_0$.
This yields the linear ordinary differential equation system $\Delta\dot{\mm y} = \mm J\Delta\mm y$, where
\ea{
\mm J &=& \left.\frac{\partial \flow}{\partial \mm y}\right|_{\mm y_0}\fp
}
One can verify from \erefs{fone}-\erefo{ftwo} that $\flow$ is analytic in $\ommod$, $\Dmod$, $\vv$, and $\theta$.
Recall from above that the modal parameters are at least continuous in $a$ with possible kinks; \ie $\mm J$ may jump.
Excluding those singular points, $\mm J$ exists and is single-valued.
The \emph{asymptotic stability} of such a regular fixed point follows from the eigenvalues, $\lambda_1$ and $\lambda_2$, of $\mm J$.
These are defined as the solutions to the eigenvalue problem
\ea{
\left(\mm J - \lambda_j\mm I\right)\mm\chi_j &=& \mm 0\fk\quad j=1,2\fk \label{eq:JEVP}
}
where $\mm I$ is the two-dimensional identity matrix.
If $\real{\lambda_1}, \real{\lambda_2}<0$, the fixed point is asymptotically stable.
If at least one of those real parts is positive, the fixed point is unstable.
\\
Besides the (local) asymptotic stability, one can obtain a global picture of the dynamics on the invariant manifold by illustrating the vector field $\flow(\mm y)$ in the plane $a$ vs.~$\theta$, \ie, the slow flow defined by \eref{dotxf}.
If more than one stable fixed point exists, one can determine the respective \emph{basins of attraction}.
The separating boundary curves (separatrices) can be obtained by numerical backward time integration, starting from the saddle node(s), in the direction of the eigenvector $\pm\mm\chi_j$ with $\real{\lambda_j}<0$. 
\\
One can derive a \emph{closed-form expression of the steady-state frequency-response} as follows.
At steady state, we have $\dot a=0$, $\dot\theta = 0$.
Taking the magnitude on both sides of \eref{SNMT}, one eliminates the unknown phase lag $\theta$.
This way, one obtains a real scalar equation implicitly governing the relation between $a$ and $\Omega$.
Solution curves (1-manifolds) correspond to branches of the frequency response.
The dependence on $a$ may be complicated, and hence a numerical solution would be required in general to solve for $a$.
However, one can exploit that one has a simple quadratic equation in $\Omega^2$.
The solution is
\ea{
\Omega_{\mrm{L,R}} = \sqrt{
\ommod^2\left(1-2\Dmod^2\right) \mp \sqrt{
\frac{\left|\vv\herm\hat{\mm f}\right|^2}{a^2} - \ommod^4\left(1-\left(1-2\Dmod^2\right)^2\right)
}
}\fp\label{eq:closedForm}
}
Herein, $\Omega_{\mrm L}$ corresponds to the part of the amplitude-frequency curve left of the backbone, whereas $\Omega_{\mrm R}$ corresponds to the right part.
The backbone curve is defined as the graph $\Omega = \ommod(a)$ in the plane spanned by $a$ and $\Omega$.
At the resonance peak, the inner radicand vanishes and $\Omega_{\mrm L}=\Omega_{\mrm R}$.
For a given amplitude $a$, $\Omega_{\mrm L}$ and $\Omega_{\mrm R}$ exist only if the inner radicand is non-negative.
This requires sufficiently high forcing.
For $\Dmod > 1/\sqrt 2$, the outer radicand in \eref{closedForm} is negative so that $\Omega_{\mrm L}$ does not exist.
Actually, this is well-known in the linear case, where for higher damping ratios, the resonance peak levels out and merges with the horizontal tangent at $\Omega = 0$, so that the amplitude-frequency curve only consists of the right part described by $\Omega_{\mrm R}$ in \eref{closedForm}.
\\
We remark here that an expression equivalent to \eref{closedForm} was provided already in \cite{gibe2003}.
Apparently, this had been forgotten for a while, and numerical root-finding methods were used instead, until the closed-form solution was independently derived more recently in \cite{Schwarz.2019}.
One should also remark that \eref{closedForm} holds for frequency-independent forcing $\hat{\mm f}$.
In some cases, $\hat{\mm f}$ is a function of $\Omega$.
An example is base excitation, which yields $\hat{\mm f} \sim \Omega^2$.
Near the natural frequency of the considered mode, $\hat{\mm f}$ can usually be approximated well as a polynomial in $\Omega$, so that \eref{SNMT} is still a polynomial in $\Omega$.
If a closed-form solution analogous to \eref{closedForm} is not possible, polynomial root-finding algorithms can be used.
\\
In the following, we illustrate the above theory by a few numerical examples.
In examples 1-3, we revisit well-known systems from the literature, which are smooth.
Examples 2-3 highlight important differences between the backbone of the underlying conservative system and the backbone of the damped system.
They show that it may be useful to consider damping, even if it is light and linear, already when computing nonlinear modes.
Subsequently, in examples 4-6, the opportunities and limitations of EPMC and SNMT are analyzed for systems featuring contact and hysteresis.
Example 6 compares the EPMC against Spectral Sub-Manifolds for a simple system with a hysteresis element.

\subsubsection{Example NM1: Isolated branches, stability, basins of attraction\label{sec:Ponsioen}}
\begin{figure}[!h]
    \centering
    \includegraphics{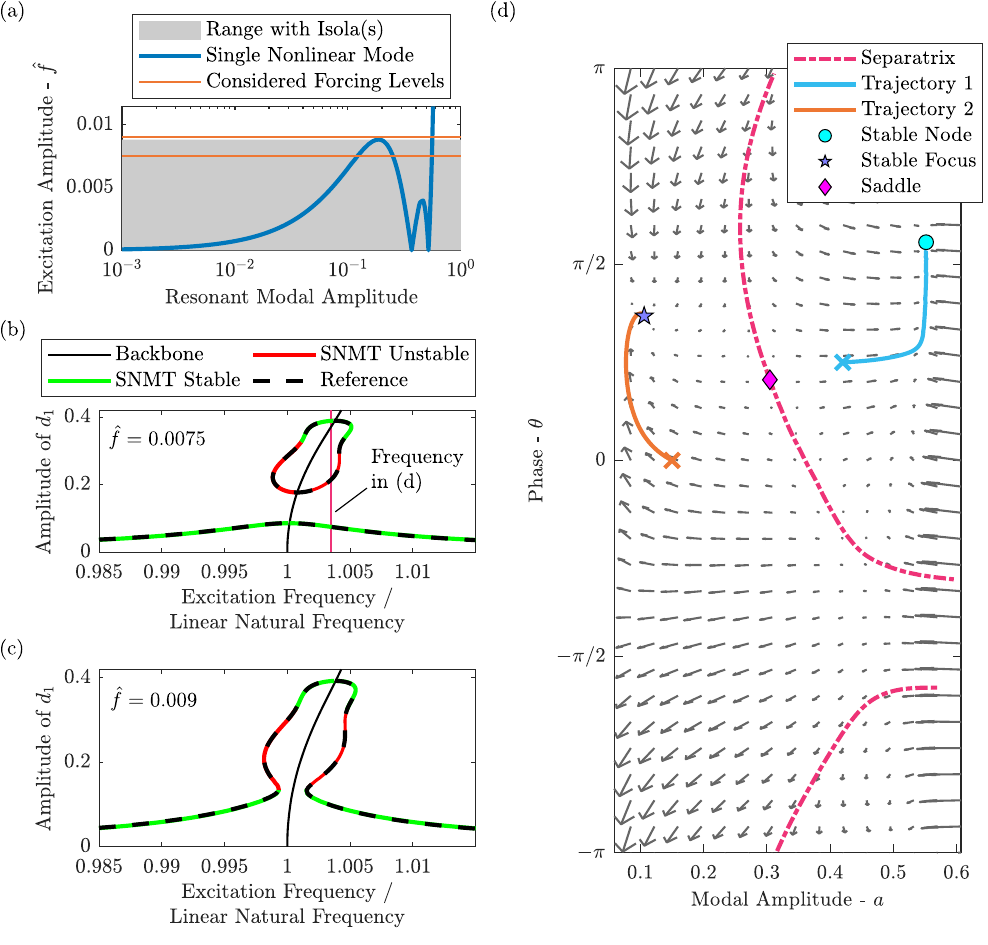}
    \caption{Two-degree-of-freedom system with polynomial stiffness and damping (example NM1): (a) Range of forcing levels with isolated branches (isolas), (b)-(c) frequency response curves, (d) flow on the invariant manifold for $\hat f = 0.0075$, $\Omega = 1.0035\omega_{\mrm{lin},1}$.
    }
    \label{fig:NLVib1_Fig1}
\end{figure}
In this section, we revisit the two-degree-of-freedom system from \cite{Ponsioen.2019}.
This is a smooth system with only low-order polynomial nonlinear terms, governed by the equation of motion
\ea{
    \begin{bmatrix}
    \ddot{d}_1 \\
    \ddot{d}_2
    \end{bmatrix}
    +
    \frac{3}{100}
    \begin{bmatrix}
    1+ \sqrt{3} & -\sqrt{3}\\
    -\sqrt{3} & 1+ \sqrt{3}
    \end{bmatrix}
    \begin{bmatrix}
    \dot{d}_1\\ \dot{d}_2
    \end{bmatrix}
    +
    \begin{bmatrix}
    6 & -3 \\ -3 & 6
    \end{bmatrix}
    \begin{bmatrix}
    d_1 \\ d_2
    \end{bmatrix}
    +
    \frac{1}{10}
    \begin{bmatrix}
    4 d_1^3  - 6 \dot{d}_1^3 + 12  \dot{d}_1^5 \\0
    \end{bmatrix}
    =
    \begin{bmatrix}
    \hat{f} \cos(\Omega t)\\ 0
    \end{bmatrix}\fp
    \label{eq:nlvib1_eom}
}
The fundamental nonlinear mode of the underlying autonomous system ($\hat f=0$) was computed, in accordance with the EMPC, using harmonic balance.
Subsequently, frequency-response curves were obtained using the closed-form expression in \eref{closedForm}.
Due to the nonlinear damping, isolated branches appear for sufficiently low forcing level (\fref{NLVib1_Fig1}).
All branches are obtained without difficulties thanks to the closed-form expression.
The results perfectly agree with the reference, which was obtained by applying the Shooting method in conjunction with numerical path continuation directly to the forced system in \eref{nlvib1_eom}.
\\
One can determine the ranges of the forcing for with isolated branches appear.
To this end, we evaluate \eref{SNMT} at steady state ($\dot{a}=0$, $\dot{\theta}=0$), along the backbone ($\Omega=\omega(a)$), and solve explicitly for the force level.
It is useful to introduce the unit force direction $\mm e_1$, so that we have $\hat{\mm f} = \mm e_1 \hat f$.
This way, we obtain
\ea{
\left|\hat f\right| = \frac{\left|\,2\,\Dmod(a)\,\ommod^2(a)\,\right|}{\left|\,\mm\varphi\herm\left(a\right)\,\mm e_1\,\right|}a\fp \label{eq:isola}
}
By simply evaluating \eref{isola}, using the given amplitude-dependent modal parameters $\ommod(a)$, $\Dmod(a)$, $\mm\varphi(a)$, one obtains the graph in \fref{NLVib1_Fig1}(a).
For a given $\hat f$ one may have one or multiple associated amplitudes on the backbone.
In the case of one amplitude, as in the case of $\hat f=0.009$, there is no isolated branch, but only one main branch.
For $\hat f = 0.0075$, there are three amplitudes.
The lowest corresponds to the resonance peak of the main branch.
The others two amplitudes correspond to the intersection of the isolated branch with the backbone; \ie, they represent the points with horizontal tangent in the amplitude-frequency curve.
In this way, one may infer from \fref{NLVib1_Fig1}(a) the force levels where isolated branches appear, vanish or merge with the main branch.
\\
In \fref{NLVib1_Fig1}(d), the flow $\dot{\mm y}=\flow(\mm y)$ according to \eref{dotxf} is shown as vector field, for the force level in \fref{NLVib1_Fig1}(b) and frequency $\Omega=1.0035\omega_{\mrm{lin},1}$.
For the given excitation conditions, three fixed points appear, two stable and an unstable one.
The separatrix was also obtained as described above and depicted.
Two example trajectories are also shown in \fref{NLVib1_Fig1}(d).
The reconstructed time evolution of the displacement $d_1$ matches perfectly with the direct simulation of \eref{nlvib1_eom} (not shown here, see \cite{NMexampleOfNLvib}).
\\
For this first example, we deliberately selected a simple and smooth system.
The described approach can be used to uncover isolated branches also of higher-dimensional systems with non-smooth and hysteresis behavior, see \eg \cite{Heinze.2019}.
Also, the approach has been used to uncover isolated branches in a physical experiment involving non-smooth impacts \cite{Woiwode.2024}.
Notably, in \cite{Woiwode.2024}, the isolated branch appeared due to nonlinear damping, which was attributed to the impact-induced, non-resonant energy transfer to higher-frequency modes.
For clarity, it should be emphasized that the dimension of the flow on the manifold is always two with the described SNMT, regardless of the dimension / order of the initial model.

\subsubsection{Example NM2: Suppressing spurious modal interactions by light damping\label{sec:ECL}}
\begin{figure}[h!]
    \centering
    \includegraphics{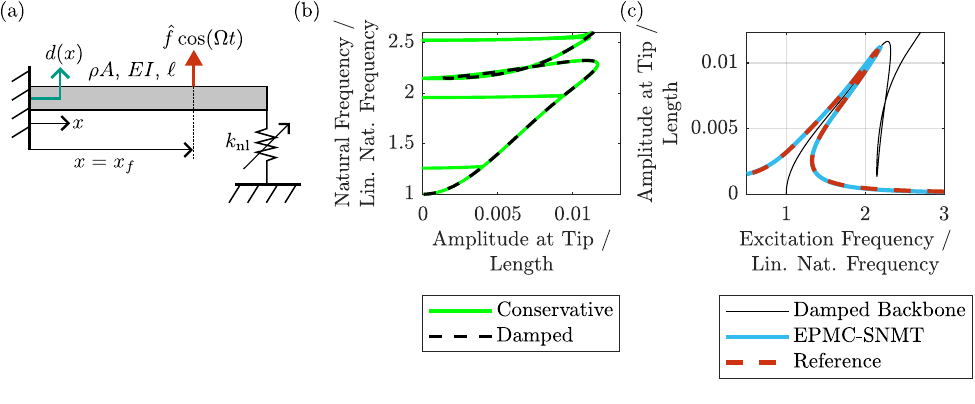}
    \caption{Clamped-free beam with cubic spring at its free end (example NM2): (a) model, (b) backbones of the fundamental bending mode in the damped vs.~conservative case, (c) frequency-response curve for $x_f=2/3 \cdot \ell$ and $\hat f=40$.
    }
    \label{fig:NLvib2}
\end{figure}
In this section, a cantilevered Euler-Bernoulli beam with a cubic spring at its free end is considered.
The example is similar to the well-known ECL benchmark presented in \cite{Thouverez.2003}.
The fundamental bending mode is studied, and, as before, the amplitude-dependent modal parameters were obtained in accordance with the EMPC using harmonic balance.
Two configurations were considered, one without damping, and one with light linear viscous damping.
Recall that the EPMC yields classical nonlinear normal modes in the conservative case (without damping).
In the non-conservative configuration, stiffness proportional damping was specified, where the coefficient was set to obtain a $0.2\%$ damping ratio of the fundamental bending mode in the linear case.
\\
In \fref{NLvib2}(b) the frequency-amplitude relation of the nonlinear mode is shown.
In the conservative case, more \myquote{tongues} appear.
These mark resonant modal interactions.
Apparently, most of these vanish as soon as light linear damping is added.\footnote{Interestingly, the modal damping ratio exhibits a strong amplitude-dependence (not shown for brevity) in spite the linear viscous form of the damping model, see \cite{NMexampleOfNLvib}.}
In \fref{NLvib2}(c), the frequency-response curve is shown for a certain force level and the damping set as defined above.
The SNMT result from \eref{closedForm} is in perfect agreement with the reference.
The reference was obtained by applying harmonic balance in conjunction with path continuation directly to the equation of motion.
It is important to note that there are no bifurcations or other indications of resonant modal interactions in the depicted amplitude-frequency window.
In particular, the additional tongues at around $\omega = 1.3\omega_{\mrm{lin},1}$ and $\omega = 1.9\omega_{\mrm{lin},1}$ in \fref{NLvib2}(b) of the conservative system do not lead to any visible feature within the frequency response in \fref{NLvib2}(c).
As these additional modal interactions do not survive even a very light damping, we regard these as \emph{spurious}.
It should also be stressed that these additional tongues require high computation effort and may lead to failure of path continuation (non-convergence, unwanted reversal).
The EPMC permits to overcome this deficiency of conservative backbones; \ie, spurious modal interactions can be suppressed.

\subsubsection{Example NM3: Linear damping affecting softening/hardening\label{sec:TwoSprings}}
\begin{figure}[h!]
    \centering
    \includegraphics{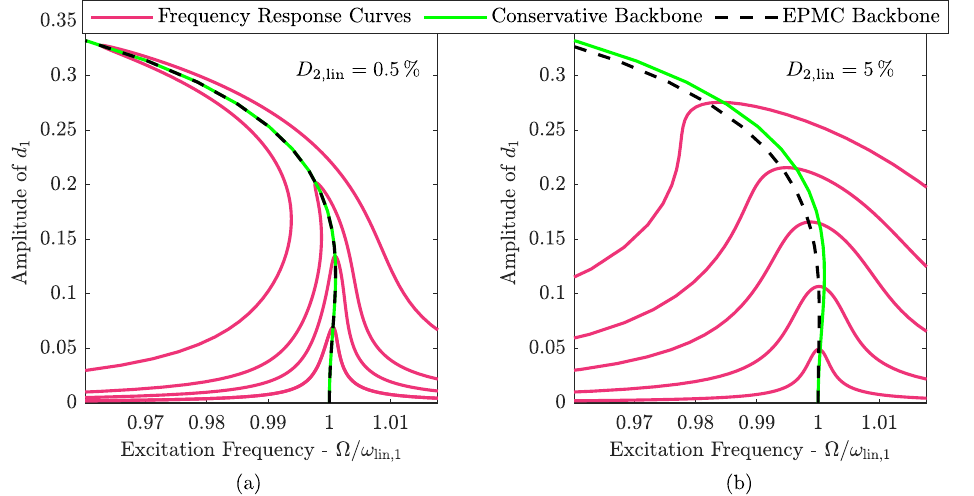}
    \caption{Mass attached to two orthogonal springs (example NM3): Backbone of the fundamental mode and frequency response curves for (a) weak (b) moderate damping of the second mode, which is close to a 1:2 internal resonance.}
    \label{fig:NLVib3_FRC}
\end{figure}
In this section, we consider a mass attached to two orthogonal springs undergoing large deflections.
The model is similar to that studied by Touzé and Amabili \cite{touz2006}.
As in the previous example, there is a qualitative difference between the backbones of the conservative vs.~the damped system.
As shown in \fref{NLVib3_FRC}(a), the backbones coincide for sufficiently light damping.
However, they deviate for higher damping \fref{NLVib3_FRC}(b).
In fact, the hardening-softening seen in the conservative case turns into pure softening here.
The peaks of the frequency-response curves strictly follow the EPMC backbone (damped system) rather than the conservative backbone.
It is useful to emphasize that the underlying linear system is close to a 1:2 internal resonance.
This has a clear influence on the backbone.
The fact that the EPMC backbone accurately describes the locus of the resonance peaks, in spite of the internal resonance and moderate damping, demonstrates the high degree of non-intrusiveness of the artificial EPMC term (\cf~theoretical analysis in \aref{intrusiveness}).

\subsubsection{Example NM4: Importance of secondary harmonics\label{sec:unilateralBeam}}
\begin{figure}[h!]
    \centering
    \includegraphics{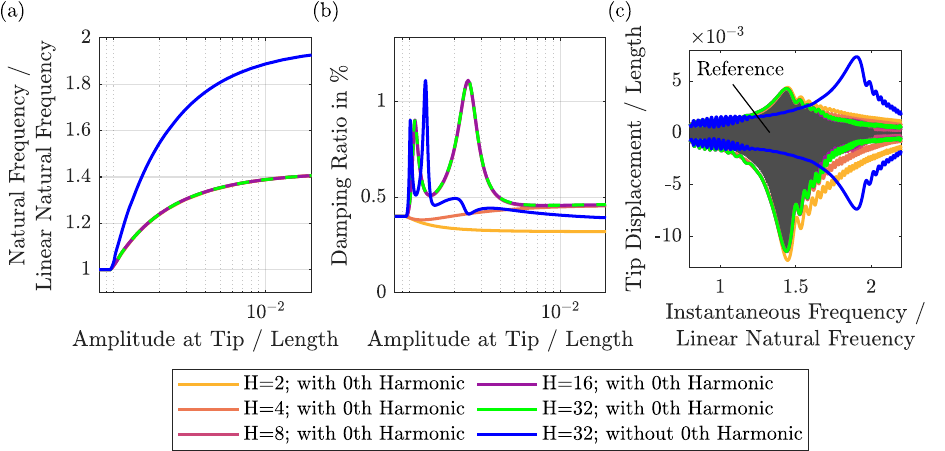}
    \caption{Cantilevered beam with unilateral spring at its free end (example NM4): (a) frequency and (b) damping ratio of the fundamental bending mode, (c) transient sweep through resonance.
    }
    \label{fig:NLvib4_NMA}
\end{figure}
In this section, we consider the cantilevered beam from \fref{NLvib2}(a), but we replace the cubic spring by a unilateral spring with constant stiffness and initial gap.
The amplitude-dependent frequency and damping ratio of the fundamental bending mode are shown in \fref{NLvib4_NMA}(a)-(b).
Once the amplitude is sufficiently large to activate the unilateral spring,  the modal frequency increases, and asymptotically approaches a limit value.
Similar to the examples NM2-NM3, example NM4 shows that \emph{light linear damping} in the physical domain leads to \emph{strong and intricate amplitude-dependence of the damping ratio} in the modal domain.
In addition, this example shows the importance of considering both the zeroth and higher harmonics in the modal analysis.
This is an important benefit of the proposed formulation of EPMC and SNMT, as opposed to previous formulations, as pointed out in \ssref{previous}.
In particular, the zeroth harmonic is important since the unilateral spring produces a mean force in the nonlinear case, which alters the mean position compared to the static equilibrium configuration.
\\
\fref{NLvib4_NMA}(c) depicts the time evolution of the beam's tip displacement for a transient frequency sweep through resonance.
The envelope shows the expected beating.
The results also reflect the prominence of the zeroth harmonic; \ie, maximum and minimum displacement differ substantially.
When the zeroth and enough higher harmonics are retained, the reconstruction obtained with SNMT is in excellent agreement with the reference obtained by direct numerical integration of the equation of motion.

\subsubsection{Example NM5: From mode warping to resonant modal interactions\label{sec:RubBerOne}}
\begin{figure}[h!]
    \centering
    \includegraphics{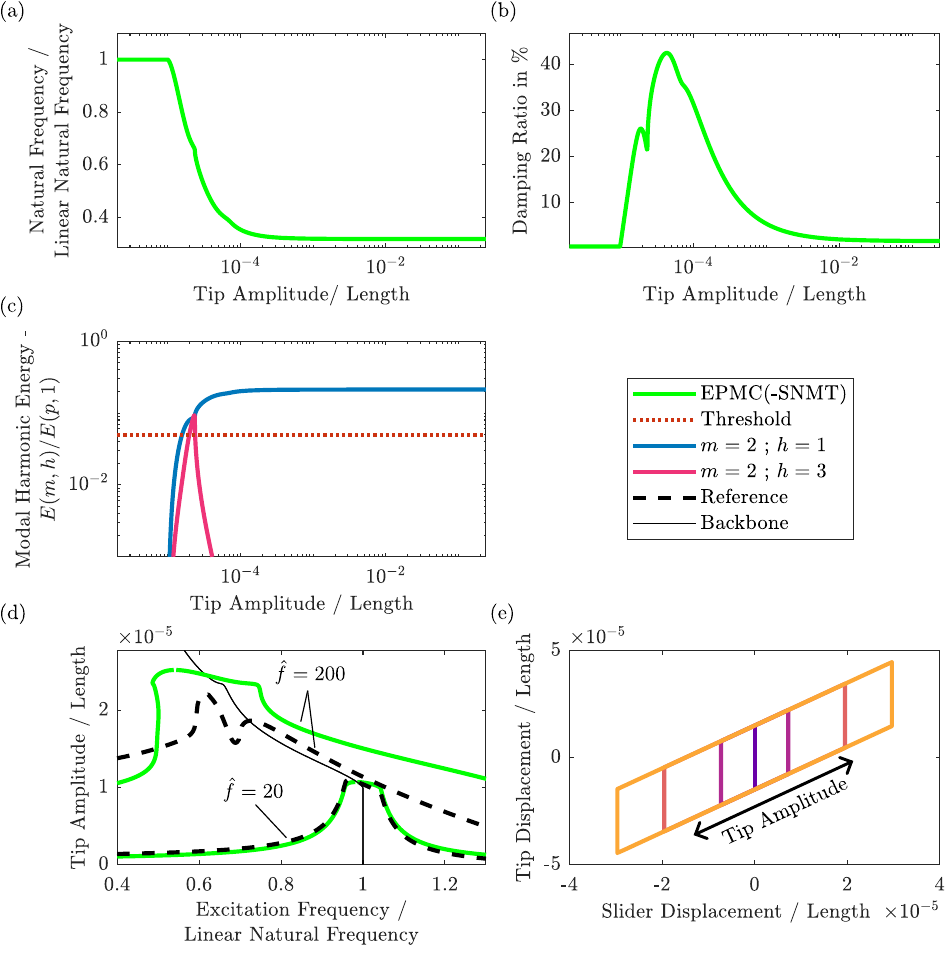}
    \caption{Cantilevered beam with Jenkins element near its free end (example NM5):
    (a) frequency and (b) damping ratio of the fundamental bending mode, (c) modal-harmonic energy contributions, (d) frequency response curves for $x_f=\ell/2$, (e) local mode warping. The legend applies to (a)-(d).
    }
    \label{fig:NLvib5_Pocket6}
\end{figure}
In this section, we consider a cantilevered beam similar to that in \fref{NLvib2}(a), with a Jenkins element rather than a cubic spring near its free end.
Once the amplitude is sufficiently large, the Jenkins element undergoes recurrent stick-slip.
This leads to softening and an increasing damping trend.
As the amplitude goes to infinity, the friction limit force becomes negligible, and so do the effective stiffness and damping of the Jenkins element.
Consequently, the modal parameters asymptotically approach a linear limit case (sliding without friction).
\\
The modal deflection shape changes substantially for the selected relatively high stiffness of the Jenkins element.
In the linear limit case of sliding without friction, the mechanical energy in the second bending mode amounts to $20\%$ of the first (\fref{NLvib5_Pocket6}(c)).
The modal-harmonic energy distribution in \fref{NLvib5_Pocket6}(c) also reveals a 1:3 internal resonance with the second bending mode at intermediate amplitudes.
At the peak of $E(2,3)/E(1,1)$, the modal damping ratio shows a loop / tongue.
In the corresponding frequency-amplitude window, SNMT loses validity (\fref{NLvib5_Pocket6}(d)).
Up to the threshold proposed in \ssref{interactions} to distinguish weak from strong modal interactions, SNMT yields high accuracy (\fref{NLvib5_Pocket6}(d)).
\\
In \fref{NLvib5_Pocket6}(e), one can see that there is a non-trivial phase lag among the coordinates of the system.
In other words, the nonlinear mode becomes non-synchronous under strong local damping.
The periodic modal oscillation is clearly not smooth.
Apparently, the strong (local) mode warping does not invalidate EPMC nor SNMT.

\subsubsection{Example NM6: Failure of Spectral Sub-Manifolds for hysteresis\label{sec:SSMfail}}
The Spectral Sub-Manifold (SSM) definition is an alternative to the EPMC (\ssref{definitions}).
Most works on SSMs focus on low-order polynomial nonlinear behavior, and a small amplitude range around the equilibrium configuration, where asymptotic expansion is useful.
There is no convincing demonstration of its usefulness for nonlinear hysteresis or contact.
In this section, we report some of our observations obtained related to SSMs in the case of hysteresis.
\begin{figure}[h!]
    \centering
    \includegraphics{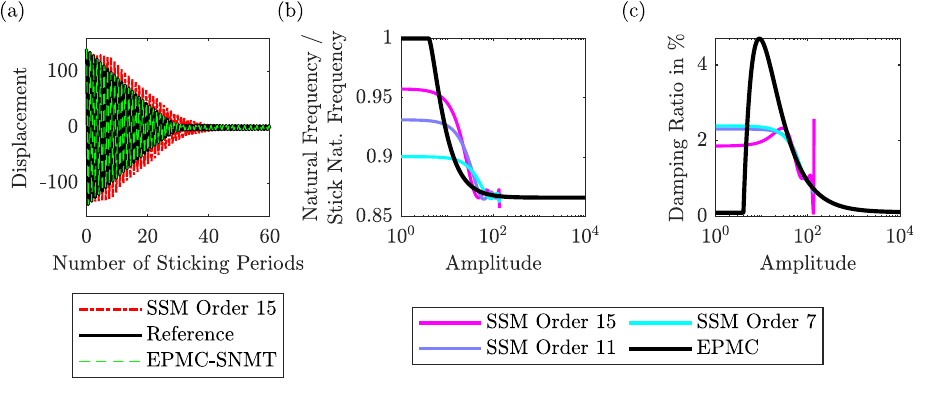}
    \caption{Spring-mass oscillator with a regularized Jenkins element (example NM6): (a) test trajectory vs.~reconstruction, (b) and (c) amplitude-dependent modal frequency and damping ratio.
    To see details, \eg, of (a), we refer to \cite{NMexampleOfNLvib}.
    }
    \label{fig:NLvib6_EPMC_vs_SSM}
\end{figure}
\\
The point of departure is the friction-damped beam model from \ssref{RubBerOne}.
To make the problem easier for the SSM framework, we decreased the strength of the nonlinear behavior by reducing the stiffness of the Jenkins element in such a way that the maximum damping ratio is merely about $4.5\%$.
Further, we truncate the structural model to a single linear normal mode.
The governing equations are thus equivalent to those of a single linear oscillator with a Jenkins element.
Finally, to ensure that classical SSM theory is formally applicable, we \emph{regularize} the Coulomb friction law.
Specifically, we use the (Gauss) error function.
This has the important benefit over most alternative approximations of the sign function that its \emph{Taylor series expansion around the origin converges globally}. The equations of motion can then be given in terms of the ordinary differential equations:
\ea{
\dot{d}_{\mrm o} &=& v_{\mrm o}\fk \\
\dot{v}_{\mrm o} &=& - 2\zeta v_\mathrm{o} - (1-k_\mathrm{t} ) d_\mathrm{o} + k_\mathrm{t} d_\mathrm{r}\fk  \label{eq:eomssm1}\\
\dot{d}_\mathrm{r} & = & - \epsreg \mathrm{erf}^{-1} \left( k_\mathrm{t} d_\mathrm{r} \right) - v_\mathrm{o}\fp \label{eq:eomssm2}
}
Herein, $d_\mathrm{o}$ is the displacement of the primary oscillator, $d_\mathrm{r}$ is the relative displacement between the slider and the primary oscillator, $\zeta=10^{-3}$ is the linear damping ratio, $k_\mathrm{t}=0.25$ is the tangential stiffness, $\epsreg=10^{-3}$ is the regularization parameter, and $\mathrm{erf}^{-1}(\Box)$ is the inverse error function.
The expression $\mathrm{erf}^{-1} \left(x\right)$ is defined over the domain $-1 \leq x \leq 1$.
\\
We employ the SSMLearn tool (https://github.com/haller-group/SSMLearn), which identifies an SSM based on free-decay trajectory data.
Since the problem is restricted to a single linear mode, it seems appropriate to seek for a two-dimensional SSM.
The attempt to increase the dimension led to divergence.
The polynomial degree is an important parameter of the identification, and it was varied in a wide range.
Representative results are presented in \fref{NLvib6_EPMC_vs_SSM} in terms of a test trajectory, as well as amplitude-dependent modal frequency and damping ratio.
\\
As is well-known, extrapolation beyond the amplitude of the input trajectory data is not useful.
This explains the divergence beyond a relative amplitude of ca.~$10^2$.
We were unable to achieve stabilized SSM results with respect to the polynomial degree.
From this, we conclude that the behavior in the given amplitude range (albeit regularized), is \emph{outside the domain of convergence of a Taylor series expansion} based at the origin.
This also explains the large error in the linear regime, both in terms of damping and frequency.
Note that modal parameters are indisputable in the linear case.
Accordingly, the SSM reconstruction of the test trajectory is inaccurate in a wide range.
In contrast, EPMC combined with SNMT enables an almost exact reconstruction of the test trajectory.
\\
We would like to remark here that SSMLearn has been applied to systems with dry frictional hysteresis in the past, namely to the TRChallenge benchmark \cite{Morsy.2025b}.
The authors of that work conclude that SSMLearn performs well, in complete contrast to our findings here.
We believe that the effects of friction remained mild in \cite{Morsy.2025b}, and were overwhelmed by smooth nonlinear behavior, namely bending-stretching coupling.

\subsection{Design\label{sec:design}} 
EPMC and SNMT have been demonstrated to be useful for the design of engineering products and technical devices.
The broad applicability of the EPMC makes it possible to consider a wide variety of nonlinear behavior.
Examples range from friction damping (\eg built-in dampers; bolted connections) via rotor dynamics, and robotics to nonlinear energy sinks and meta-materials.
\\
A large body of work is actually related to friction damping of bladed disks in aircraft engines, as well as stationary gas and steam turbines.
Besides under-platform dampers, friction rings \cite{Gao.2021,Sun.2022} and blade-disk attachments \cite{Yuan.2022} (fir-tree or dovetail joints) were considered.
The blades must survive resonances without fatigue, and besides frictional contact, considerable uncertainty is associated with the aerodynamic forcing and damping.
Consequently, excitation force pattern and magnitude, and the aerodynamic damping parameters must be varied during design assessment.
Here, it is particularly convenient that the SNMT is equipped with an inherent parameter space, which allows those parameters to be varied without having to recompute the nonlinear modes using the initial full-order model.
Instead, the nonlinear mode is analyzed under vacuum conditions, taking nonlinear frictional contact into account; aerodynamic forcing and damping parameters are subsequently considered as additional terms on the right-hand-side of \eref{SNMT}.
The closed-form expression in \eref{closedForm} facilitates parameter studies, design optimization and uncertainty quantification tasks, which would otherwise be computationally prohibitive \cite{krac2014b,Sun.2020}.
One reason why such tasks would be practically infeasible is the high fidelity needed to accurately describe the frictional contact interactions in a spatially resolved way, and to adequately determine the vibration stress concentration, which necessitates a fine resolution of 3D geometrical features \cite{She.2022,Yuan.2023}.
The proposed nonlinear-mode-based approach restricts the computationally demanding analysis to a single backbone in many cases.
For some design parameters, \eg, geometrical dimensions, nonlinear modes can be computed for a sequence of parameter values.
Subsequently, a nonlinear mode with continuous parameter dependence is obtained by interpolation \cite{krac2014b}.
\\
Away from bladed disks, the EPMC was also used to design friction rings for flywheels \cite{He.2023}.
In \cite{Wu.2020,Wu.2021}, the EPMC was used to design hybrid friction-piezo dampers.
In \cite{Li.2026}, the EPMC was used to design a rotor system with regard to forward/backward whirl, taking into account frictional rubbing interactions.
In \cite{Ouyang.2024}, the EPMC was used to assess an active elastic frictional support for a dual-rotor system.
In \cite{Griesbauer.2026}, the EPMC was used to find optimal periodic gait cycles of robots, taking into account the inevitable local dissipation due to friction and impacts.
In \cite{Wang.2025}, the EPMC was used to design infinite nonlinear, dissipative, bistable meta-structures.
The EPMC was used to design nonlinear energy sinks (NES) of bistable type in \cite{Wang.2025b}, and of vibro-impact type in \cite{Youssef.2021}.

\subsubsection{Use case 1: Forward-propagation of non-probabilistic uncertainty}
%
\fig[h!]{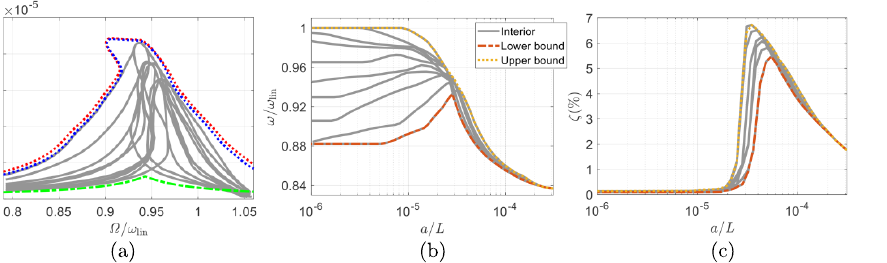}{Example of uncertainty propagation: amplitude-dependent modal frequency (b) and damping ratio (c), resulting bounds of frequency response curves (a). Figures adopted from \cite{Ferhatoglu.2025}.
}{1.0}
As discussed in \ssref{genUnique}, modal parameters may be set-valued.
In particular, this is expected in the presence of friction / hysteresis elements at sufficiently low amplitude where (some of) these elements are permanently sticking.
The actual value of the modal parameter at a given amplitude depends on the residual slip of the permanently sticking hysteresis elements.
As this residual slip is generally unknown, it was proposed in \cite{Ferhatoglu.2023} to quantify the corresponding uncertainty in terms of bounds of the modal parameters using numerical optimization.
Subsequently, one can apply interval analysis to \eref{closedForm} in order to forward-propagate the uncertainty to the frequency response curves.
This way, one obtains conservative bounds, as illustrated in \fref{Ferhatoglu2025} for a 3D FE model of a blade pair with under-platform friction damper.

\subsubsection{Use case 2: Parallel refinement from synthesized to high-fidelity frequency response}
\begin{figure}[h!]
    \centering
    \includegraphics{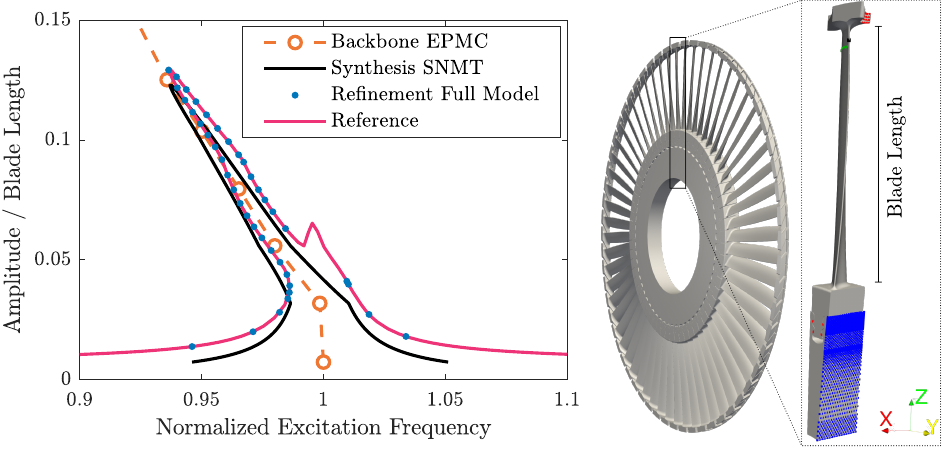}
    \caption{Parallel refinement from backbone via synthesized to high-fidelity frequency response curve: application to an industry-grade model of a bladed disk with shroud contact. Example adopted from \cite{Pitzal.2027}.}
    \label{fig:Refinement_Maturity}
\end{figure}
Pitzal \etal \cite{Pitzal.2027} proposed the refinement of synthesized frequency response curves (FRCs), as described in the following, and illustrated in \fref{Refinement_Maturity}.
The point of departure is the backbone curve / nonlinear mode, computed as described in \ssref{comp}.
Subsequently, the FRC is synthesized using the closed-form expression in \eref{closedForm}.
As long as resonant modal interactions remain absent, the synthesized FRC should provide high accuracy.
If resonant modal interactions are expected, or, to simply verify the accuracy, one can use the synthesized solution points as point of departure for an iterative refinement towards the high-fidelity solution curve.
If SNMT is accurate, the refinement requires only a few iterations of the computationally costly high-fidelity model.
As the refinement can be done independently for all points, one can distribute this task to parallel workers.
With this, the proposed approach effectively parallelizes the (inherently sequential task) to numerically continue the high-fidelity frequency-response curve, and reduces the simulation wall time by several orders of magnitude.
As shown in \cite{Pitzal.2027}, the refinement may fail if new loops / secondary resonance peaks appear, particularly in the case of resonant modal interactions.
Numerical continuation can be restarted locally to close such gaps.
With the described procedure, one can rapidly check the validity of EPMC and SNMT, and overcome their limitations when necessary.

\subsection{Self-excited systems\label{sec:selfExcitation}}
An important strength of the EPMC is its applicability to self-excited systems.
We present two examples here, one highlighting the importance of the amplitude-dependence of the modal deflection shape in the analysis of flutter, and one illustrating how the EPMC can be useful to uncover coexisting limit cycles.
Besides pure self-excitation, EPMC and SNMT are known to be useful also in the case of combined self- and forced excitation of a given mode \cite{Heinze.2019,Jahn.2020}.

\subsubsection{Use case 3: Effect of modal deflection shape on flutter}
Flutter may compromise the structural integrity of gas and steam turbines.
In \fref{flutter}(a)-(b), a state-of-the-art aero-elastic model of a low-pressure turbine bladed disk is depicted \cite{Berthold.2020}.
The aerodynamic ($\zeta_{\mathrm{aero}}$) and structural ($\zeta_{\mathrm{struct}}$) damping ratios of a flutter-prone vibration mode as a function of amplitude are shown in \fref{flutter}c-d.
\begin{figure}[h!]
    \centering
    \includegraphics{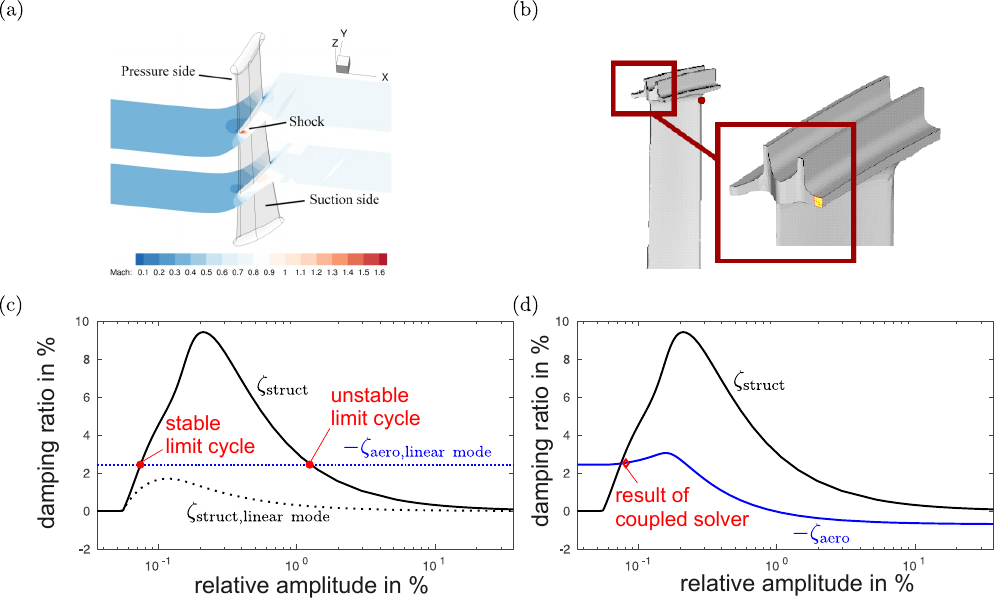}
    \caption{Effect of modal deflection shape on amplitude-dependent structural (dry friction) and aerodynamic damping, and resulting limit cycle: (a) Mach contour of steady fluid field; (b) blade with zoom into tip shroud contact; (c) and (d) damping vs.~amplitude.}
    \label{fig:flutter}
\end{figure}
\\
The evolution of the structural damping with amplitude is in qualitative agreement with that in \fref{NLvib5_Pocket6}(b), see first paragraph in \ssref{RubBerOne} for the physical explanation.
If the amplitude dependence of the modal deflection shape is neglected by imposing the linear mode (elastically sticking tip shrouds), the possible movements at the contact are limited and the damping is much lower (black dashed curve in \fref{flutter}(c)).
This demonstrates that the (local) change of the modal deflection shape should be accounted for when simulating frictional damping.
\\
The amplitude-dependence of the modal deflection shape also affects the aerodynamic damping.
If the mode shape is fixed, the flow causes practically constant negative damping (blue dashed line in \fref{flutter}(c)) over a wide amplitude range.
If one allows for the mode shape change, the blue solid curve in \fref{flutter}(d) is obtained.
Here, the sign changes to indicate positive aerodynamic damping at high amplitudes.
For $\zeta_{\mathrm{struct}}+\zeta_{\mathrm{aero}} = 0$, \ie, when the blue and the black curves intersect, the power supplied by the flow and the frictional dissipation balance per period, and a saturated vibration (limit cycle oscillation) is possible.
\\
Depending on whether the amplitude dependence of the mode shape is neglected or taken into account, qualitatively different conclusions arise:
If a constant mode shape is assumed in both domains, the predicted friction damping is so small that no saturated oscillation is possible, only divergence.
If a constant mode shape is assumed only in the flow (common practice), two intersection points result, with the intersection point at high amplitudes representing a \emph{stability limit}; i.e.~sufficiently large disturbances lead to divergence.
If the amplitude dependence of the mode shape is taken into account, there is no stability limit, but only a stable limit cycle at small amplitudes.
\\
To calculate the solid blue line, the amplitude-dependent mode shape, as calculated without the influence of the flow, was imposed into the flow solver (\emph{nonlinear energy method} \cite{Berthold.2020}).
The limit cycle calculated using a fully-coupled harmonic balance solver agrees well with the nonlinear energy method here (red point near the intersection of the blue and black solid lines), since in this example the vibration-induced flow and the resulting forces remained in good approximation amplitude-linear.

\subsubsection{Example NM7: Uncovering coexisting limit cycles}
\begin{figure}[h!]
    \centering
    \includegraphics{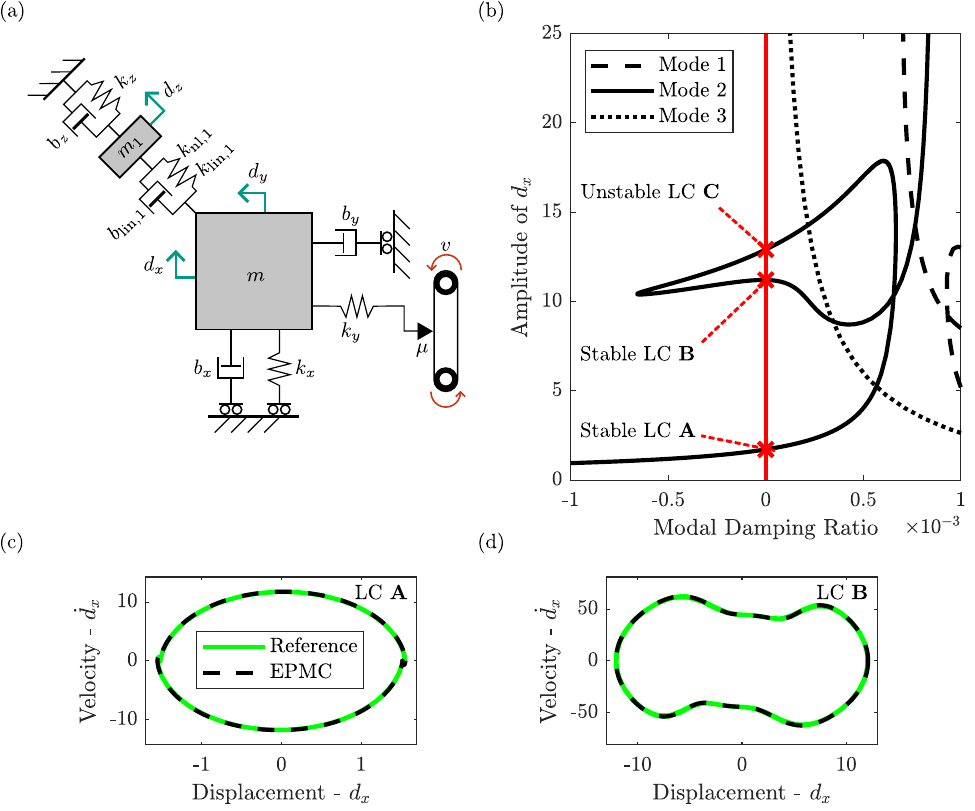}
    \caption{Three-degree-of-freedom brake squeal model from \cite{Jahn.2020} (example NM7): (a) schematic, (b) bifurcation diagram, (c) and (d) stable limit cycles (LCs). The legend in (c) also applies to (d).
    }
    \label{fig:NLvib7_System}
\end{figure}
A three-degree-of-freedom model for brake squeal is depicted in \fref{NLvib7_System}(a).
This system was studied in \cite{Jahn.2020}.
The matrix of displacement-proportional forces is not symmetric in the case of sliding friction.
This indicates circulatoric forces, which are an important mechanism for self-excitation.
The system has an intricate overall dynamic behavior with multiple coexisting limit cycles.
Here, the EPMC can be useful to uncover the limit cycles.
To this end, the nonlinear modes departing from the three linear modes at the unstable fixed point are computed.
At the points with $\Dmod(a)=0$, the system without artificial EPMC term ($\xi\M\dq=\mm 0$) has a limit cycle.
The stable limit cycles obtained in this way are in perfect agreement with the reference (computed with time step integration).

\subsection{Sub-structuring\label{sec:substructuring}}
In this section, we illustrate the usefulness of SNMT for sub-structuring.
The point of departure is the theory described in \ssref{derivation}.
Specifically, the coupling forces, vector $\cpl$, in \eref{extendedODE} become important now.
Different scenarios are considered:
The coupling of one nonlinear component to a light sub-system (called \emph{attachment}) which, by itself, can either be linear or nonlinear, and the coupling of multiple nonlinear components.
Per component, it is always assumed that a single nonlinear mode in accordance with the EPMC dominates the dynamics.
This assumption can only hold if the coupling forces are sufficiently weak.
This is expected if the coupling occurs via a sufficiently soft/compliant element and / or the attached sub-system is sufficiently light.

\subsubsection{Example NM8: One nonlinear component coupled to a linear attachment}
As shown in \cite{Krack.2021}, one can attach linear sub-systems to the primary mechanical system (also called host structure), and approximate the dynamics of this coupled system using only the nonlinear mode of the primary mechanical system.
The attachments must be described by linear ordinary or differential-algebraic equations with time-invariant coefficient matrices.
The attachments do not need to be of purely mechanical nature, but may contain, for instance, electric, magnetic, acoustic, thermal or aerodynamic models.
Also, a harmonic excitation (of arbitrary physical origin) may act on the attachments.
This considerably extends the range of utility of nonlinear modes to applications as diverse as model updating, vibration energy harvesting, and planning/design of nonlinear vibration tests.
As long as the attachments do not significantly deteriorate the host structure’s modal deflection shape, their effect can be reduced to a complex-valued modal impedance and an imposed modal forcing term.
Impedance and forcing terms are obtained taking into account displacement compatibility and force equilibrium conditions at the interface between nonlinear component and attachment, and pursuing a primal assembly of the components, as described in \cite{Krack.2021}.
\begin{figure}[h!]
    \centering
    \includegraphics{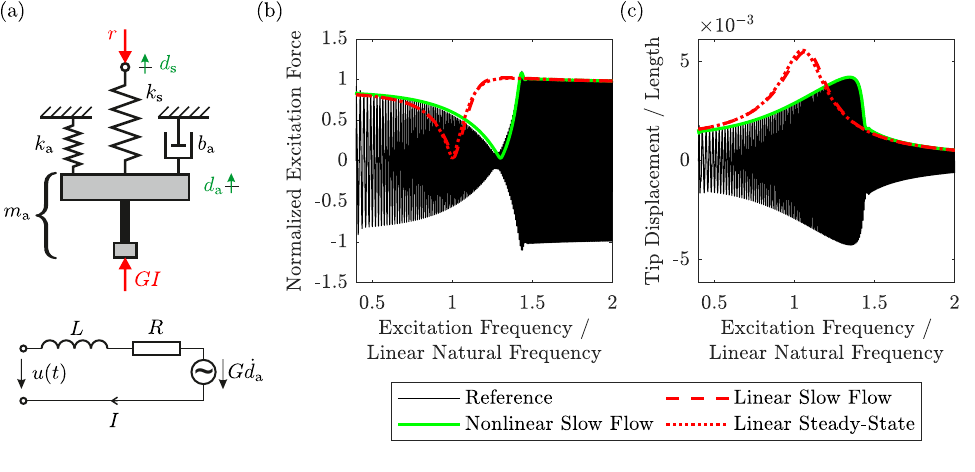}
    \caption{Cantilevered beam with cubic spring driven by electro-magnetic exciter (example NM8): (a) electro-mechanical exciter model; (b) force and (c) displacement during transient sweep through resonance.}
    \label{fig:Krack2021}
\end{figure}
\\
In \fref{Krack2021}, we revisit the cantilevered beam with cubic spring at its free end from \fref{NLvib2}(a).
The force drop typically encountered in frequency response testing is reproduced, which is an undesired form of exciter-structure interaction.
To this end, the common model of an electro-dynamical shaker is employed (\fref{Krack2021}(a)), and a sinusoidal voltage with continuously increasing frequency is specified.
The nonlinear slow flow results were obtained relying on a nonlinear mode of the structure alone (beam with cubic spring, but without exciter).
The effect of the exciter is predicted using the sub-structuring approach developed in \cite{Krack.2021}.
The proposed approach shows excellent accuracy when compared to the reference obtained by direct time step integration of the initial (non-reduced) ordinary differential equation system.

\subsubsection{Use case 5: Multiple nonlinear components coupled linearly to each other}
\begin{figure}[h!]
    \centering
    \includegraphics{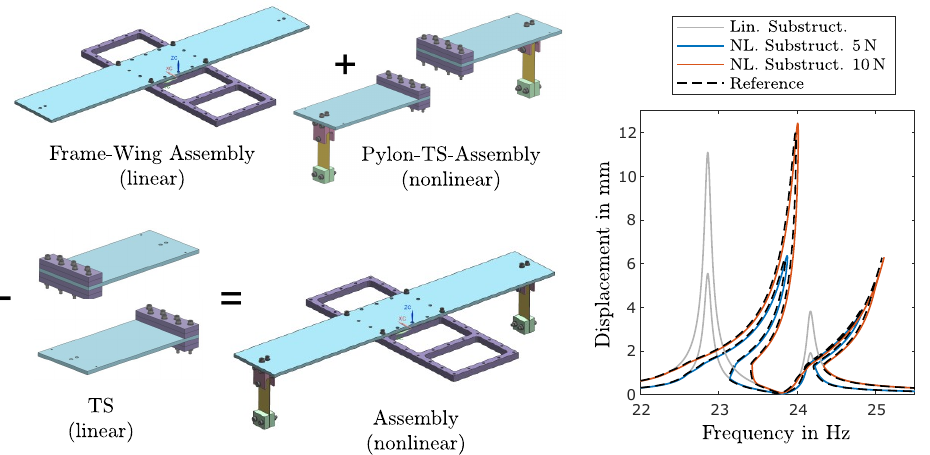}
    \caption{Sub-structuring example with multiple nonlinear components: (top) schematic illustration of idea; (bottom) preliminary results obtained from virtual experiment. TS stands for transmission siumulator.}
    \label{fig:Hippold2026+}
\end{figure}
In \fref{Hippold2026+}-left, a sub-structuring approach based on nonlinear modes is illustrated for the well-known frame-wing benchmark system.
Nonlinear behavior is caused, in particular, by clearance between pylon and wing.
The system is essentially symmetric.
A slight asymmetry is introduced by a tuning mass placed onto one of the wings (not depicted).
The system has closely spaced modal frequencies.
In the considered configuration, for instance, the linear natural frequencies of the fundamental in-phase and out-of-phase bending modes are at $22.9~\mrm{Hz}$ and $24.1~\mrm{Hz}$, respectively, which corresponds to a relative frequency spacing of about $5\%$.
On system level, thus, SNMT is not expected to be valid.
The novel sub-structuring idea is to divide the system properly to have at most one dominant nonlinear mode per component (\fref{Hippold2026+}-left).
Specifically, the system is divided into a linear body without pylons, two nonlinear components with pylons, and two linear transmission simulators.
The transmission simulators are part of the nonlinear components, and, since they are not part of the final assembly, they have to be subtracted.
The purpose of introducing transmission simulators is to obtain a nonlinear component that behaves somewhat similar to the respective sub-structure in the final assembly.
In particular, the dynamic loading onto the nonlinear element(s) should be similar.
\\
The linear components are modeled as done in conventional linear sub-structuring, using a set of component modes.
Each nonlinear component is approximated as a single nonlinear mode, plus the superposition of a few linear modes (\eref{offRes}).
In particular, linear rigid-body modes are crucial to properly account for the different boundary conditions (nonlinear component with transmission simulator vs.~final assembly).
A conventional primal assembly is pursued to couple the component models, ensuring displacement compatibility and force equilibrium at the interfaces.
\\
An important aspect of the proposed sub-structuring approach is that it can be carried out in a hybrid, \ie, analytical-experimental way.
For instance, the nonlinear components could be identified experimentally, whereas the linear components is modeled using finite elements.
\fref{Hippold2026+}-right illustrates results obtained using virtual experiments.
The frequency-response curves obtained at different levels of harmonic loading are shown.
The clearance creates a severe Duffing-type nonlinear behavior.
The frequencies of the fundamental bending modes are closely spaced.
Still, the sub-structuring results are in almost perfect agreement with the numerical reference.
\\
Experimental work on the proposed approach is ongoing.
The approach seems also useful for purely numerical/analytical studies, too.
In particular, (almost) symmetric systems such as tuned or mistuned bladed disks are an interesting application case for nonlinear-mode-based sub-structuring \cite{Joannin.2017,Quaegebeur.2021}.

\subsection{Testing\label{sec:ENMA}} 
Nonlinear modal testing refers to the identification of amplitude-dependent modal parameters ($\ommod(a)$, $\Dmod(a)$, invariant manifold) from a physical experiment.
This is also called experimental nonlinear modal analysis.
Comparing the results of such a test to the modal parameters obtained by computational nonlinear modal analysis may be useful for validating mathematical models \cite{Schwarz.2019}.
The EPMC has been used, also, for model updating \cite{Ahi.2022} and for system identification \cite{Fan.2025}.
The identified (single-nonlinear-mode) model can be useful, among others, for control design, and experimental or experimental-analytical sub-structuring (\cf~\ssref{substructuring}).
\\
The rationale of all known methods for nonlinear modal testing can be explained by SNMT.
Since superposition is invalid in the nonlinear case, one should excite the system in such a way that its response is dominated by a single nonlinear mode.
In practice, this can be conveniently achieved by harmonic excitation with a frequency near primary resonance of that mode.
In contrast, if one applies an impulsive load, say with an impact hammer, as commonly done in linear modal testing, mode mixing is expected.
As the modal contributions do not superimpose in the nonlinear case, one has little chance of successfully identifying the parameters of individual nonlinear modes from impact hammer test results.
\\
In the following, we explain an important form of nonlinear modal testing, which relies on phase resonance.
An alternative relying on tests at constant response amplitude (response-controlled stepped-sine testing) is discussed in \aref{RCT}.

\subsubsection{Phase resonance testing\label{sec:PRT}}
In this section, we explain the rationale behind steady-state phase-resonance tests.
First, we demonstrate how one can identify the amplitude-dependent modal parameters in the case of forced excitation.
We then address the case of base excitation.
Subsequently, we present the state-of-the-art implementation.
Finally, we discuss the identification of conservative backbones.
\\
At steady state, the modulation terms in \eref{SNMT} vanish, $\dot a=0$, $\dot\theta = 0$.
Phase resonance means that we have a purely imaginary right-hand side, $\vv\herm(a)\,\hat{\mm f}\ee^{-\ii\theta} = \ii \left|\vv\herm(a)\,\hat{\mm f}\right|$.
With this, we can infer from \eref{SNMT} that the modal frequency equals the excitation frequency, $\ommod(a) = \Omega$ at phase resonance.
From the same equation, we can derive an expression for the damping ratio:
\ea{
\Dmod(a) = \frac{\left|\vv\herm(a)\,\hat{\mm f}\right|}{2\ommod^2(a)\,a}\fk \quad
a = \|\mm\Phi_{\mrm{lin}}^+ \hat{\q}_1\|\fk \quad
\vv(a) = \frac{1}{a}\hat{\q}_1\fp \label{eq:NMT}
}
To evaluate $\Dmod(a)$, one needs the mass-normalized deflection shape ($\vv(a)$).
The mode shape is generally amplitude-dependent.
To account for this, one should acquire enough linear mode shapes to span the amplitude-dependent nonlinear one.
The mass-normalized linear modes are collected as columns of the matrix $\mm\Phi_{\mrm{lin}}$.
One should have enough properly placed sensors so that $\mm\Phi_{\mrm{lin}}$ has full column rank.
The mass-normalized linear modes can be obtained experimentally, using standard (linear) modal testing methods, or by a suitable linear mathematical model.
\fig[h!]{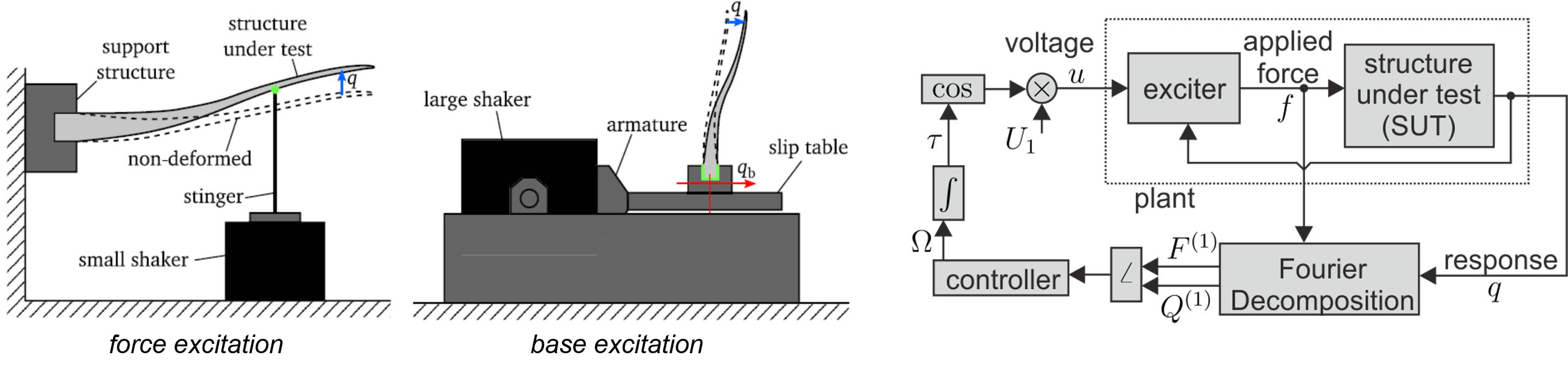}{Nonlinear modal testing: force (left) and base (center) excitation; (right) phase-locked loop.}{1.0}
\\
To evaluate $\Dmod(a)$ in \eref{NMT}, one needs to know the applied force ($\hat{\mm f}$).
In the case where the excitation is applied via shaker and stinger (force excitation), one can simply use a force sensor (\fref{BackboneTracking}).
In the case where the excitation is applied by support motion (base excitation), one cannot directly measure the applied force.
Base excitation is quite common, among others, in aerospace engineering.
In \cite{Muller.2022}, we have shown how one can estimate the power supplied by the imposed base motion, to identify the damping ratio $\Dmod$.
Again, model-free and model-based variants are available, where the model-based variant requires some mass-normalized linear mode shapes.
\\
Phase resonance can be conveniently achieved with a phase-locked loop (\fref{BackboneTracking}-right).
Here, a sinusoidal command signal with instantaneous frequency $\Omega$ is fed to the exciter.
The Fourier coefficients of applied force and response, and in particular, their phase lag are determined.
Different noise-robust techniques are available to obtain a steady-flow estimate of these Fourier coefficients.
The difference between the estimated phase lag and the resonant target is fed to a controller (\eg a simple proportional-integral controller).
This adjusts the frequency $\Omega$ until phase resonance is achieved.
A theory-driven model-free design of the controller gains was developed in \cite{Hippold.2024}.
In the meantime, this approach has been demonstrated useful for a number of different test rigs.
To achieve optimal performance, the conditions of SNMT must hold (no resonant modal interaction), and the exciter configuration must be so that the ratio between exciter moving mass and modal mass at the drive point is sufficiently small.
In the case of base excitation, in contrast, the ratio between modal mass and total moving mass must be sufficiently small.
A documented open-source tool for phase-resonance testing and modal parameter identification is available via \url{https://github.com/maltekrack/NLtest/} (the \emph{Backbone Tracker}).
\\
Phase resonance testing is also commonly applied with the intent to extract the backbone curve of the underlying conservative system.
A theoretical justification for this practice was recently provided in \cite{Debeurre.2024}.
In that work, it is presumed that one can strictly separate conservative and damping forces.
It is then shown that if the applied excitation force exactly cancels the damping forces, the system vibrates purely in a nonlinear mode of the underlying conservative system.
There are two important limitations of the theory in \cite{Debeurre.2024}:
First, the strict splitting into conservative and damping forces is not generally possible.
Take (rate-independent) hysteresis as an example, where stiffness loss and damping increase are tightly correlated.
Second, it is practically infeasible to cancel the system-inherent damping forces, which may have unknown mathematical form and spatial distribution.
In practice, it is observed that single-point, single-harmonic forcing is often sufficient, but no theoretical explanation for this is given in \cite{Debeurre.2024}.
Our explanation is the validity of SNMT.

\subsubsection{Use case 6: Experimental validation of a topography resolving dynamic contact simulation}
\fig[h!]{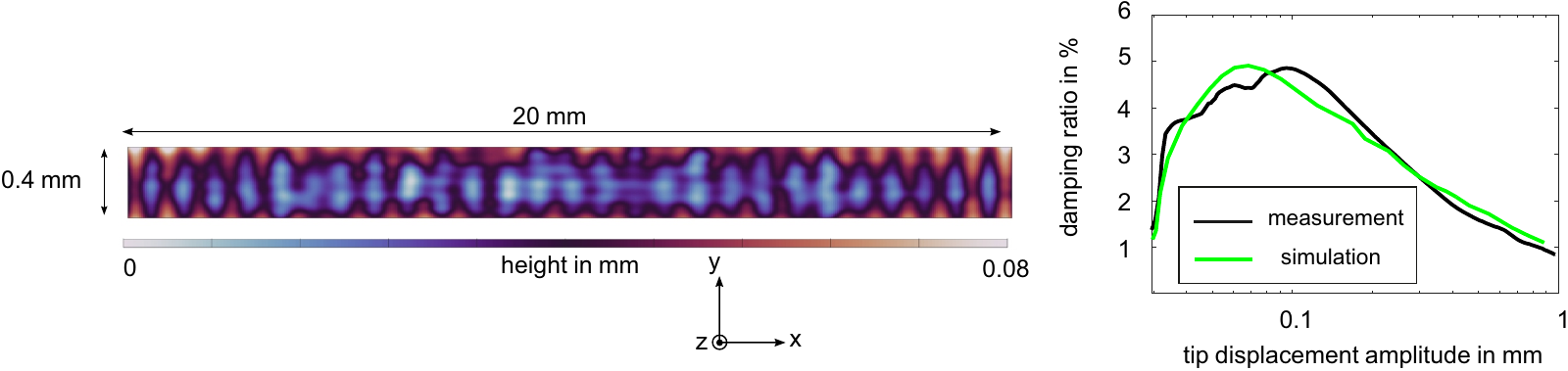}{State-of-the-art frictional damping prediction: (left) actual topography resolved in the simulation, (right) amplitude-dependent modal damping of fundamental vibration mode.}{1.0}
Recall from \ssref{motivation} the importance of structural damping and that it is usually dominated by frictional dissipation in connections.
The connections are commonly designed to remain in a macroscopic stick phase, while microscopic relative motion is allowed (\emph{partial slip}).
The prediction of structural damping due to partial slip is one of the last remaining challenges in structural dynamics.
At that scale of the relative sliding distances, the actual surface topography plays an important role.
Thus, ongoing research efforts seek to resolve the topography within the contact model when simulating the dynamics of jointed structures.
An example is shown in \fref{topographyResolvingDampingSimulation}.
Here, a cantilevered beam with a friction contact was considered.
The contact area is a relatively thin strip (\fref{topographyResolvingDampingSimulation}-left).
The measured topography is far from being smooth / flat.
The contact mesh involved around 10.000 integration points.
The fundamental bending mode was analyzed, which induces a movement in the $y$-direction.
The amplitude-dependent damping ratio is depicted in \fref{topographyResolvingDampingSimulation}-right.
The simulation results are in very good agreement with the measurements obtained by phase resonant testing.
High confidence was gained in the modal parameters by using SNMT to reconstruct frequency response curves and validating against direct measurements.
As the example shows, EPMC and SNMT are useful for experimental characterization, amplitude-dependent modal parameter identification, and validating nonlinear modeling and simulation approaches.

\section{Conclusions and outlook\label{sec:conclusions}}
This article provided an overview on the Extended Periodic Motion Concept (EMPC) and Single Nonlinear Mode Theory (SNMT).
An important original outcome of the present work is that artificial term, $\xi\M\dq$, introduced by the EPMC, is rather non-intrusive.
Specifically, for weakly nonlinear behavior ($\mathcal O(\eps)$), and $\mathcal O(\eps^\order)$ damping ratio with $\order\geq 1$, the distortion of the invariant manifold is at most of $\mathcal O(\eps^{\order+1})$.
With this, light harmonic forcing generally creates stronger distortion, challenging the deformation-at-resonance property of nonlinear modes.
Further, we defined the EPMC rigorously for systems featuring non-smooth behavior and hysteresis.
We formulated these systems in terms of non-smooth differential-algebraic equations.
We found that the nonlinear modes are in general set-valued, which is intimately linked to fact that systems with hysteresis have the capacity of persistent memory.
We discussed the state-of-the-art computational implementation relying on harmonic balance.
Further, we derived the central equation of SNMT by a nonlinear projection onto the invariant manifold in accordance with the EPMC.
We reviewed the relation to previous formulations and to energy balance, and discussed the common practice of superimposing off-resonant linear modes.
Finally, through a range of examples, we illustrated how EPMC and SNMT facilitate common engineering tasks.
This includes the analysis of externally forced and self-excited systems, design, uncertainty quantification, sub-structuring, testing, system identification, control and model validation.
The examples highlighted the opportunity to stability and domains of attraction, and uncover isolated branches.
They also showed it may be useful to consider damping in the nonlinear mode definition, even if it is light and linear, because this may suppress spurious modal interactions, and the resulting modal damping ratio may have an intricate amplitude-dependence.
Finally, the examples illustrated the importance of secondary (zeroth and higher) harmonic contributions, both during nonlinear modal analysis and in the response reconstruction from the invariant manifold.
Overall, the proposed approach permits to simplify a generic, possibly high-fidelity, model to a single modal oscillator, and indicates under what conditions this is valid.
The range of validity ends, in particular, with strong / resonant modal interactions.
Here, we proposed an empirical criterion to detect and characterize such interactions during the nonlinear modal analysis.
Potential avenues of future work include secondary resonances \cite{Cenedese.2019,Vadcard.2024,Porter.2025}, hybrid sub-structuring techniques, and computation methods directed towards set-valued modes.

\section*{Acknowledgements}
The authors are grateful to Lukas Walle for his help in preparing some of the \NLvib examples.

\section*{References}

\appendix

\section{Intrusiveness of the artificial EPMC term\label{asec:intrusiveness}}
The purpose of this section is to analyze the intrusiveness of the artificial term $\xi\M\dq$, introduced by the EPMC.
Specifically, we analyze to what extent this term distorts the invariant manifold (\eref{IM}).
To this end, we cast \eref{EPMC} into the frequency domain and apply perturbation calculus (\aref{perturbFD}).
Beyond the linear point of departure (\aref{LNM}), secondary modal and harmonic contributions appear (\aref{secondary}).
Indeed, the artificial term will turn out to be rather non-intrusive for reasonably light damping (\arefs{nonintrusive}-\arefo{Dordertwo}).
Finally, the particular (mass proportional) form of the artificial term is discussed along with some alternatives (\aref{artificialTerm}).

\subsection{Perturbation calculus in the frequency domain\label{asec:perturbFD}}
As in \ssref{glance}, we assume that $\fnl$ is continuously differentiable in all its arguments.
Additionally, we assume that $\fnl$ is \emph{small}, throughout \aref{perturbFD}, so that we can apply perturbation calculus.
To put the intrusiveness of the artificial EPMC term into an appropriate perspective, we write $\fnl$ as
\ea{
\fnl &=&  \left(\Dstar + \Gstar\right)\dq + \Nstar\q + \fsmooth\left(\q,\dq\right) + \real{\fexhatonestar\ee^{\ii\ommod t}}\fp\label{eq:fnlterms}
}
Herein, $\Dstar$ is a symmetric matrix describing linear viscous damping forces, $\Gstar$ is a skew-symmetric matrix describing linear gyroscopic forces, and $\Nstar$ is a skew-symmetric matrix describing linear circulatoric forces.
Further, $\fsmooth$ describes nonlinear forces.
Without loss of generality, we treat $\q=\mm 0$ as static equilibrium.
To ensure a well-defined splitting between linear and nonlinear forces, we require that the first-order Taylor expansion of $\fsmooth$ vanishes, when using the static equilibrium as expansion point.
The last term in \eref{fnlterms} is a harmonic forcing with vector of complex Fourier coefficients $\fexhatonestar$, and frequency equal to the modal frequency.
\\
The Fourier coefficients of exact periodic solutions of \eref{EPMC} are governed by
\ea{
\left[~-\left(h\ommod\right)^2\M ~+~ \K ~-~ \ii h\ommod \xi\M~\right]\hat{\q}_h ~+~ \hat{\fnl}_h ~=~ \mm 0\fk\quad h\geq 0\fk\label{eq:FourierEPMC}
}
where $\hat{\fnl}_h$ is the $h$-th complex Fourier coefficient of $\fnl(\q,\dq)$, evaluated at the periodic solution, \ie, $\qIM$ and $\vIM$ evaluated at a given amplitude $a$.
\\
\eref{FourierEPMC} is now used as point of departure for perturbation calculus.
To this end, the sought solution is expanded in a power series of the small parameter $\eps$, with $0\leq \eps\ll 1$.
\erefFull{FourierEPMC} holds independent of the considered mode.
We will focus the analysis on a particular mode $p$ in the following.
The solution is expressed in terms of the Fourier coefficients, $\hat{\q}_{p,h}$, of the periodic modal oscillation, the modal frequency, $\ommodp$, and the damping coefficient $\xip$.
This yields:
\ea{
\hat{\q}_{p,h} &=& \hat{\q}_{p,h}^{(0)} + \eps \hat{\q}_{p,h}^{(1)} + \eps^2\hat{\q}_{p,h}^{(2)} + \ldots\fk\label{eq:qhp}\\
\ommodp &=& \ommodp^{(0)} + \eps \ommodp^{(1)} + \eps^2\ommodp^{(2)} + \ldots\fk\label{eq:ommodp}\\
\xip &=& \xip^{(0)} + \eps\xip^{(1)} + \eps^2\xip^{(2)} + \ldots \fp \label{eq:Dmodp}
}
To ensure consistency, the coefficients of the power series, $\square^{(0)}$, $\square^{(1)}$ and so on must not be large, but at most of order $\mathcal O(1)$.
\\
To formally express that $\fnl$ is small, we write
\ea{
\hat{\fnl}_{p,h} &=& \eps \hat{\fnl}_{p,h}^{(1)} + \eps^2 \hat{\fnl}_{p,h}^{(2)} + \ldots \fp \label{eq:fnlsmall}
}
With this, $\fnl$ is \emph{small} in the sense that $\hat{\fnl}_{p,h}$ \emph{vanishes at zeroth order}, $\hat{\fnl}_{p,h}^{(0)}=\mm 0$, for each harmonic $h$.
In a sufficiently small neighborhood around the considered fixed point (equilibrium configuration), the continuously differentiable $\fnl$ should be well-approximated by its Taylor series expansion.
One can then derive that $\hat{\fnl}_{p,h}^{(\order)}$ with $\order\geq 1$ depends only on the $(\order-1)$-order approximation; \ie, the coefficients associated with $\eps^0$, \ldots, $\eps^{\order-1}$ in \erefs{qhp}-\erefo{ommodp}.
This is important for the sequential solution procedure, which is commonplace in perturbation calculus, and applied below.
\\
Following the usual procedure of perturbation calculus, \erefs{qhp}-\erefo{fnlsmall} are substituted into \eref{FourierEPMC}, and like-powers of $\eps$ are collected.
The resulting algebraic equations govern the sought coefficients of the power series.
These equations are solved sequentially, in ascending order, starting with the $\eps^0$ terms.
The solution and its interpretation are presented in \arefs{LNM}-\arefo{Dordertwo}.

\subsection{Linear normal modes as point of departure\label{asec:LNM}}
At order $\mathcal O(1)$, one obtains the equation system
\ea{
\left[~-\left(h\ommodp^{(0)}\right)^2\M ~+~ \K ~-~ \ii h\ommodp^{(0)}\xip^{(0)} \M~\right]\hat{\q}_{p,h}^{(0)} = \mm 0\fp \label{eq:orderzero}
}
The solution is
\ea{
\ommod^{(0)}_p &=& \omlinp\fk \label{eq:ommodzero}\\
\xi^{(0)}_p &=& 0\fk \label{eq:Dmodzero}\\
\hat{\q}_{p,1}^{(0)} &=& a\ee^{\ii\theta}\philinp\fk\label{eq:qonezero}\\
\hat{\q}_{p,h}^{(0)} &=& \mm 0\fk \quad h\neq 1\fp \label{eq:qhzero}
}
\erefs{ommodzero}-\erefo{qhzero} describes $\ndof$ solutions, $p=1,\ldots,\ndof$.
Herein, $\omlinp$, $\philinp$ are those defined in \eref{EVP}.
To arrive at \eref{qhzero}, one must use the non-resonance conditions defined in \eref{nonResonanceCondition}.
\\
The above implies that, under the given assumption of small $\fnl$, each EPMC mode originates from a particular linear mode $p$ of the underlying conservative system.
At zeroth order, the modal oscillation is purely sinusoidal.
Apparently, damping has higher-order effects.
\\
As in the linear case, the coefficient in \eref{qonezero} is arbitrary.
Recall that $\hat{\q}_{p,1}^{(0)}$ is generally complex, while $\philinp$ in \eref{EVP} is real.
Thus, the coefficient in \eref{qonezero} is an arbitrary complex number, written in polar form, $a\ee^{\ii\theta}$.
$a\neq 0$ excludes the degenerate case (static equilibrium at the origin).
To achieve local uniqueness, one may introduce amplitude and phase normalization constraints (\ssref{comp}).
In the following, we set $\theta=0$ without loss of generality.

\subsection{Secondary modal and harmonic contributions\label{asec:secondary}}
At order $\mathcal O(\eps)$, one obtains the equation system
\ea{
\left[~-\left(h\omlinp\right)^2\M ~+~ \K ~\right]\hat{\q}_{p,h}^{(1)}
- \left[~\left(h\ommodp\right)^2 ~+~ \ii h\ommodp\xip~\right]^{(1)}\M\hat{\q}_{p,h}^{(0)} ~+~ \hat{\fnl}_{p,h}^{(1)} ~=~ \mm 0\fp\label{eq:orderone}
}
Herein, $\left[\cdot\right]^{(1)}$ means the $\eps^1$-part of the term in the brackets.
This part is given in explicit form below.
Further, $\hat{\fnl}^{(1)}_{p,h}$ in \eref{orderone} is the $h$-th complex Fourier coefficient of $\fnl$, evaluated at \erefs{qhp}-\erefo{ommodp} truncated to the $\eps^0$ terms.
\\
We seek the fundamental Fourier coefficient $\hat{\q}_{p,1}^{(1)}$ as linear combination of the modal deflection shapes, $\hat{\q}_{p,1}^{(1)} = \sum_{m=1}^{\ndof} \alpha^{(1)}_{p,m}\philinm$.
Note that this does not restrict generality since the $\philinm$ are linearly independent.
We substitute this into \eref{orderone} at $h=1$, and left-multiply both sides by $\philinl^{\mrm{T}}$.
We then exploit the orthogonality conditions $\philinl^{\mrm T}\M\philinm = 0$, $\philinl^{\mrm T}\K\philinm = 0$ for $\ell\neq m$, and mass normalization, $\philinm^{\mrm T}\M\philinm = 1$ for $m=1,\ldots,\ndof$.
This yields \erefs{omDone}-\erefo{phione}.
For $h\neq 1$, \eref{orderone} yields \eref{phihone}.
\ea{
2\ommod^{(1)}_p + \ii \xi^{(1)}_p &=& \frac{\philinp^{\mrm{T}}\hat{\fnl}^{(1)}_{p,1}}{a\omlinp}\fk \label{eq:omDone} \\
\alpha^{(1)}_{p,m} &=& \frac{\philinm^{\mrm{T}}\hat{\fnl}^{(1)}_{p,1}}{\omlinp^2-\omlinm^2}\fk\quad \forall m\neq p\fk \label{eq:phione} \\
\hat{\q}_{p,h}^{(1)} &=& -\left(\K-(h\omlinp)^2\M\right)^{-1}\hat{\fnl}_{p,h}^{(1)}\fk\quad\forall h\neq 1\fp \label{eq:phihone}
}
Note that the denominator in \eref{phione} is non-zero, and the matrix inverse in \eref{phihone} is well-defined thanks to the non-resonance conditions.
\\
\eref{omDone} expresses that the real part of $\hat{\fnl}^{(1)}_{p,1}$, projected onto $\philinp$, induces a modal frequency shift, while the projected imaginary part is responsible for the modal damping ratio.
\eref{phione} expresses that a contribution $\hat{\fnl}^{(1)}_{p,1}$, which is non-orthogonal to $\philinm$, leads to a change of the modal deflection shape in the direction of the linear normal mode $m$.
Finally, \eref{phihone} expresses that a contribution $\hat{\fnl}_{p,h}^{(1)}$ with $h\neq 1$ leads to a non-fundamental (zeroth and higher) harmonic contribution to the periodic modal oscillation.
We call the contributions in \eref{phione} secondary modal, and those in \eref{phihone} secondary harmonic contributions to the modal oscillation.
Clearly, \emph{secondary modal contributions} remain small (of order $\mathcal O(\eps)$) as long as $|\omlinp^2-\omlinm^2|$ is of order $\mathcal O(1)$ or higher.
Likewise, \emph{secondary harmonic contributions} remain small (of order $\mathcal O(\eps)$) as long as $|h\omlinp^2-\omlinm^2|$ is of order $\mathcal O(1)$ or higher.
\\
In summary, secondary modal and harmonic contributions remain small (of order $\mathcal O(\eps)$) if
\ea{
\omlinp\neq h \omlinm + \mathcal O(\eps) \fk \quad \forall m\neq p\,\,\, h\in\mathbb N\fp\label{eq:epsNonResonanceCondition}
}
These conditions are closely linked to the non-resonance conditions in \eref{nonResonanceCondition}.
In the following, we refer to \eref{nonResonanceCondition} as strict non-resonance conditions, and to \eref{epsNonResonanceCondition} as \emph{order-$\eps$-non-resonance conditions}.
In the presence of strong secondary modal and / or harmonic contributions, the truncation to a single mode cannot be expected to hold, neither in the linear nor in the nonlinear case.
\\
The violation of the order-$\eps$-non-resonance conditions is only a \emph{necessary condition} for strong secondary modal and / or harmonic contributions.
Indeed, those contributions may vanish even in the case of repeated, \eg double modal frequencies:
An example are bladed disks, which are rotationally periodic arrangements, where forward and backward traveling wave modes have the same modal frequency.
The forcing typically takes the form of a forward or backward traveling wave as well, and therefore excites only one of the two modes.
As long as the symmetry of the response is not broken by a bifurcation, thus, the contribution of the other mode is zero, even though it has the same frequency \cite{krac2013g,Olson.2014,Quaegebeur.2021}.

\subsection{Consistency of EPMC in the linear case of modal damping\label{asec:consistencyLinearModalDamping}}
Consider the case where $\fnl$ in \eref{fnlterms} contains only modal damping.
Modal damping is defined by $\philinm^{\mrm T}\Dstar\philinp = 0$ for all $m\neq p$, and $\philinp^{\mrm T}\Dstar\philinp = 2\Dlinp\omlinp$.
The assumption of modal damping, also called Caughey damping or classical damping, is justified if damping is light and the modal frequencies are well-separated in the sense of \eref{epsNonResonanceCondition}.
Light damping (order $\mathcal O(\eps)$) implies $\Dlinp = \eps\Dlinp^{(1)}$ with $\Dlinp^{(1)}$ of $\mathcal O(1)$.
With this, we obtain $\hat{\fnl}^{(1)}_{p,1} = \ii \omlinp\,[\Dstar]^{(1)}\,\philinp a$ and $\hat{\fnl}^{(1)}_{p,h}=\mm 0$ for all $h\neq 1$.
Consequently, $\alpha^{(1)}_{p,m}=0$, $\hat{\q}_{p,h}^{(1)}=\mm 0$ for all $h\neq 1$, $\ommodp^{(1)}=0$, $\xip^{(1)} = 2\omlinp\Dlinp^{(1)}$.
This proves the EPMC's consistency with the linear case under modal damping.
Herein, the proof was restricted to light damping, but it does in fact generalize to sub-critical damping ($\left|\Dlinp\right|<1$).

\subsection{Intrusiveness of harmonic forcing\label{asec:intrusiveHarmonicForcing}}
Now consider the case where $\fnl$ contains harmonic forcing $\fexhatonestar\neq\mm 0$.
Light forcing (order $\mathcal O(\eps)$) implies $\fexhatonestar = \mm e_f \eps F^{(1)}$ with the unit force direction $\mm e_f$, and $F^{(1)}$ of $\mathcal O(1)$.
From \eref{phione}, one can infer that light harmonic forcing generally leads to a change of the deflection shape of order $\mathcal O(\eps)$.
This will become important when discussing phase-resonance nonlinear modes as alternative to the EPMC in \ssref{definitions}.
In particular, if we drive the system with a force pattern that produces a relatively small $\left|\philinp^{\mrm T}\mm e_f\right|$, we need a relatively strong forcing level $\eps F^{(1)}$ to obtain a certain response amplitude.
In that case, relatively strong secondary modal contributions are expected, especially if there are modal frequencies relatively close to $\omlinp$.
In that case, the truncation to a single mode is not necessarily justified, neither in the linear nor in the nonlinear case.
See also the discussion on the superposition of off-resonant linear modes in \ssref{superposition}.

\subsection{Non-intrusiveness of artificial term under $\mathcal O(\eps)$ damping\label{asec:nonintrusive}}
All the above might be well-known, or at least not surprising, to many readers, even though we are not aware of a prior presentation of this kind in the literature.
For this article, the most important outcome of the above analysis is that the artificial EPMC term, $\xi\M\dq$, has at most second order ($\mathcal O(\eps^2)$) effects on the sought periodic orbits, and, thus, on the invariant manifold spanned by those orbits.
This follows from the simple fact that $\xip$ or, equivalently, $\Dmodp$ does not appear in the order-zero solution, \erefs{qonezero}-\erefo{qhzero}, nor in the order-one solution, \erefs{phione}-\erefo{phihone}, of the Fourier coefficients of the periodic orbits.
In fact, we conclude from the above analysis that \emph{light harmonic forcing generally causes a stronger distortion} of the invariant manifold than the artificial EPMC term:
harmonic forcing leads to $\mathcal O(\eps)$ secondary modal contributions in \eref{phione}, unlike the artificial EPMC term.
We believe that it is useful to emphasize this aspect here, given that the \emph{deformation-at-resonance-property} of nonlinear modes is commonly postulated without proof, and we here derived its restrictions.

\subsection{Non-intrusiveness of artificial term under $\mathcal O(\eps^\order)$ damping\label{asec:Dordertwo}}
In the above analysis, we assumed that damping and nonlinear forces have the same order of magnitude.
In many engineering systems, damping is very light in the sense that we have $\left|\Dmodp\right|\ll 1\%$, perhaps $\left|\Dmodp\right| \approx 0.1\%$, whereas the relative frequency shift induced by nonlinear behavior is much larger, say one or a few percent.
For instance, this is expected for systems featuring geometrically nonlinear behavior and / or clearance/play, provided that they do not have dedicated damping devices.
In the following, we generalize the above analysis to second-order and then $\mathcal O(\eps^\order)$ (with $\order\geq 2$) damping.
\\
For convenience, we replace $\xi$ in \eref{EPMC} by $2\Dmodp\ommodp$.
Second-order damping means that $\Dmodp^{(0)}=\Dmodp^{(1)}=0$, so that we have $\Dmodp = \eps^2\Dmodp^{(2)}$ plus terms of higher order.
Thus, we can infer from \eref{omDone} that $\imag{\philinp^{\mrm T}\hat{\fnl}^{(1)}_{p,1}}/(2a\omlinp^2)$ is at most of $\mathcal O(\eps)$.
To see the effect of damping, we need to extend the above analysis to order $\mathcal O(\eps^2)$.
Here, one obtains the equation system
\ea{
\left[~
-\left(h\omlinp\right)^2\M ~+~ \K
~\right]\hat{\q}_{p,h}^{(2)}
~-~
2h^2\omlinp\ommodp^{(1)} \M \hat{\q}_{p,h}^{(1)}
~-~ \nonumber\\
\left[~
h^2\left(\ommodp^{(1)}\right)^2 + 2h^2\ommodp^{(2)}\omlinp + 2 \ii h\Dmodp^{(2)}\omlinp^2
~\right]\M\hat{\q}_{p,h}^{(0)} ~+~ \hat{\fnl}_{p,h}^{(2)} ~=~ \mm 0\fp\label{eq:ordertwo}
}
Recall that $\hat{\fnl}^{(2)}_{p,h}$ depends only on the order-one approximation (provided that $\fnl$ is sufficiently smooth).
Consequently, $\hat{\fnl}^{(2)}_{p,h}$ is independent of $\Dmodp^{(2)}$ and, thus, independent of the artificial EPMC term.
\\
Analogous to the solution of the order-one equation system, we seek $\hat{\q}_{p,1}^{(2)}$ as $\hat{\q}_{p,1}^{(2)} = \sum_{m=1}^{\ndof} \alpha^{(2)}_{p,m}\philinm$, substitute this into \eref{ordertwo}, and left-multiply both sides by $\philinl^{\mrm{T}}$.
Exploiting orthogonality and mass normalization, this yields \eref{omDtwo} and \eref{phitwo},
\ea{
\ommodp^{(2)} + \ii \Dmodp^{(2)}\omlinp &=& \frac{\philinp^{\mrm{T}}\hat{\fnl}^{(2)}_{p,1}}{2a\omlinp} -\frac{\left(\ommodp^{(1)}\right)^2}{2\omlinp} - \ommodp^{(1)}\frac{\alpha_{p,p}^{(1)}}{a}\fk \label{eq:omDtwo} \\
\alpha_{p,m}^{(2)} &=& \frac{\omlinm^{\mrm{T}}\hat{\fnl}^{(2)}_{p,1} - 2\omlinp\ommodp^{(1)}\alpha_{p,m}^{(1)}}{\omlinp^2-\omlinm^2}\fk\quad \forall m\neq p\fk \label{eq:phitwo} \\
\hat{\q}_{p,h}^{(2)} &=& -\left(\K-h^2\omlinp^2\M\right)^{-1}\left(\hat{\fnl}_{p,h}^{(2)}+2h^2\omlinp\ommodp^{(1)} \M \hat{\q}_{p,h}^{(1)}\right)\fk\quad\forall h\neq 1\fp \label{eq:phihtwo}
}
For $h\neq 1$, the discussed procedure yields \eref{phihtwo}.
As in the case of $\mathcal O(\eps)$ damping, $\xip$ and $\Dmodp$ do not appear in \erefs{phitwo}-\erefo{phihtwo}; \ie, frequency $\ommodp$ as well as the Fourier coefficients of the periodic orbits and, thus, the associated invariant manifold is not distorted by the artificial term, up to approximation order $\mathcal O(\eps^2)$.
\\
For $\mathcal O(\eps^2)$ damping, it follows from the above that the artificial term has at most third-order effects on the invariant manifold.
In fact, this can be generalized (without proof) to sufficiently smooth systems as follows:
\emph{For damping of order $\mathcal O(\eps^\order)$, the artificial term has at most $\mathcal O(\eps^{\order+1})$ effects on the invariant manifold and the modal frequency.}
When computing or experimentally identifying a nonlinear mode, one obtains the order of magnitude of the damping ratio, which then allows one to estimate the level of intrusiveness in the given case.
\\
The non-intrusiveness of the artificial term justifies using the invariant manifold constructed with the EPMC as reduced space.
In particular, this reduced space seems useful for approximating the vibration response at primary resonances, and under self-excitation with a particular mode, provided that the order-$\eps$-non-resonance conditions hold with regard to the considered mode.
The truncation to a single nonlinear mode is discussed in \sref{SNMT}.

\subsection{Discussion of the particular form of the artificial EPMC term\label{asec:artificialTerm}}
The above important statement on non-intrusiveness (order $\mathcal O(\eps^{\order+1})$ distortion for order $\mathcal O(\eps^{\order})$ damping) applies not only to the proposed artificial term $\xi\M\dq$.
In fact, one can establish that this applies to any artificial term that preserves orthogonality with respect to the linear normal modes, and does not affect the modal frequencies.
In particular, linear viscous modal damping can be used.
Provided that the order-$\eps$-non-resonance conditions hold, all those variants are expected to yield consistent results.
\\
In many cases, nonlinear systems asymptotically approach quasi-linear behavior at large amplitudes.
The effective stiffness of an odd-degree polynomial (\eg cubic) spring grows to infinity with the amplitude.
Unless the mode localizes in the spring, the system will behave as if the two sides of the spring were constrained, which corresponds to a linear limit case (see \fref{linearLimitCases} in \ssref{linearModeTruncation}).
Also, the effective stiffness of a friction element with bounded normal force will tend to zero as the amplitude grows to infinity.
In the above examples, the effective stiffness matrix in the quasi-linear limit case at high amplitudes differs from the stiffness matrix in the linear limit case at vanishing amplitudes.
In contrast, the effective mass matrix is the same.
Consequently, the normal modes in both linear limit cases (vanishing vs.~high amplitudes) are orthogonal to the mass matrix, but not orthogonal to the (effective) stiffness matrix in the respective other limit case (equilibrium configuration vs.~at high amplitudes).
The mass-proportional form of the artificial term ensures consistency with the normal modes in both linear limit cases.
Using a stiffness-proportional term, such as $\xi\K\dq$, instead, as proposed in \cite{Sun.2021}, permits consistency only in one of the two limit cases.
If the quasi-linear limit case at high amplitudes is such that the effective mass matrix is different, as in the case of some nonlinear absorbers / energy sinks, it may be interesting to use a different form of the artificial term.
Another particular choice is linear modal damping with prescribed $\Dmodm>0$ for all $m\neq p$.
This might be useful for suppressing what we refer to as spurious resonant modal interactions, see \ssref{ECL}.

\section{Computation of EPMC modes via harmonic balance\label{asec:HB}}
The most straight-forward approach to construct nonlinear modes in accordance with the EPMC is to compute periodic orbits.
Specifically, one seeks $T$-periodic solutions in terms of $\q$, $\dq$, and $\z$, of \eref{generalizedEPMC}-\erefo{c}, with the a priori unknown $T=2\pi/\ommod$.
It is sufficient to determine the solution on a reference interval of length $T$.
For each orbit, the task is to solve a boundary value problem with equal boundary values.
Popular computation methods for periodic boundary value problems include the shooting method and the family of mean weighted residual methods, including harmonic balance and orthogonal collocation.
\\
Before we describe the harmonic balance implementation, we briefly discuss regularity/continuity of the sought periodic solutions.

\subsection{Regularity/continuity\label{asec:continuity}}
To select a suitable computation method, it is important to be aware of the (non-)smoothness of the solution.
In the linear case, the modal oscillation is smooth.
Non-smooth behavior is generally induced by the nonlinear elements.
Going through the examples in \ssref{examples}, we find that the linear elements, namely the Kelvin-Voigt element and the Maxwell element, do not alter the smoothness of the solution.
All other elements lead to non-smooth behavior.
If we add a unilateral spring, $\fnl$ is of class $\mathcal C^0$ in $\q$.
Consequently, the time evolution of $\dq$ and $\q$ is of class $\mathcal C^1$ and $\mathcal C^2$, respectively.
In the case of hysteresis, the time evolution of $z_s$ is of class $\mathcal C^0$, while $\dot{z}_s$ jumps.
As discussed in \ssref{Duhem}, $h$ in \eref{Duhem} is analytic, so that $z_f$ inherits the class $\mathcal C^0$ of $z_s$.
Thus, as in the case of the unilateral spring, the time evolution of $\q$ is of class $\mathcal C^2$.
The discontinuity occurs at the transition from stick to slip, where the force-displacement cycle under periodic input $q_f$ has a kink (\fref{hysteresis}).
In the case of 3D frictional-unilateral contact, the time evolution of $\q$ is only of class $\mathcal C^0$, while $\dq$ jumps.
This holds analogously also for the 1D dry friction element.

\subsection{Harmonic balance}
Harmonic balance is one of the most popular techniques for numerically solving periodic boundary value problems.
Harmonic balance robustly deals with stiff ordinary and differential-algebraic equation systems.
The numerical results shown in the present work were all obtained using this method, as implemented in the open source tool \NLvib \cite{NLvib}.
To make this article self-contained, we briefly explain the computational implementation of EPMC via harmonic balance in the following, including the treatment of non-smooth elements and hysteresis models.
\\
With harmonic balance, one seeks the vector of generalized coordinates $\q$ and the vector of auxiliary variables $\z$ in \erefs{generalizedEPMC}-\erefo{c} in the form of a Fourier series,
\ea{
\q(t) \approx \Re\left\{\sum\limits_{h=0}^H \hat{\q}_h\ee^{\ii h\ommod t}\right\} \fk \label{eq:dHB}\\
\z(t) \approx \Re\left\{\sum\limits_{h=0}^H \hat{\z}_h\ee^{\ii h\ommod t}\right\} \fk \label{eq:zHB}
}
truncated to order $H$.
Substituting this into \erefs{generalizedEPMC}-\erefo{c}, and requiring the residual to be orthogonal to the base functions, yields the harmonic balance equations,
\ea{
\left[-\left(h\ommod\right)^2\M + \mm K - \ii h2\Dmod\ommod^2\M\right]\hat{\q}_h + \hat{\fnl}_h &=& \mm 0 \quad h=0,\ldots, H\fk \label{eq:HBeq} \\
\mm B \ii h\ommod\hat{\z}_h + \hat{\mm b}_h &=& \mm 0 \quad h=0,\ldots,H\fp \label{eq:HBeqtwo}
}
The primary unknowns are $\ommod$, $\Dmod$, $\lbrace\hat{\q}_h\rbrace$, $\lbrace\hat{\z}_h\rbrace$.
\erefsFull{HBeq}-\erefo{HBeqtwo} generally have to be solved numerically, by iterative improvement of a given initial guess of those unknowns.
To this end, one needs a means of computing the Fourier coefficients of the residual, \ie, the left-hand-sides of \erefs{HBeq}-\erefo{HBeqtwo}.
The key task is to compute the Fourier coefficients of the nonlinear terms, \ie, $\fnl$ and $\mm b$.
The Fourier coefficient $\hat{\fnl}_h$ is defined as
\ea{
\hat{\fnl}_h &=& \frac{\lceil2\rceil}{2\pi}\int\limits_{(2\pi)} \fnl \ee^{-\ii h\tau}\dd\tau\fk\label{eq:fnlFC}
}
where $\lceil 2\rceil$ is $1$ for $h=0$ and $2$ otherwise, and $\fnl$ is evaluated at the approximation (\erefs{dHB}-\erefo{zHB}).
The Fourier coefficients of $\mm b$ are defined analogous.
To compute the Fourier coefficients of $\fnl$ and $\mm b$, the alternating frequency-time scheme is commonly used:
One starts by evaluating the current estimate of $\q$, $\dq$ and $\z$ in discrete time by applying (Fourier differentiation and) the inverse discrete Fourier transform.
In discrete time, one then proceeds with evaluating $\fnl$ and $\mm b$, accounting for each nonlinear element.
Finally, one applies the (forward) discrete Fourier transform to obtain the Fourier coefficients of $\fnl$, $\mm b$.
\\
To deal with hysteresis behavior, an implicit treatment can be useful as described in \aref{implicit}.
Before this, we discuss amplitude and phase normalization, as well as numerical methods for solving the resulting algebraic equation system and path continuation.

\subsection{Amplitude and phase normalization}
As is well-known, a time-shifted solution of an autonomous system also solves the corresponding homogeneous differential equation system.
Aiming to fix the phase, in \NLvib, we require the velocity of a particular coordinate to be zero at time $t=0$,
\ea{
\mm e_\ell^{\mrm T}\dq(0) = \real{\sum\limits_{h=1}^{H} \ii h\ommod \left(\mm e_\ell^{\mrm T}\hat{\q}_h\right)} = 0\fk \label{eq:phasenorm}
}
where $\mm e_\ell$ is the $\ell$-th unit vector.
$\ell$ must be selected so that $\mm e_\ell^{\mrm T}\q$ does not remain zero for a finite time span, which is usually easy to ensure.
To normalize the amplitude, we introduce an amplitude parameter, $\amod$, so that $\hat{\q}_h=\amod{\mm\psi}_h$ for all Fourier coefficients ${\mm\psi}_h$ of the modal deflection shape, and then require unity mass in the following sense:\footnote{Note that $\amod$ differs from the modal amplitude $a$ defined in \erefs{anormTwo}-\erefo{anormOne}.}
\ea{
\real{\sum\limits_{h=0}^{H} \mm\psi^{\mrm H}_h\M{\mm\psi}_h} = 1\fp \label{eq:anorm}
}
Herein, $\square^{\mrm H}$ means the complex-conjugate (Hermitian) transpose.
Note that only the fundamental harmonic ($h=1$) is present in the linear case, where \eref{anorm} degenerates to the conventional mass-normalization of linear normal modes.
Including the non-fundamental harmonics in \eref{anorm} is useful in the presence of resonant modal interactions where the fundamental harmonic may locally vanish (${\mm\psi}_1=\mm 0$).

\subsection{Numerical solution and path continuation\label{asec:continuation}}
In summary, the unknowns are the Fourier coefficients $\lbrace \mm\psi_h\rbrace$ and $\lbrace \hat{\z}_h\rbrace$, as well as the modal frequency $\ommod$, the damping ratio $\Dmod$ and the amplitude $\amod$.
The number of equations in \erefs{HBeq}-\erefo{HBeqtwo} equals to the number of sought Fourier coefficients.
With amplitude and phase normalization conditions, \erefs{phasenorm}-\erefo{anorm}, we still have one more unknown than equations.
We can express the problem as numerical root-finding problem, $\mm R(\mm X) = \mm 0$, where the vector $\mm X$ contains one more entry than the vector function $\mm R$.
Since most numerical algorithms rely on real arithmetic, the harmonic balance equations and the sought Fourier coefficients are cast into real arithmetic, before collecting the entries of $\mm R$ and $\mm X$.
\\
In \NLvib, we use numerical predictor-corrector path continuation to obtain solutions as function of the parameter $\amod$.
Apart from the case of isolated nonlinear modes, one can use a linear normal mode as initial guess for sufficiently small amplitude.
Once a first solution point has been found, a prediction is made, \eg, by going a certain distance along the tangent to the solution branch.
Subsequently, a parametrization constraint is formulated.
For instance, the next solution point is constrained to lie on the hyper-sphere with specified radius around the current solution point (arc-length condition).
This closes the equation system, so that conventional Newton-type algorithms can be employed to iterate on the prediction until it can be accepted according to a specified numerical tolerance.
Here, it is common practice to use analytical gradients for computational efficiency.
\\
Arc-length continuation requires continuity of the solution $\mm X$, of $\mm R(\mm X) = \mm 0$, with respect to the arc length.
We so far simply presumed this; we now would like to discuss this for the problem class in \ssref{problem}.
More generally, we are interested in the question whether nonlinear modes (defined according to the EPMC) continuously evolve with the amplitude.
If this is the case, their harmonic balance approximation will densely fill a two-dimensional invariant manifold in the space spanned by $\q$, $\dq$ and $\z$.
Recall that the solution vector $\mm X$ contains the modal parameters.
Specifically, it contains the modal frequency $\ommod$, the damping ratio $\Dmod$, and the Fourier coefficients of the modal deflection shape (cast into real arithmetic).
$\mm X$ also contains the modal amplitude $\amod$.
For the following, it is convenient to separate the modal amplitude from the modal parameters.
Without loss of generality, we assume the sorting $\mm X=[\mm x;\amod]$.
We can then analyze the evolution of the modal parameters with the modal amplitude, exploiting that they are defined implicitly by $\mm R(\mm X) = \mm 0$.
Taking derivatives, we obtain
\ea{
\frac{\partial \mm R}{\partial \mm x}\frac{\dd \mm x}{\dd \amod} + \frac{\partial \mm R}{\partial \amod} = \mm 0\fp \label{eq:Rpartial}
}
This is a homogeneous first-order ordinary differential equation governing the evolution of the modal parameters, $\mm x$, with the amplitude $\amod$.
$\mm x$ evolves continuously with $\amod$, locally in some neighborhood of a given value $\amod$, if $\dd\mm x/\dd\amod$ exists and is single-valued.
For this, the partial derivatives must exist and the square matrix $\partial \mm R/\partial \mm x$ must be regular.
\\
One can verify that \erefs{HBeq}-\eref{HBeqtwo}, \eref{phasenorm} and \eref{anorm} are analytic in $\mm x$ with the only exception of the Fourier coefficients of $\fnl$ and $\mm b$.
Applying the chain rule to the definition of the Fourier coefficients (as in \eref{fnlFC}), we can break the discussion down to the derivatives of $\fnl$ and $\mm b$ with respect to $\q$, $\dq$ and $\z$.
Hence, the smoothness is bounded by the nonlinear relations governing hysteresis and contact.
Considering all elements discussed in \ssref{examples}, we find that $\fnl$ and $\mm b$ are at least continuous in $\q$, $\dq$ and $\z$, and we have piece-wise continuous derivatives.
From this, we can infer that the modal parameters evolve continuously with the modal amplitude (with possible kinks), provided that $\partial \mm R/\partial \mm x$ is regular.
\\
Singularity of $\partial \mm R/\partial \mm x$ is expected in the case of set-valued nonlinear modes which are possible if the equilibrium configuration is set-valued due to permanently sticking friction / hysteresis elements, as discussed in \ssref{genUnique}.
Singularity is also expected in the case of a turning/fold point of the modal parameters with respect to the modal amplitude.
This is commonly encountered, already in the smooth case, and handled by an appropriate parametrization within path continuation, \eg using the arc-length.
The modal parameters then evolve continuously with the arc-length, which can be used as amplitude parameter.
Finally, singularity of $\partial \mm R/\partial \mm x$ may indicate a branching point, from which new solutions emanate.
\\
Apart from the case where permanently sticking hysteresis elements induce set-valued modes, and the case of branching points, the modal parameters governed by the EPMC (\erefs{generalizedEPMC}-\erefo{c}) evolve continuously with the amplitude.
Further, for the given regularity/continuity of $\q$, $\dq$ and $\z$, the Fourier series of the periodic orbits converges at least in a point-wise sense.
Therefore, one obtains an \emph{invariant manifold that is densely filled with periodic orbits}.

\subsection{Implicit hysteresis treatment; marching\label{asec:implicit}}
The smoother the problem, the faster does the harmonic balance approximation converge with the truncation order $H$.
In the case of a non-smooth problem, Fourier methods tend to slow convergence and Gibbs ringing.
As specified above, the different dependent variables involved in the formulation of hysteresis and contact models have different degree of smoothness.
It may be beneficial to treat less smooth variables implicitly as described below, in order to avoid having to seek them explicitly as truncated Fourier series.
Such an \emph{implicit treatment} is illustrated here for the popular Jenkins model of dry friction, \cf \fref{JenkinsContinuity}.
\fig[h!]{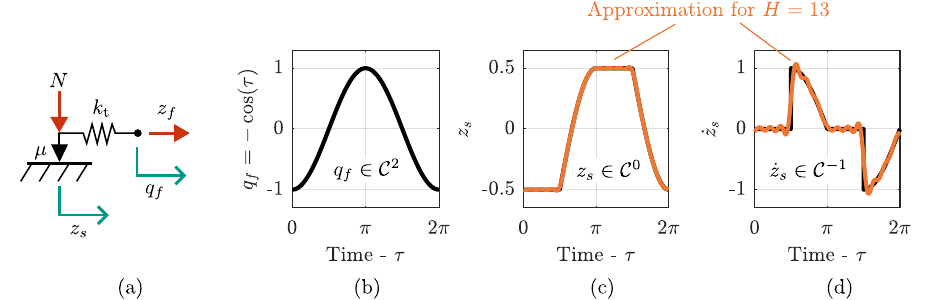}{Differentiability class of variables involved the Jenkins model: (a) hysteresis element; (b) harmonic input displacement; (c) resulting slider displacement; (d) and velocity.}{1.0}
\\
Using the nomenclature as in \ssref{examples}, one can formulate the behavior of a Jenkins element as
\ea{
z_f - k_{\mrm t}\left(q_f - z_s\right) &=& 0\fk \label{eq:JenkinsOne}\\
z_f - \proj_{[-\muN,+\muN]}\left(z_f+\eps\dot z_s\right) &=& 0\fp \label{eq:JenkinsTwo}
}
Herein, $q_f$ and $z_f$ are the input coordinate and the output force of the nonlinear element (\cf \erefs{onedimF}-\erefo{onedimQ}), $z_s$ is the slider coordinate, $k_{\mrm t}$ is the spring stiffness, $\muN$ is the limit friction force, and $\eps$ is an arbitrary positive number.
The Jenkins element is a special case of a hysteresis element.
As mentioned in \ssref{Duhem}, additional auxiliary variables and equations are needed to bring the governing equations of this element into the form of \erefs{Duhem}-\erefo{Sign}.
Instead, we prefer the form in \erefs{JenkinsOne}-\erefo{JenkinsTwo} here, since it is more compact.
If there is no other nonlinear element that reduces the smoothness of the solution, the time evolution of the generalized coordinates, and hence $q_f$, is of class $\mathcal C^2$ in the presence of a Jenkins element.
In contrast, the time evolution of the coordinate that describes the position of the (massless) slider, $z_s$, and hence the force $z_f$, is of class $\mathcal C^0$.
Accordingly, the slider velocity jumps; specifically, this happens at the stick to slip transitions.
\\
One can easily eliminate $z_f$ by substituting \eref{JenkinsOne} into \eref{JenkinsTwo}.
One can then seek the auxiliary variable $\z = [z_s]$ as truncated Fourier series (\eref{zHB}), and cast \eref{JenkinsTwo} into the frequency domain (\eref{HBeqtwo}).
Relatively slow harmonic convergence is to be expected since the discontinuous slider velocity, $\dot z_s$, has to be approximated well to satisfy \eref{JenkinsTwo} accurately.
As alternative, one can eliminate the variable $z_s$ by formulating the following incremental scheme in discrete time:
\ea{
z_f^{(k)} = \proj_{[-\muN,+\muN]}\left( z_f^{(k-1)} + k_{\mrm t}\left(q_f^{(k)}-q_f^{(k-1)}\right)\right)\fp \label{eq:incremental}
}
Herein, $z_f^{(k)}$ is the value of $z_f$ at time level $\tau_k$, where $\tau=\ommod t$.
Recall that the alternating frequency-time scheme is used to evaluate the Fourier coefficients of the nonlinear terms in \eref{HBeq}.
For the current iterate of the Fourier coefficients of $\q$, one determines $q_f$ in discrete time.
In \NLvib, an equidistant grid is used, $\tau_k=k2\pi/N_\tau$, where $N_\tau$ is the number of samples per period.
Starting from an admissible initial value for $z_f$, $-\muN\leq z_f^{(0)}\leq +\muN$, \eref{incremental} is evaluated successively.
This is also known as \emph{marching} procedure \cite{Balaji.2024}.
Note that the variables $z_s$ and $\dot z_s$ do not explicitly occur in \eref{incremental}, and thus do not have to be approximated as truncated Fourier series.
This greatly improves harmonic convergence.
A downside is the inherently sequential character of the described marching procedure.
\\
It should be emphasized that the evolution of the force $z_f$ generally depends on its initial value.
Per nonlinear element, there is no normal-tangential coupling in the sense defined in \ssref{genUnique}.
Therefore, it is known that the friction contact will shake down if it can \cite{Barber.2008,Ponter.2016}, \ie, stick permanently from a certain time step on; otherwise it reaches a steady hysteresis cycle that is independent of the initial values.
Typically, the limit state is reached after two periods of prescribed input ($q_f$).
The above statements (no normal-tangential coupling; shake down; unique steady cycle; limit state after two periods) are not restricted to the 1D elastic dry friction element, but also apply to the 2D and 3D generalizations.
The initial value $z_f^{(0)}$ has an influence only if the contact shakes down.
Recall here the discussion form \ssref{genUnique} about the set-valued static equilibrium, and the persistent memory contained in the form of residual slip within permanently sticking contacts.
To quantify the variability related to uncertain residual slip, a numerical optimization procedure was proposed in \cite{Ferhatoglu.2025}, where the initial friction force ($z_f^{(0)}$) was used as design variable, and the modal frequency / damping ratio was used as objective function.

\section{Derivation of the modal oscillator equation\label{asec:derivationSNMT}}
In this appendix, \eref{SNMT}, which is central for Single-Nonlinear Mode Theory (SNMT), is derived.
We seek an approximation of \eref{extendedODE} for the case that a single nonlinear mode dominates the response.
Here, a nonlinear mode is defined in accordance with the Extended Periodic Motion Concept, which is governed by \erefs{generalizedEPMC}-\erefo{c}.
For the derivation in this appendix, it does not matter whether the nonlinear mode is connected to the origin (equilibrium configuration) and associated with a certain linear mode, or it is isolated.
To improve readability, we do not introduce any mode index.
The truncation to a nonlinear mode can be useful if the sought solution is essentially periodic and has a pronounced frequency component close to the natural frequency $\ommod$ of the considered nonlinear mode.
By \emph{essentially periodic}, we mean that parameters are allowed to vary slowly compared to the oscillation.
The variation must be sufficiently slow that a slow-fast decomposition gives accurate results.
To be consistent with previous derivations, this decomposition is carried out using complexification-averaging here (the method of multiple scales yields similar results).
\\
The reduction relies on the invariant manifold associated with the nonlinear mode.
The displacement manifold is $\qIM(a,\tau)$, the velocity manifold $\vIM(a,\tau)$ and the constraint manifold $\zIM(a,\tau)$.
Here, we presume that we can parameterize the invariant manifold with the coordinates amplitude $a$ and phase $\tau$, at least in the section needed for the approximation.
A suitable definition of $a$ and $\tau$ is given later.
For each amplitude $a$, we obtain a periodic orbit.
In the least regular case, the periodic orbits are piecewise continuous and have piecewise continuous derivatives.
Recall that a function is piecewise continuous if it is bounded, and it is continuous at all but a finite number of points per period, and at the points of discontinuity (jumps) left- and right-sided limits exist.
In that case, the Fourier series converges point-wise.
Hence, we can describe each periodic orbit by its infinite Fourier series,
\ea{
\qIM(a,\tau) &=& \real{\sum\limits_{h=0}^{\infty} \hat{\q}_h(a)\,\ee^{\ii h\tau}}\fk \label{eq:qIM} \\
\vIM(a,\tau) &=& \real{\sum\limits_{h=0}^{\infty} \ii h\,\ommod(a)\, \hat{\q}_h(a)\,\ee^{\ii h\tau}}\fk \label{eq:uIM}\\
\zIM(a,\tau) &=& \real{\sum\limits_{h=0}^{\infty} \hat{\z}_h(a)\,\ee^{\ii h\tau}}\fk \label{eq:zIM}
}
with $\dq = \dot{\q}$.
A periodic orbit at amplitude $a$ is reconstructed by $\q(t)=\qIM(a,\ommod t)$ and so on.
\\
The Fourier coefficients in \erefs{qIM}-\erefo{zIM} correspond to the exact periodic solution of \erefs{generalizedEPMC}-\erefo{c}, which is governed by
\ea{
- (h\ommod)^2\M \hat{\q}_h - 2\Dmod\ommod\M \ii\ommod\hat{\q}_h + \hat{\fnl}_h = \mm 0\quad \forall h\geq 0\fk\label{eq:EPMCfd}\\
\mm B \ii h\ommod \hat{\z}_h + \hat{\mm b}_h = \mm 0\quad \forall h\geq 0\fp\label{eq:cfd}
}
Herein, $\ommod$, $\Dmod$ and all Fourier coefficients depend on $a$.
This dependence is not explicitly denoted here for readability.
$\hat{\fnl}_h$, $\hat{\mm b}_h$ are the Fourier coefficients of $\fnl$, $\mm b$ evaluated at \erefs{qIM}-\erefo{zIM}.
\\
As reduced basis, the two-dimensional invariant manifold associated with the nonlinear mode is used.
The approximation is expressed as
\ea{
\q(t) &\approx& \qIM(a(t),\tau(t))\fk \label{eq:Q}\\
\dq(t) &\approx& \vIM(a(t),\tau(t))\fk \label{eq:U}\\
\dot{\dq}(t) &\approx& \dot{\vIM}(a(t),\tau(t))\fp \label{eq:dU}
}
Note that $\ddot {\q} = \dot{\dq}$ is needed in \eref{extendedODE}.
\\
In accordance with complexification-averaging, we introduce a complex variable $\mathcal Y(a,\tau)$ so that
\ea{
\qIM + \frac{\vIM}{\ii\Omega} = \mathcal Y(a,\tau)\fk \label{eq:cxaone}\\
\qIM = \real{\mathcal Y} \fk \quad \vIM = \real{\ii\Omega \mathcal Y}\fk \label{eq:cxatwo} \\
\dot{\vIM} = \ii\Omega \left( \dot{\mathcal Y} - \vIM \right)\fp \label{eq:dotU}
}
Herein, $\Omega>0$ is a parameter, which still has to be selected; it will be set as either excitation or natural frequency in the non- or autonomous case, as described below \eref{NMreducedBasis}.
\eref{cxaone} and \eref{cxatwo} are completely equivalent, which reflects that the complexification introduces a regular coordinate transform.
\eref{dotU} is obtained from \eref{cxaone} by taking the time derivative and solving for $\dot{\vIM}$.
In this step, it is required that $\dot{\qIM}=\vIM$ in an averaged sense.
In accordance with the subsequent averaging, $\Omega$ is treated as constant when taking the time derivative.
For the new variable $\mathcal Y$, the approximation
\ea{
\mathcal Y(a,\tau)= \sum\limits_{h} \hat{\q}_h(a) \ee^{\ii h\tau}\fk \label{eq:Y}
}
is used, where $\hat{\q}_h$ is defined in \eref{EPMCfd}.
\\
One can verify that \eref{Y} together with the first of \eref{cxatwo} is consistent with the approximation for $\q$ given explicitly in \eref{NMreducedBasis}.
Also, one can verify that for $\tau=\omega t$, $\qIM$ is consistent with \eref{qIM}.
In other words, the sought approximation lies on the \emph{displacement manifold}.
For $\tau\neq \omega t$ and for time-variable amplitude $a$, we just move around this manifold in a slightly different way than in the autonomous case defined by \eref{generalizedEPMC}.
When comparing $\vIM$ according to \eref{cxatwo} and \eref{Y} with \eref{uIM}, one can notice that the fundamental harmonic is consistent for $\Omega=\omega$.
For an oscillation frequency $\Omega\neq\omega$, the fundamental harmonic of the \emph{velocity manifold} is consistently stretched by a factor $\Omega/\omega$ compared to \eref{uIM}.
The higher harmonics, however, should be stretched by $h\Omega/\omega$ instead of just $\Omega/\omega$.
This could be corrected by replacing $\Omega$ with $h\Omega$ and applying \eref{cxaone} individually to each harmonic, but since the higher harmonics are averaged out anyway in the following, this does not seem relevant.
\\
\eref{cfd} holds strictly only for $\Omega=\omega$.
In the important case of rate-independent constraint behavior, the frequency can be eliminated from \eref{cfd}, so that it remains valid for $\Omega\neq\omega$.
Otherwise, accuracy can only be assumed sufficiently close to resonance $\Omega\approx\omega$.
\\
As stated in \sref{SNMT}, the oscillation frequency $\Omega$ and absolute phase $\tau$ are related.
The differential equation reads
\ea{
\dot{\tau} = \Omega + \dot{\theta}\fk
}
where $\Omega$ is either imposed by (near-resonant) forcing, or it is the modal frequency $\omega(a)$ in the autonomous case.
Slow-fast decomposition implies $|\dot\theta|\ll \Omega$; \ie, the phase lag $\theta$ may vary slowly with time.
We focus in the following derivation on the important case of imposed harmonic forcing,
\ea{
\mm f &=& \real{\hat{\mm f}_1\ee^{\ii \tau_{\mrm{ex}}}}\fk \\
&=& \frac12 \hat{\mm f}_1\ee^{\ii \tau_{\mrm{ex}}} + \text{c.c.}\fk \label{eq:NMf}
}
where $\text{c.c.}$ stands for the complex-conjugate of the term before.
The generalization of $\mm f$ to light additional damping forces and coupling forces is shown in \cite{krac2013a,Krack.2021}.
Denoting $\Omega_{\mrm{ex}}$ as the excitation frequency, we have $\dot{\tau}_{\mrm{ex}} = \Omega_{\mrm{ex}}$.
As stated above, we then have $\Omega=\Omega_{\mrm{ex}}$ so that $\tau_{\mrm{ex}} = \tau-\theta$.
\\
By substituting \erefs{Q}-\erefo{dU} into \eref{extendedODE}, one obtains a residual,
\ea{
\mm r = \M \dot{\vIM} + \fnl\left(\qIM,\vIM\right) - \mm f \fp\label{eq:NMresidual}
}
We require that the residual is orthogonal with respect to the fundamental harmonic of the nonlinear mode,
\ea{
\langle \mm\varphi\ee^{\ii\tau}, \mm r \rangle := \int\limits_{(2\pi)} \left(\mm\varphi\ee^{\ii\tau}\right)^{\mathrm H}\,\mm r(\tau,a,\theta) \dd\tau \stackrel{!}{=} 0\fp \label{eq:NMprojection}
}
Recall that $\mm\varphi$ is the mass-normalized modal deflection shape, related to $\hat{\q}_1$ via $\hat{\q}_1=a\mm\varphi$ (\erefs{anormTwo}-\erefo{anormOne}).
\\
In accordance with the averaging formalism, one assumes all slowly varying parameters as constant over the fast period (duration of $2\pi$ along time scale $\tau$).
In particular, this applies to the sought amplitude $a$ and phase lag $\theta$.
It also applies to the frequency $\Omega$, which either varies slowly in a prescribed way in the non-autonomous case ($\Omega(t)=\Omega_{\mrm{ex}}(t)$), or it inherits the slow variation of $a$ in the autonomous case ($\Omega(t) = \omega(a(t))$).
Finally, any other parameter, such as the forcing level or pattern, may vary slowly.
Even if all other parameters are time-constant, $a$ and $\theta$ may vary slowly during a transient.
\\
In the following, we consider the projection of individual terms within \eref{NMprojection}, namely the inertia term $\M \dot{\vIM}$, the nonlinear term $\fnl\left(\qIM,\vIM\right)$ and the forcing term $\mm f$.
For the imposed forcing term in \eref{NMf}, one obtains the projection
\ea{
\langle  \mm\varphi\ee^{\ii\tau}, \mm f \rangle = \frac12 \mm\varphi^{\mrm{H}}\hat{\mm f}_1\ee^{-\ii\theta}\fp \label{eq:fproj}
}
Similarly, for the nonlinear term $\fnl$, one obtains the projection
\ea{
\langle  \mm\varphi\ee^{\ii\tau}, \fnl \rangle =  \frac12 \mm\varphi^{\mrm{H}}\hat{\fnl}_1\fp
}
If we were to evaluate $\fnl\left(\qIM,\vIM\right)$ for any amplitude $a$ and frequency $\Omega$ and carry out the projection, this might lead to a high computational effort.
Instead, it is proposed to use the approximation
\ea{
\hat{\fnl}_1 \approx \left(\omega^2 + 2\Dmod\omega\ii\Omega\right)a\M\mm\varphi\fp \label{eq:spectralSubstitution}
}
This expression is obtained from \eref{EPMCfd}.
Effectively, it exploits that the nonlinear terms have already been evaluated when the nonlinear mode was computed.
Strictly, \eref{spectralSubstitution} holds only for $\Omega=\omega$.
The way $\Omega$ is introduced in \eref{spectralSubstitution} can be interpreted as assuming that the conservative part of $\fnl_1$ is frequency-independent, \ie, it can be derived from a potential, and that the non-conservative part is of viscous type.
Counterexamples are inertia nonlinearities and rate-independent frictional dissipation.
However, since we generally have $\Omega\approx\omega$, the error introduced by the presumed frequency dependence will generally be small.
With the approximation in \eref{spectralSubstitution}, one obtains for the projection of the nonlinear term:
\ea{
\langle  \mm\varphi\ee^{\ii\tau}, \fnl \rangle = \left(\omega^2 + 2\Dmod\omega\ii\Omega\right)a\,\underbrace{\mm\varphi^{\mrm{H}} \M\mm\varphi}_{1}\fk \label{eq:NMNLproj}
}
where we exploited the mass-normalization in \erefs{anormTwo}-\erefo{anormOne}.
\\
From the derivations above, it is clear that for the projection of the inertia term, it is sufficient to consider only the fundamental harmonic of $\dot{\vIM}$.
Let us denote this fundamental harmonic by $\dot{\vIM}_1$.
In accordance with \eref{dotU}, we have $\dot{\vIM}_1 =  \ii\Omega \left( \dot{\mathcal Y}_1 - \vIM_1 \right)$.
For $\vIM_1$, one obtains from \eref{cxatwo} and \eref{Y}:
\ea{
\vIM_1 &=&  \real{\ii\Omega a\mm\varphi\ee^{\ii\tau}}\fk \\
&=&  \frac12 \ii\Omega a\mm\varphi\ee^{\ii\tau} + \text{c.c.}\fp
}
For $\dot{\mathcal Y}_1$ one obtains from \eref{Y}:
\ea{
\dot{\mathcal Y}_1 &=& \frac{\dd}{\dd t}\left({a \mm\varphi(a) \ee^{\ii \tau}}\right)\fk \\
&=& \left(\dot a\mm\varphi + a\frac{\dd \mm\varphi}{\dd a}\dot a + \ii (\Omega+\dot\theta)a \mm\varphi\right)\ee^{\ii \tau}\fp
}
With this, one can derive
\ea{
\dot{\vIM}_1 &=&  \ii\Omega \left( \dot{\mathcal Y}_1 - \vIM_1 \right)\fk \\
&=& \ii\Omega \left(\dot a + \ii\dot\theta a\right)\mm\varphi\ee^{\ii\tau} + \ii\Omega a\frac{\dd \mm\varphi}{\dd a}\dot a\ee^{\ii\tau}  - \frac12\Omega^2 a \mm\varphi\ee^{\ii\tau} - \frac12\Omega^2a\overline{\mm\varphi}\ee^{-\ii\tau}\fp
}
This way, one obtains the projection of the inertia term:
\ea{
\langle  \mm\varphi\ee^{\ii\tau}, \M \dot{\vIM} \rangle
&=& \langle  \mm\varphi\ee^{\ii\tau}, \M \dot{\vIM}_1 \rangle\fk \\
&=&
\ii\Omega \left(\dot a + \ii\dot\theta a\right) \underbrace{\mm\varphi^{\mrm{H}}\M  \mm\varphi}_{1}
+
\ii\Omega a \dot a \underbrace{\mm\varphi^{\mrm{H}}\M\frac{\dd \mm\varphi}{\dd a}}_{0}
-
\frac12\Omega^2 a \underbrace{\mm\varphi^{\mrm{H}}\M  \mm\varphi}_{1}\fk \\
&=&
\ii\Omega \left(\dot a + \ii\dot\theta a\right)
-
\frac12\Omega^2 a \fp\label{eq:inertiaproj}
}
By taking the derivative of $\mm\varphi^{\mrm{H}}\M  \mm\varphi=1$ with respect to $a$ on both sides, one can verify that $\mm\varphi^{\mrm{H}}\M\frac{\dd \mm\varphi}{\dd a}=0$.
Substituting \erefs{fproj}, \erefo{NMNLproj} and \erefo{inertiaproj} into \eref{NMprojection}, one finally obtains \eref{SNMT}.

\section{Response controlled testing\label{asec:RCT}}
A popular alternative to the nonlinear modal testing method described in \ssref{PRT} is frequency-response testing at controlled response amplitude (Response Controlled Testing, RCT).
An important benefit of RCT is that commercial tools are available for amplitude-controlled tests (unlike phase resonance tests via phase-locked loops) \cite{Karaagacl.2021,Karaagacl.2022,Koyuncu.2022,Karaagacl.2024}.
The theoretical justification of RCT relies on the describing function method and, thus, assumes that secondary harmonic contributions are negligible \cite{Arslan.2011}.
In the following, we justify RCT via the SNMT, where secondary harmonic contributions are explicitly permitted.
\\
We consider the case of single-point force excitation.
Thus, we can express the fundamental Fourier coefficient of the applied force as $\hat{\mm f} = \mm e_f \hat f$, with a unity force direction $\mm e_f$ and a complex amplitude $\hat f$.
In an appropriate coordinate system, $\mm e_f$ is the unit vector locating the drive point and the force orientation.
Further, we consider a certain response coordinate defined by $\hat{d}_{\mrm{resp}} = \mm e_{\mrm{resp}}^{\mrm T}\hat{\mm d}_1$.
More specifically, we use the fundamental Fourier coefficient $\hat{d}_{\mrm{resp}}$.
With RCT, the magnitude $\left|\hat{d}_{\mrm{resp}}\right|$ is kept constant.
Maintaining the amplitude of either the applied force or, as in the RCT case, a response coordinate, is a standard task in vibration testing.
Commonly, this is implemented with a feedback controller or some iterative technique.
\\
Suppose that $\omlinp$ is a well-separated modal frequency of the underlying linear system.
If resonant modal interactions remain absent, harmonic forcing with a frequency $\Omega\approx\omlinp$ should lead to a response dominated by a single nonlinear mode.
Consequently, $\hat{\mm d}_1\approx \vv(a) a\ee^{\ii\theta}$, so that $\left|\hat{d}_{\mrm{resp}}\right| = \left|\mm e_{\mrm{resp}}^{\mrm T}\vv(a) a\ee^{\ii\theta}\right|$.
$\mm e_{\mrm{resp}}$ should be selected so that the function $a~\to~\left|\mm e_{\mrm{resp}}^{\mrm T}\vv(a) a\right|$ is strictly monotonous.
This is usually easy to ensure; in particular, one should not select a coordinate close to a node of the deflection shape.
Under this condition, fixing $\left|\hat{d}_{\mrm{resp}}\right|$ is equivalent to fixing $a$.
We assume that this is the case in the following.
\\
As receptance, \ie, displacement response per unit force, we obtain from \eref{SNMT}:
\ea{
\frac{\hat{d}_{\mrm{resp}}}{\hat f} = \frac{\varphi_{\mrm{resp}}\overline{\varphi_{f}}}{-\Omega^2+2\Dmod\ommod\ii\Omega + \ommod^2}\fp \label{eq:receptance}
}
Herein, $\overline{\varphi_f}=\vv\herm\mm e_f$, and $\varphi_{\mrm{resp}} = \mm e_{\mrm{resp}}^{\mrm T}\vv$.
The expression in \eref{receptance} is fully equivalent to equation 1 in \cite{Karaagacl.2022} which was obtained neglecting secondary harmonic and modal contributions.
Since $a$ is fixed, one obtains quasi-linear frequency response functions, so that one can use standard methods for the identification of the modal parameters.

\end{document}